\documentclass[11pt,a4paper]{article}
\usepackage[hmargin=23mm,vmargin=22mm]{geometry}
\usepackage[T1]{fontenc}
\usepackage{lmodern,amsmath,amssymb,mathtools,microtype,booktabs}
\usepackage[hidelinks]{hyperref}
\hypersetup{pdftitle={An off-shell supercurrent flow for N=2 ModMax electrodynamics},pdfauthor={Ariunzul Davgadorj}}
\numberwithin{equation}{section}

\newcommand{\IC}{I_{\rm C}}
\newcommand{\IA}{I_{\bar{\rm C}}}
\newcommand{\IF}{I_{\rm F}}
\newcommand{\PP}{\mathcal P}
\newcommand{\RR}{\mathcal R}
\newcommand{\EE}{\mathcal E}
\newcommand{\prB}{\mathsf P_{\bar D}}
\newcommand{\prD}{\mathsf P_D}
\newcommand{\Vol}{\mathrm{Vol}}
\newcommand{\Ntwo}{\mathcal N=2}
\DeclareMathOperator{\ImPart}{Im}
\allowdisplaybreaks[2]
\newcommand{\dd}{\mathrm d}
\newcommand{\Wb}{\bar W}
\newcommand{\Ub}{\bar U}
\newcommand{\Db}{\bar D}
\newcommand{\LL}{\mathcal L}
\newcommand{\YY}{\mathcal Y}
\newcommand{\KK}{\mathcal K}
\newcommand{\AAc}{\mathcal A}
\newcommand{\BB}{\mathcal B}
\newcommand{\TT}{\mathcal T}
\newcommand{\Zs}{\mathcal Z}
\newcommand{\Sc}{\mathsf S}
\newcommand{\Ff}{\mathsf F}
\newcommand{\Fb}{\bar{\mathsf F}}
\newcommand{\Tt}{\mathsf T}
\newcommand{\Tb}{\bar{\mathsf T}}
\newcommand{\Jb}{J_{\rm N}}
\newcommand{\Fp}{F_{\rm p}}
\newcommand{\Fs}{F_{\rm s}}
\newcommand{\tr}{\operatorname{tr}}
\newcommand{\Ree}{\operatorname{Re}}
\newcommand{\eps}{\varepsilon}
\newcommand{\bp}{\overline{\PP}}
\newcommand{\pr}{j_{\rm rec}}
\newcommand{\ph}{\varphi}
\newcommand{\bph}{\bar\varphi}
\newcommand{\Zb}{\bar\Theta}
\newcommand{\normQ}{Q_{\!J}}
\newcommand{\ModMaxFlow}{%
 \left.\partial_\gamma S\right|_W=\RR[J]
 =\int\!\dd^4x\,\dd^8\theta\,
 \left[\frac{2J^2}{Q_{\rm rec}}
 -\frac{152}{405}\,\frac{H_{\rm rec}\cdot K_{\rm rec}}{Q_{\rm rec}^3}
 +\frac{16J^2(J-\pr[J])}{\normQ^{3/2}}\right]}
\newcommand{\diag}{\operatorname{diag}}
\AtBeginDocument{%
  \setlength{\abovedisplayskip}{4.5pt plus 2pt minus 1.5pt}%
  \setlength{\belowdisplayskip}{4.5pt plus 2pt minus 1.5pt}%
  \setlength{\abovedisplayshortskip}{2pt plus 2pt}%
  \setlength{\belowdisplayshortskip}{4pt plus 2pt minus 1.5pt}%
  \setlength{\jot}{2pt}%
}
\makeatletter
\renewcommand\section{\@startsection{section}{1}{\z@}%
  {-2.7ex \@plus -.6ex \@minus -.2ex}{1.5ex \@plus .2ex}%
  {\normalfont\Large\bfseries}}
\renewcommand\subsection{\@startsection{subsection}{2}{\z@}%
  {-2.2ex \@plus -.5ex \@minus -.2ex}{1.0ex \@plus .2ex}%
  {\normalfont\large\bfseries}}
\renewcommand\paragraph{\@startsection{paragraph}{4}{\z@}%
  {1.8ex \@plus .5ex \@minus .2ex}{-1em}{\normalfont\normalsize\bfseries}}
\makeatother
\title{An off-shell supercurrent flow for\\ \(\mathcal N=2\) ModMax
electrodynamics}
\author{Ariunzul Davgadorj\\[3pt]
  \small Department of Mathematics and Physics, Kielce University of Technology, Poland\\
  \small al. Tysi\k{a}clecia Pa\'nstwa Polskiego 7, 25-314 Kielce, Poland\\
  \small \href{mailto:ariunzul.d@gmail.com}{ariunzul.d@gmail.com}}
\date{}
\begin{document}
\maketitle

\begin{abstract}
A classical supercurrent flow in flat $\Ntwo$ superspace generates the
compensator-free $\Ntwo$ ModMax action of
\href{https://arxiv.org/abs/2610.23447}{arXiv:2610.23447} from Maxwell
theory. The flow holds off shell for the entire vector multiplet. A
nonzero auxiliary triplet reveals an obstruction to flows with homogeneous
scaling that is invisible in the purely electromagnetic sector. Relaxing
the scaling assumptions allows us to construct an identically conserved
improvement of the supercurrent that removes the obstruction without
changing the photon and scalar responses that normalize the flow. For our
choice of composite operator and normalization, the supercurrent at each
order fixes the next interaction, determining the action uniquely as a
formal series about a constant non-null electromagnetic background with
vanishing scalar expectation value. We distinguish ambiguities in the
improved supercurrent that leave the action unchanged from ambiguities in
the composite operator that modify scalar self-interactions while
preserving the quadratic action.

Assuming that a common metric variation acts on the photon and scalar
kinetic terms, we find that scalar waves propagating perpendicular to a
magnetic field travel at the geometric mean of the two photon speeds.
Beyond the kinetic terms, the supercurrent flow generates scalar
self-interactions that the ordinary root-$T\bar T$ operator misses. For a
scalar wave in a magnetic field, this difference appears already at first
order in the coupling. With the photon switched off, the interaction sums
to a closed form in the coupling on free scalar solutions for which the
action is nonsingular. Near a class of these solutions, the conformal
supercurrent and the improved phase current of the remaining $\mathcal
N=1$ chiral multiplet reproduce the off-shell scalar flow.
\end{abstract}

\section{Introduction}

The root-$T\bar T$ deformation of Maxwell theory generates ModMax
electrodynamics. Can a flow built from the $\Ntwo$ supercurrent
generate the interactions of the entire vector multiplet off
shell? The Ward identity allows identically conserved improvements
of the supercurrent. Such improvements can change a nonlinear
function of the current and hence the deformation it generates.

In 2004 Zamolodchikov \cite{Zam} defined the composite field
$T\bar T$ in two dimensions by separating the two stress tensors.
Conservation makes the singular terms in
$T(z)\bar T(z')-\Theta(z)\Theta(z')$ total derivatives. The
resulting factorization of expectation values underlies the
flow of finite-volume energy levels \cite{SZ,CNST}. In the
deformation of Smirnov and Zamolodchikov \cite[Eq.~(5.1)]{SZ}
the stress tensor is computed from the action at each coupling.
For free bosons this gives the Nambu--Goto action in static gauge
\cite{CNST}. Geometric descriptions use random coordinate
transformations \cite{Cardy} or classical flows for actions with
algebraic metric dependence \cite{BDZ}. See Ref.~\cite{Jiang}
for a review. Supersymmetric formulations use the conservation
equations of the supercurrent multiplet \cite{BSTW} and superspace
\cite{CFS}, including $\mathcal N=(0,2)$ \cite{JST} and
$\mathcal N=(2,2)$ theories \cite{CFSS}.

Higher-dimensional stress-tensor flows arise in holography
at a finite radial cutoff \cite{Taylor,HKST} and in theories with
a field-dependent metric \cite{CRT}. In four dimensions the
flow from Maxwell to Born--Infeld theory \cite{BI,CINT} is
generated by the square root of the stress-tensor determinant.
Along this flow the square root is proportional to
$T_{\mu\nu}T^{\mu\nu}-\tfrac12(T^\mu{}_\mu)^2$ \cite{FJST},
an operator of dimension eight.

ModMax deforms Maxwell theory by a dimensionless
coupling $\gamma$. Bandos, Lechner, Sorokin and Townsend
\cite{BLST0} constructed it by requiring conformal invariance and
electric-magnetic duality. Kosyakov \cite{Kos} gave an alternative
derivation. With signature $(-,+,+,+)$, put
$x=-F_{\mu\nu}F^{\mu\nu}/4$, $p_F=-F_{\mu\nu}\widetilde F^{\mu\nu}/4$
and $r=(x^2+p_F^2)^{1/2}$. Babaei-Aghbolagh, Babaei Velni,
Mahdavian Yekta and Mohammadzadeh introduced the square-root
operator and obtained the ModMax flow
\cite[Eqs.~(3.6) and (4.1)]{root}
\begin{equation}
 \partial_\gamma(x\cosh\gamma+r\sinh\gamma)
 =R[T],\qquad R[T]=\frac12\sqrt{T_{\mu\nu}T^{\mu\nu}
                              -\frac14(T^\mu{}_\mu)^2}.
 \label{eq:ordinary}
\end{equation}
Here the stress tensor is evaluated at $\gamma$. In the two-parameter
ModMax--Born--Infeld theory \cite{BLST0,MMBI}, the quadratic
flow \cite{root,CSflow} commutes with the root flow in $\gamma$
\cite{root,ferko}. Related root flows
have been constructed for causal self-dual theories \cite{causalCH}.
A probe anti-D3-brane realization of ModMax was proposed in
Ref.~\cite{stringMM}.

Two-dimensional root deformations have been studied in conformal
Hamiltonians \cite{RTT}, in flows commuting with $T\bar T$
\cite{Root2}, for free scalars \cite{Marg2} and in integrable
sigma models \cite{Borsato}. A common generating function relates
a class of these theories to four-dimensional electrodynamics
\cite{BCH}. Ref.~\cite{FG} develops a supersymmetric analogue
in quantum mechanics.

In self-dual electrodynamics the stress tensor is invariant under
duality rotations \cite{GZ,GR}. For Lagrangians without derivatives
of $F_{\mu\nu}$, stress-tensor deformations preserve self-duality.
Conversely, under the conditions of Ref.~\cite[Theorem~3]{FKST},
the coupling derivative of a self-dual Lagrangian is a local function
of the stress tensor and possibly the coupling itself. In our flow
the coupling enters only through the supercurrent.

The $\mathcal N=1$ Born--Infeld action \cite{BG} obeys a flow
\cite{FJST} built from the Ferrara--Zumino multiplet \cite{FZ}.
In three dimensions the Born--Infeld flow involves a nonanalytic
function of supercurrents \cite{FT3}. For $\mathcal N=1$ ModMax
\cite{BLST,Ku21}, Ferko, Smith and Tartaglino-Mazzucchelli
constructed the quadratic flow towards ModMax--Born--Infeld
theory \cite{CSflow} and the root flow in $\gamma$ \cite{ferko}.
Using a consequence of the auxiliary field equation, they found
that several extensions of the root operator agree. They asked
whether this apparent uniqueness reflects the simplicity of the Abelian vector
multiplet \cite[Secs.~5 and 6]{ferko}. For related self-dual
models see Ref.~\cite{KuStirling}.

Kuzenko and Theisen \cite{KT,KTreview} formulated vector
multiplet duality in $\mathcal N=1$ and $\Ntwo$ superspace.
In the auxiliary formulation \cite{IZ,kuzenko}, self-duality
amounts to phase invariance of the interaction. For $\Ntwo$
the phase acts on an auxiliary chiral superfield, distinct
from the vector multiplet's auxiliary triplet \cite{KuReview26}.
Kuzenko and Ruhl \cite{KRaux} also obtained ModMax by eliminating
an auxiliary scalar in a deformation of Born--Infeld theory.
Constructions of $\Ntwo$ Born--Infeld theory use superfield
constraints \cite{Ketov,BIK} or duality-preserving deformations
\cite{BCFKR}. A $T\bar T$-like operator in terms of $W$ and
its dual $M$ was obtained in Ref.~\cite[Sec.~4.4]{BIflow},
treating additional spacetime derivatives separately.

The logarithmic interaction of Ref.~\cite[Eq.~(3.26)]{Ku21}
requires a nonzero lowest component of the auxiliary chiral
field. For $\Ntwo$ ModMax, Kuzenko and Raptakis
\cite[Sec.~4.3]{KR} introduced a compensating vector multiplet
and derived the $\mathcal N=1$ reduction. We study the
compensator-free action of Ref.~\cite{partI}, hereafter Part~I,
expanded about a constant non-null electromagnetic field at
zero scalar expectation value. The condition $r\ne0$ applies to
the background. The fluctuations may depend on spacetime.

\paragraph{The supercurrent flow.}
The $\Ntwo$ supercurrent $J$ is a real scalar superfield
\cite{KTcurr,MSW,Butter}. Starting from Maxwell theory with
$J(0)=j\equiv W\Wb$, where $W$ is the reduced chiral field
strength, we obtain the off-shell flow and its normalization
\begin{equation}
 \boxed{\begin{gathered}
 \ModMaxFlow ,\\[3pt]
 \Pi_0^W\RR[J]=\tfrac12(Z_A+Z_A^{-1})\,\Fp+Z_\ph(2-Z_\ph)\,\Fs .
 \end{gathered}}
 \label{eq:flow}
\end{equation}
The first line gives the deformation at fixed $W,\Wb$.
All three terms in the integrand are real.
The subscript $\mathrm{rec}$ indicates that the real scalar $\pr$
and the real tensors $H_{\rm rec},K_{\rm rec}$ are reconstructed
from derivatives of $J$ (Appendix~\ref{app:rec}).
Here $Q_{\rm rec}^2=H_{\rm rec}\cdot H_{\rm rec}$ and
$\normQ^2=T[J]\cdot T[J]$ with $T[J]$ given by \eqref{eq:T}.
Since $\pr[W\Wb]=W\Wb$, the last term vanishes at $\gamma=0$.
Its variation is essential for a nonzero auxiliary triplet.

Without the normalization, the action can depend on the improvement.
The second line fixes the average of $\RR[J]$ under the free duality
rotation $W\mapsto e^{i\omega}W$, $\Wb\mapsto e^{-i\omega}\Wb$.
For the phase average and the uniqueness proof we treat $W,\Wb$
as independent before imposing the Bianchi identity. In \eqref{eq:responses}, $\Fp$ gives the photon
term and $\Fs$ the change in the scalar kinetic term.
The ratios $Z_A,Z_\ph$ in \eqref{eq:ratioJ} compare the two kinetic
coefficients with their Maxwell values.

\paragraph{Results.}
Write $S=S_0+\sum_{n\ge1}t^n F_n$ with $t=\sinh\gamma$.
For $n>1$, self-duality fixes the terms of nonzero charge $q$ in
$F_n$ from $F_1,\ldots,F_{n-1}$ \cite[Eqs.~(49)--(51)]{partI}.
Part~I fixed the scalar coefficient in the phase average
$\Pi_0^W F_n$ ($q=0$) from the component root flow modulo the
scalar equation of motion \cite[Eqs.~(105)--(107)]{partI}.
Here the current through order $t^{n-1}$ fixes the entire average.

On constant fields with a nonzero auxiliary triplet, neither
scaling law in Sec.~\ref{sec:obstruction} is compatible with the
term $2tF_2$ in $\partial_\gamma S$. An identically
conserved improvement shifts the lowest component of $J$ and
restores the equality. The improvement changes $\RR[J]$ while
leaving the two current variations used to normalize the flow
unchanged (Sec.~\ref{sec:flatvariation}). At quadratic order in the
triplet we obtain the shift to all orders in $\gamma$
(Appendix~\ref{app:auxcurrent}).

Within the polynomial class of Sec.~6.2, the choice of factors
in \eqref{eq:twocopy} and the mixed variation \eqref{eq:mixedop}
leave just $\Fp$ and $\Fs$ in the phase average. We fix their
coefficients by assuming that the metric variation generating the
photon Lagrangian \cite{CRT,GeoRoot,FM} also determines the
ratio of the scalar kinetic coefficients. For
example, the current through order $t^2$ gives
$\Pi_0^W F_3=-\Delta/76$ without using $F_3$ from Part~I.
This prescription fixes a unique self-dual action as a formal
series. Different currents can generate the same action
(Sec.~\ref{sec:freedom}).
The mixed variation excludes a four-scalar interaction left
undetermined by the kinetic terms (Sec.~\ref{sec:extra}).
Relaxing the polynomial restriction on the composite operator
allows a further four-scalar interaction that leaves the quadratic action
unchanged (Sec.~\ref{sec:counter}).

At zero photon field, $Q_H$ in \eqref{eq:seed} vanishes for a constant
scalar or a single null plane wave. For free scalar solutions with
$Q_H|>0$ we sum the surviving $q=0$ terms in Sec.~\ref{sec:scalarflow}.
Near the background used there, the two chiral multiplet currents
also give an off-shell flow.

\section{The action and its current}\label{sec:setup}

\subsection{Conventions and the first-order interaction}
The superspace coordinates are $(x^\mu,\theta_i^\alpha,
\bar\theta^{\dot\alpha i})$. The index $i=1,2$ labels the two
supersymmetries and $\alpha,\dot\alpha$ label Weyl spinor
components. Our flat derivatives obey
\[
 \{D_\alpha^i,\Db_{\dot\beta j}\}=-2i\delta^i_j
 \partial_{\alpha\dot\beta},\qquad
 \partial_{\alpha\dot\beta}=\sigma^\mu_{\alpha\dot\beta}
             \frac{\partial}{\partial x^\mu}.
\]
Derivatives of like chirality anticommute. We follow Part~I,
Eqs.~(3)--(7), including the factor $1/2$ in a spinor contraction,
\[
 (D_i)^2=\tfrac12D^{\alpha i}D_\alpha^i\quad
 \text{(no sum over $i$)},\qquad D^{ij}=\tfrac12D^{\alpha(i}D_\alpha^{j)} .
\]
The label in $(D_i)^2$ specifies the supersymmetry. Thus
$(D_2)^2=D^{22}$, whereas $D_\alpha^2$ is a single derivative. Parentheses
on a pair of indices denote symmetrization with unit weight.
We use the conjugate convention for barred derivatives and
$\epsilon_{12}=1$, $\epsilon^{ij}\epsilon_{jk}=\delta^i_k$ for the internal indices. In particular,
our $D^{ij}$ is half the operator denoted by $D^{ij}$ in
Ref.~\cite[Eq.~(3.2)]{KT}.

The Abelian field strength satisfies $\Db_{\dot\alpha i}W=0$
and the Bianchi identity $D^{ij}W=\Db^{ij}\Wb$. A bare vertical
bar denotes the lowest component, $W|=W(x,0,0)=\ph(x)$.
In functional derivatives we vary the chiral and antichiral
fields independently before imposing the Bianchi identity.
We drop total derivatives in spacetime and in superspace.

For repeated integrals we use the abbreviations of Part~I,
\[
 \IC[A]=\int\!\dd^4x\,\dd^4\theta\,A,\quad
 \IA[\bar A]=\int\!\dd^4x\,\dd^4\bar\theta\,\bar A,\quad
 \IF[B]=\int\!\dd^4x\,\dd^8\theta\,B .
\]
The subscripts $\mathrm C,\bar{\mathrm C},\mathrm F$ refer to the
chiral, antichiral and full superspace measures, respectively. The chiral projection is
$\IF[B]=\IC[\prB B]$ with $\prB=(\Db_1)^2(\Db_2)^2$ and
$\prD=(D_1)^2(D_2)^2$ its conjugate.

We expand the action in \(t=\sinh\gamma\),
\begin{equation}
 S=S_0+I,\qquad
 S_0=\tfrac18\big(\IC[W^2]+\IA[\bar W^2]\big),\qquad
 I=\sum_{n\ge1}t^n F_n,\qquad F_1=f .
\end{equation}
With $j=W\bar W$ and the bilinear tensors of Part~I, Eq.~(45),
the first interaction is
\begin{align}
 H&=-4K_{11}[W,\bar W],\qquad K=K_{33}[W^3,\bar W^3],\qquad
 Q_H=(H\cdot H)^{1/2},\qquad Q_H|\ne0, \nonumber\\
 f&=T_1+\Delta,\qquad T_1=2\IF[j^2/Q_H],\qquad
 \Delta=\alpha\IF[(H\cdot K)/Q_H^3],\qquad \alpha=-152/405 .
 \label{eq:seed}
\end{align}
As in Part~I, $D_{33}=\IF[H\cdot K/Q_H^3]$ denotes an
interaction built from $K_{33}$. The label $33$ counts the
powers of $W$ and $\Wb$ in that tensor. The dot contracts both
symmetric spinor pairs as in Part~I, Eq.~(47). At $\gamma=0$ we have $\dd
t/\dd\gamma=1$, so
$\partial_\gamma S|_{\gamma=0}=f$. The normalization of the
scalar kinetic term fixes $\alpha$ through
$-18-(405/8)\alpha=1$ (Sec.~\ref{sec:metric}).

We also expand the current in fluctuations about a constant
non-null electromagnetic field. We choose the positive square
root in $Q_H$. The scalar $W|$ may vanish. At each order in
$t$ and in the fluctuations only finitely many derivatives occur.

\paragraph{Spinor indices on $K_{mm}$.}
Each $K_{mm}$ has indices $\alpha\beta\dot\alpha\dot\beta$,
symmetric in each pair. A convenient way to display such a tensor
is to contract it with $y^\alpha y^\beta\bar y^{\dot\alpha}
\bar y^{\dot\beta}$, where $y,\bar y$ are constant commuting
spinors. We follow Part~I, Eq.~(10), and write
\[
 D^i(y)=y^\alpha D_\alpha^i,\qquad
 \bar D_i(\bar y)=\bar y^{\dot\alpha}\Db_{\dot\alpha i},\qquad
 p_y=y^\alpha\bar y^{\dot\alpha}\partial_{\alpha\dot\alpha}.
\]
Only the field is differentiated. For example,
\begin{align*}
 p_y^2W
 &=y^\alpha y^\beta\bar y^{\dot\alpha}\bar y^{\dot\beta}
       \partial_{\alpha\dot\alpha}\partial_{\beta\dot\beta}W,\\
 D^1(y)D^2(y)W
 &=y^\alpha y^\beta D^1_{(\alpha}D^2_{\beta)}W
   \equiv \Sc(y)W .
\end{align*}
The first expression contains two spacetime derivatives along
the same null direction. We reserve $\Box=\partial^\mu\partial_\mu$
for the contracted wave operator. In the second expression the
rightmost derivative acts first, with internal index $2$, followed
by the derivative with index $1$. Their Lorentz indices remain
symmetric. The triplet operator $D^{12}$ contracts those indices.
For an indexed treatment of the same spinor structure see
Ref.~\cite[Eqs.~(2.11)--(2.12)]{KRcurr}.

With $A=W^m$, $B=\Wb^m$ and $m=1,2,3$, Part~I, Eq.~(45), gives
\begin{align}
 K_{mm}[A,B](y,\bar y)={}&4m(m+1)\{(p_y^2 A)B+A(p_y^2 B)\}
       -8(m+1)^2(p_y A)(p_y B) \nonumber\\
 &+4i(m+1)\{(p_y D^i(y) A)\bar D_i(\bar y) B
                 -(D^i(y) A)p_y\bar D_i(\bar y) B\}\nonumber\\
 &+2(\Sc(y) A)(\bar{\Sc}(\bar y) B).
 \label{eq:tensor}
\end{align}
Here $\bar{\Sc}(\bar y)=\bar D_1(\bar y)\bar D_2(\bar y)$.
The repeated $i$ in the mixed term is summed over $1,2$.
Outside such contractions we display $K_{mm}$ without the
arguments $y,\bar y$. In the spinor basis $(00,01,11)$ a
symmetric pair $v$ gives the polynomial
$v_{00}y_0^2+2v_{01}y_0y_1+v_{11}y_1^2$, where $y_0,y_1$
denote the two entries of $y^\alpha$. Its contraction with
another pair $w$ is
\[
 v\cdot w=v_{00}w_{11}-2v_{01}w_{01}+v_{11}w_{00}.
\]
For tensors such as $H$ and $K$ we apply this rule to both pairs.
The primary transformation
of \eqref{eq:tensor} on independent chiral arguments is established
in Part~I, Sec.~5.

\paragraph{Functional variations.}
For a functional $A$ the subscripts in
$\delta A=\IC[A_W\,\delta W]+\IA[A_{\Wb}\,\delta\Wb]$
denote functional derivatives after integration by parts.
We abbreviate integrals of products of two such derivatives by
\begin{equation}
 s=f_W,\qquad
 \PP(A,B)=\IC[A_WB_W],\quad \bp(A,B)=\IA[A_{\Wb}B_{\Wb}].
 \label{eq:pairing}
\end{equation}
For example, varying $W$ gives $\delta H=-4K_{11}[\delta W,\Wb]$
and $\delta K=K_{33}[3W^2\delta W,\Wb^3]$. Thus the variation of $f$ is
\begin{align}
 \IC[s\,\delta W]=\IF\bigg[&
 \frac{4W\Wb^2\delta W}{Q_H}+\alpha\frac{H\cdot\delta K}{Q_H^3}
 \nonumber\\[-2pt]
 &+\left(\frac{\alpha K-2j^2H}{Q_H^3}
       -3\alpha\frac{(H\cdot K)H}{Q_H^5}\right)\cdot\delta H\bigg].
 \label{eq:variation}
\end{align}
Moving the derivatives off $\delta W$ and applying $\prB$ gives $s$.
When the quantity varied is itself a superfield $X$, we denote
its change in a chiral direction $V$ by
\[
 \dd_W X[V]=\left.\frac{\dd}{\dd\epsilon}
         X[W+\epsilon V,\Wb]\right|_{\epsilon=0}
\]
and use $\dd_{\Wb}$ for the conjugate variation.

\subsection{Terms fixed by duality}\label{sec:dual}
The free duality rotation acts as $W\mapsto e^{i\omega}W$,
$\Wb\mapsto e^{-i\omega}\Wb$ at fixed superspace coordinates.
The terms of charge $q$ are selected by
\[
 \Pi_q^W F_n=\int_0^{2\pi}\frac{\dd\omega}{2\pi}\,
   e^{-iq\omega} F_n[e^{i\omega}W,e^{-i\omega}\Wb].
\]
We omit the superscript $W$ when the field being rotated is clear.
The case $q=0$ gives the phase average. We treat $W$ and
$\Wb$ as independent in taking this average because the two
sides of the reduced Bianchi identity acquire opposite phases.
The invariant $Q_H$ carries no charge.

The dual chiral field strength $M$ is defined by
$iM=4S_W=W+4I_W$. The supersymmetric self-duality
equation \cite{KT,KTreview} and its expansion give
\begin{align}
 \ImPart\IC[W^2+M^2]&=0,\qquad
 \delta_0 I=-2i\{\PP(I,I)-\bp(I,I)\},\nonumber\\
 \Pi_q F_n&=-\frac{2}{q}\Pi_q\sum_{k=1}^{n-1}
 \{\PP(F_k,F_{n-k})-\bp(F_k,F_{n-k})\},\quad q\ne0 .
 \label{eq:charged}
\end{align}
Here $\delta_0$ generates the free duality rotation, so
$\delta_0\Pi_q=iq\Pi_q$. The second equality follows from the
first by substituting $W^2+M^2=-8WI_W-16I_W^2$. The last equation determines
all terms with $q\ne0$ from
lower orders. To specify the terms with $q=0$, define
\begin{equation}
 G=\Pi_0^W I,\qquad
 \Fs=\Delta/19=-\frac8{405}D_{33},\qquad \Fp=f-\Fs=T_1+18\Fs .
 \label{eq:responses}
\end{equation}
On a constant electromagnetic field with the other components
set to zero, $\Fp/\Vol=r$ and $\Fs$ vanishes. At quadratic order
in the scalar fluctuations, $\Fp$ gives zero and $\Fs$ gives
the kinetic term proportional to the Maxwell stress tensor,
with unit coefficient in the conventions of
Sec.~\ref{sec:normalization}. Section~\ref{sec:unique} determines the
coupling dependence
of $G$.

To test the flow at order $t$, we take $\Pi_0^W F_2=0$. We
derive this condition in Sec.~\ref{sec:prescription}.
Equation~\eqref{eq:charged} then gives
\begin{equation}
 F_2=\PP(f,f)+\bp(f,f),\qquad
 \partial_\gamma S=f+2tF_2+t^2(3F_3+f/2)+O(t^3).
 \label{eq:velocity}
\end{equation}
Thus only $f$ and $F_2$ enter the comparison at this order.

\subsection{The trace-free Ward identity}\label{sec:ward}
We normalize the current by its response to a variation of the
real vector prepotential \cite{MSW,Butter}. The variation
$\delta W=\prB D^{ij}\delta V_{ij}$ gives the functional derivative
$\EE_V^{ij}=\tfrac12D^{ij}W+D^{ij}I_W+\Db^{ij}I_{\Wb}$
with respect to $V_{ij}$ for a reduced field strength. Take
$\delta V_{ij}=2i(WL_{ij}-\Wb\bar L_{ij})$ for a local symmetric
parameter and its conjugate, with indices moved by $\epsilon_{ij}$.
Comparing $\delta S$ with $\IF[b_L J]$, where
$b_L=i(\Db^{ij}L_{ij}-D^{ij}\bar L_{ij})$, gives
\begin{equation}
 \Db^{ij}J=2W\mathcal E_V^{ij},\qquad
 D^{ij}J=2\Wb\mathcal E_V^{ij}.
 \label{eq:ward}
\end{equation}
Including a trace multiplet or redefining the prepotential would
change this off-shell identity.

At first order write
\begin{equation}
 J=j+tJ_1+O(t^2),\qquad J_1=2(\Wb s+W\bar s)+Y .
 \label{eq:split}
\end{equation}
Using chirality and the Bianchi identity in \eqref{eq:ward} gives
\begin{equation}
 \Db^{ij}Y=2(WD^{ij}s-sD^{ij}W),\qquad
 D^{ij}Y=2(\Wb\Db^{ij}\bar s-\bar s\Db^{ij}\Wb).
 \label{eq:Yward}
\end{equation}
In Sec.~\ref{sec:obstruction} we use \eqref{eq:Yward} for a
reduced chiral field strength. Section~\ref{sec:construct} also
requires the equations for $Y$ when $W$ and $\Wb$ are varied
independently. We derive them in Appendix~\ref{app:noether}.
We call a real local shift $\delta J$ an improvement if
$D^{ij}\delta J=\Db^{ij}\delta J=0$ identically.

\begin{center}
\small
\begin{tabular}{@{}llr@{}}
\toprule
\textbf{Symbols} & \textbf{Meaning in the flow} & \textbf{Equation}\\
\midrule
$I,\ G$ & Interaction $S-S_0$ and its phase average $\Pi_0^W I$ & \eqref{eq:responses}\\
$\Fp,\Fs$ & Interactions normalized by the photon and scalar kinetic terms & \eqref{eq:responses}\\
$A,B$ & Coefficients of $\Ff,\Tt$ in $s=f_W$ on constant fields & \eqref{eq:constant}\\
$D$ & Constant-field factor $(1-z^2)(1-w^2)$ & \eqref{eq:D}\\
$\LL,\ B_n$ & $\LL B_n$ improves the current at order $t^n$ & \eqref{eq:L}, \eqref{eq:Bn}\\
$\KK,\ \AAc$ & $\KK=\delta\RR/\delta J$ and the response $\AAc=\LL\KK$ & \eqref{eq:A}\\
$U,\ h$ & Auxiliary chiral field and its phase-invariant interaction & \eqref{eq:station}\\
$j,\ \Jb,\ J$ & Maxwell, Noether and improved supercurrents & \eqref{eq:Jb}, \eqref{eq:fullflow}\\
$A,B$ & Subscripts distinguishing the two copies of the fields & \eqref{eq:twocopy}\\
$(a,b), (A,B)$ & Electromagnetic amplitudes of $W,\Wb$ and $U,\Ub$ in Sec.~6.4 & \eqref{eq:photonlaw}\\
$C,\ g$ & Coefficients in $L_{\rm em}=Cx+gr$, with $C=\sqrt{1+g^2}$ & \eqref{eq:photonlaw}\\
$\beta$ & Scalar coefficient in $L_2=2(P+\beta\Sigma)$ & \eqref{eq:quadratic}\\
\bottomrule
\end{tabular}
\end{center}

\section{An off-shell obstruction from the auxiliary triplet}
\label{sec:obstruction}

Under a common rescaling of the fields at fixed coordinates,
two terms of the same mass dimension can scale differently. For $\lambda>0$
the Maxwell
current satisfies $j[\lambda W]=\lambda^2j[W]$. Since $f$ scales
in the same way, $\RR[j]=f$ implies $\RR[cj]=c f$ for $c>0$
when $j=W\Wb$.

\paragraph{Scaling assumptions.}
Consider an action satisfying \eqref{eq:seed} and \eqref{eq:velocity}.
Take $J$ to be real and local, with mass dimension two and zero
$R$ charge, and impose \eqref{eq:ward}. Assume Lorentz and
$SU(2)_R$ covariance, with no explicit superspace coordinates,
external scale or external tensor. We require $\RR[W\Wb]=f$ on
reduced field strengths and assume that the first derivative
of $\RR$ is continuous near the constant currents considered below. Under these
conditions either of the following scaling laws leads to a
discrepancy at order $t$ in the flow,
\begin{align}
 J_1[\lambda W,\lambda\Wb]&=\lambda^2J_1[W,\Wb],
                    &&\text{for the correction to }J, \label{eq:Jhom}\\
 \RR[cJ]&=c\,\RR[J] &&\text{for general }J.
 \label{eq:Rhom}
\end{align}
For \eqref{eq:Rhom} we also assume that the spacetime density of
$\RR$ has mass dimension four. The discrepancy persists arbitrarily
close to a purely magnetic background.

\subsection{Constant configurations}
It is useful to list the four Grassmann components of each
chirality in a fixed order. With spinor components numbered $0,1$,
we write
\[
 (\vartheta_0,\vartheta_1,\vartheta_2,\vartheta_3)
 =(\theta_1^0,\theta_1^1,\theta_2^0,\theta_2^1)
\]
and likewise for $\bar\vartheta_r$. Thus the single index
$r=0,\ldots,3$ stands for the pair $(i,\alpha)$, with
$r=2(i-1)+\alpha$. The internal index still takes the values
$i=1,2$. We place unbarred variables before barred ones and set
\[
 \Theta=\vartheta_0\vartheta_1\vartheta_2\vartheta_3,\quad
 \Zb=\bar\vartheta_0\bar\vartheta_1\bar\vartheta_2\bar\vartheta_3,
 \qquad \Omega=\Theta\Zb .
\]
Normalize the Grassmann integrals of $\Theta$ and $\Zb$ to one and set
\begin{align}
 \Ff&=-\vartheta_0\vartheta_2-\vartheta_1\vartheta_3, &\Tt&=\vartheta_0\vartheta_1+\vartheta_2\vartheta_3,\nonumber\\
 \Fb&= \bar\vartheta_0\bar\vartheta_2+\bar\vartheta_1\bar\vartheta_3, &\Tb&=-\bar\vartheta_0\bar\vartheta_1-\bar\vartheta_2\bar\vartheta_3 .
 \label{eq:forms}
\end{align}
These definitions give $\Ff^2=-2\Theta$, $\Tt^2=2\Theta$ and
$\Ff\Tt=0$, with the analogous relations for the barred fields.
Here $\Ff$ describes the electromagnetic field and $\Tt$ selects a
real direction of the auxiliary triplet. Start with independent
amplitudes
\[
 W=a\Ff+X\Tt,\qquad \Wb=b\Fb+Y_{\rm a}\Tb,\qquad
 z=X/a,\quad w=Y_{\rm a}/b .
\]
The amplitude $b$ multiplies the conjugate electromagnetic field. All spacetime
derivatives vanish and the symmetric spinor derivatives in
\eqref{eq:tensor} annihilate $\Tt$ and $\Tb$, so $Q_H=16ab$.
Both $W^3$ and $\Wb^3$ vanish. Hence $K_{33}$ and its first
variation vanish, and we obtain
\begin{align}
 L:=f/\Vol&=\tfrac12 ab(1-z^2)(1-w^2),\nonumber\\
 s=A\Ff+B\Tt,\qquad
 A&=-\tfrac12\partial_a L=-\tfrac b4(1+z^2)(1-w^2),\quad
 B=\tfrac12\partial_X L=-\tfrac b2z(1-w^2).
 \label{eq:constant}
\end{align}
Here $\Vol$ is the spacetime volume. The partial derivatives
act on $L(a,b,X,Y_{\rm a})$, keeping the other three amplitudes
fixed. In particular $z=X/a$ changes when $a$ varies. On these fields $s=f_W$ is
constant in spacetime. Its $R$ charge allows only terms quadratic
in the chiral coordinates. Covariance restricts these terms to
$\Ff$ and $\Tt$, so differentiating $L$ with respect to $a$ and $X$
determines $s$.

Now impose $a=e^{i\phi_F},\ b=e^{-i\phi_F}$ and
$X=Y_{\rm a}=\xi$ real. The variables
\begin{equation}
 u=\xi^2,\qquad c=\cos(2\phi_F),\qquad
 D=(1-z^2)(1-w^2)=1-2uc+u^2
 \label{eq:D}
\end{equation}
give $L=D/2$. Here the unindexed $D$ denotes the real factor in \eqref{eq:D}. For $c=0$ the electric and magnetic fields
are parallel and equal in magnitude, so the background is non-null. From
$\PP(f,f)/\Vol=2(B^2-A^2)$ and its conjugate,
\begin{equation}
                  2F_2/\Vol=-cD^2/2 .
 \label{eq:F2}
\end{equation}

\subsection{The Ward identity on constant fields}
We use $(r,s)$ to denote terms with $r$ unbarred and $s$ barred
Grassmann coordinates. Write the $(2,2)$ part of $Y$ in the order
$\Ff\Fb,\Tt\Fb,\Ff\Tb,\Tt\Tb$. For $j=W\Wb$ the corresponding
coefficients are $\Gamma=(1,z,w,u)$. Let $y_F(\xi,\phi_F)$
be the coefficient of $\Ff\Fb$ in $Y$. Equation~\eqref{eq:Yward}
gives
\begin{equation}
 Y_{(2,2)}=(y_F,\,2(b\bar B-\xi\bar A),\,2(aB-\xi A),\,0)
       =(y_F,-wD/2,-zD/2,0).
 \label{eq:YY}
\end{equation}
For example, the coefficient of $\Tt$ in $WD^{ij}s-sD^{ij}W$
cancels, leaving $(aB-\xi A)\Ff D^{ij}\Tt$. To see what the Ward
identity leaves undetermined, apply the three $D^{ij}$ at zero
momentum to a general polynomial in the four $\vartheta_r$. All three
derivatives annihilate constants, terms linear in $\vartheta_r$ and the
spin-one part of the quadratic terms. No cubic or quartic term
survives all three conditions. The barred derivatives give the
same result for $\bar\vartheta_r$. Zero $R$ charge requires equal numbers of
unbarred and barred coordinates. A term with one of each would require a Lorentz
vector, which cannot be formed from these constant fields. This
leaves $y_F$ and the lowest component $m=Y|$.

Under \eqref{eq:Jhom} one also has $m=0$. Each nonzero background
field has mass dimension two. An expression that scales as the
square of these fields has dimension four, so it must multiply four
Grassmann coordinates to contribute to a current of dimension two.

To determine $y_F$, vary the real triplet with frequency $\omega$
and zero spatial momentum. Its momentum bispinor is
$k_{\alpha\dot\alpha}=\omega(\sigma^0)_{\alpha\dot\alpha}$,
with $\sigma^0$ the unit matrix. To first order in $\omega$ we
use the spinor derivatives on the varied field,
\[
 \mathcal D_r=\partial_{\vartheta_r}-\omega \bar\vartheta_r,\qquad
 \overline{\mathcal D}_r=-\partial_{\bar\vartheta_r}+\omega \vartheta_r,\qquad
 K_0=\mathcal D_0\mathcal D_1,\qquad \bar K_0=-\overline{\mathcal D}_0\overline{\mathcal D}_1 .
\]
Here the Grassmann derivatives act from the left. For example
$\mathcal D_2$ represents $D^2_0$, the first
spinor component of the second supersymmetry. In this frame
$K_0=D^{11}$ and $\bar K_0=\Db^{22}$. A prime
denotes $\partial_\xi$ at fixed $a,b$. To first order in
$\omega$, the chiral variations of $W$ and $s$ are $\Tt$
and $A'\Ff+B'\Tt$, respectively, each multiplied by
$e^{-\omega\sum_{r=0}^3 \vartheta_r \bar\vartheta_r}$. The exponent changes sign for the
barred fields. A single spacetime derivative leaves one unpaired index
of each chirality and hence cannot contribute to these
integer-spin coefficients.

The commutator is
$[K_0,\bar K_0]=-2\omega(\partial_{\vartheta_0}\partial_{\bar\vartheta_0}
+\partial_{\vartheta_1}\partial_{\bar\vartheta_1})+O(\omega^2)$.
We write $[M]P$ for the coefficient of a monomial $M$ in $P$,
with the Grassmann factors ordered as above. Take the coefficient of $\omega \vartheta_2\bar\vartheta_2$. Then
\begin{align}
 [\omega \vartheta_2\bar\vartheta_2]\,[K_0,\bar K_0]\,\delta Y&=2y_F',\nonumber\\
 [\omega \vartheta_2\bar\vartheta_2]\,K_0\,\delta(\bar K_0Y)&=4(-aA'+\xi B'-B),\nonumber\\
 [\omega \vartheta_2\bar\vartheta_2]\,\bar K_0\,\delta(K_0Y)&=-4(-b\bar A'+\xi\bar B'-\bar B).
 \label{eq:hward}
\end{align}
Only the photon term in \eqref{eq:YY} contributes to the first line.
For the second, insert $2\,\delta(W\mathcal D_2\mathcal D_3s-s\mathcal D_2\mathcal D_3W)$ with $\omega$
on the varied factor only. The term in $\mathcal D_2\mathcal D_3\delta s$ containing
$\omega \bar\vartheta_2$ is $\omega(2A'\vartheta_1-B'\vartheta_2)\bar\vartheta_2$. Applying $\mathcal D_0\mathcal D_1$
gives the indicated result. Subtracting the last two lines yields
\begin{equation}
 y_F'=4\Ree(-aA'+\xi B'-B)
     =4\Ree\left[\frac{\xi}{2}\left(\frac ba-\frac ab\right)\right]=0 .
 \label{eq:hzero}
\end{equation}
For a local current the commutator already supplies one power of
$\omega$, so we need only the zero-frequency part of $\delta Y$.

Now assume \eqref{eq:Rhom}. At $\Gamma$ the derivative of
$\RR/\Vol$ with respect to a constant shift of $J|$ has mass
dimension two. Equation~\eqref{eq:Rhom} makes this derivative
invariant under a common rescaling of the four $(2,2)$
coefficients. All four have dimension four, so their ratios
cannot give a quantity of dimension two without another scale.
The derivative must vanish. Thus under either \eqref{eq:Jhom}
or \eqref{eq:Rhom} the lowest component $m$ makes no contribution
to the flow at order $t$.

For a variation $X$ of the supercurrent we write
$\RR'[j](X)=\left.\partial_\epsilon\RR[j+\epsilon X]\right|_{\epsilon=0}$.
The second variation $\RR''[j](X,Y)$ is the coefficient of
$\epsilon\delta$ in $\RR[j+\epsilon X+\delta Y]$.
At $\xi=0$ the bilinear in \eqref{eq:split} is $-c\,j$ and
\eqref{eq:F2} gives $-c/2$. Rescaling the physical field
strength gives $\RR'[j](j)=f$. The photon flow therefore requires
$y_F(0)=0$, and \eqref{eq:hzero} gives $y_F=0$ for every $\xi$.

\subsection{Dependence on the electromagnetic phase}
Adding $2(\Wb s+W\bar s)$ to $Y$ gives, with $e_0=(1,0,0,0)$,
\begin{equation}
                (J_1)_{(2,2)}=2(u-c)\Gamma+cD e_0 .
 \label{eq:ray}
\end{equation}
For example, $B+\bar B=\xi(u-c)$ fixes the last three coefficients.
At $\phi_F=\pi/4$ we have $c=0$, so $(J_1)_{(2,2)}=2u\Gamma$.
The change in $\RR$ is therefore fixed by $\RR[W\Wb]=f$.
Writing $[t]$ for the coefficient of $t$, we obtain from
\eqref{eq:F2} and \eqref{eq:ray}
\begin{equation}
 \boxed{\left.\frac{[t](\RR[J]-\partial_\gamma S)}{\Vol}
                   \right|_{\phi_F=\pi/4}=\xi^2(1+\xi^4).}
 \label{eq:obstruction}
\end{equation}
This discrepancy vanishes at $\xi=0$, the solution of the
auxiliary equation on the photon branch.

The same obstruction occurs near a purely magnetic field.
For general constant $(2,2)$ coefficients $j_0,j_1,j_2,j_3$ define
\begin{equation}
 R_b=\frac{j_0^2-j_1^2-j_2^2+j_3^2}{2j_0},\qquad
 \psi=j_3-\frac{j_1j_2}{j_0}.
 \label{eq:rb}
\end{equation}
When $\xi\ne0$, varying the overall electromagnetic amplitude, the
phase and the triplet produces all nearby values of $j_i$ satisfying
$\psi=0$. For these currents $\RR/\Vol=R_b$. To first order in
the variations of $j_i$, the only possible additional term is
$b_\Gamma\delta\psi$, where
$b_\Gamma=\partial_{j_3}(\RR/\Vol-R_b)|_\Gamma$.
For the variation \eqref{eq:ray} we have $\delta\psi=ucD$ and
$\partial_{j_0}R_b|_\Gamma=(1+2uc-u^2)/2$. The discrepancy becomes
\begin{equation}
                  uD(1+c\,b_\Gamma).
 \label{eq:magnetic}
\end{equation}
Cancellation would require $b_\Gamma=-1/c$. As $\xi\to0$, all
phases give $\Gamma\to e_0$. Choosing two nearby phases with
different $c$ would give two different limits for the same
derivative at $e_0$. This contradicts continuity.

\section{A supercurrent improvement without a compensator}
\label{sec:construct}

\subsection{The deformation in terms of the supercurrent}
We drop the scaling assumptions \eqref{eq:Jhom} and
\eqref{eq:Rhom} and keep the mass dimension of $J$ equal
to two. We use the symmetric spinor derivatives introduced
in Sec.~\ref{sec:setup}, $\Sc(y)=y^\alpha y^\beta\Sc_{\alpha\beta}$,
to define the improvement operator
\begin{equation}
 \Sc_{\alpha\beta}=D^1_{(\alpha}D^2_{\beta)},\qquad
 \LL=-\tfrac13\Ree(\Sc^{\alpha\beta}\prB\Sc_{\alpha\beta}).
 \label{eq:L}
\end{equation}
Here $\Ree$ averages the operator and its conjugate on a real
superfield. Up to normalization, $\LL$ is the differential
operator in the linearized $\Ntwo$ super-Bach tensor
\cite[Eqs.~(2.12)--(2.13)]{Butter} and \cite[Eqs.~(4.22)--(4.23)]{KRTgeometry}.
Integration by parts moves $\LL$ from one factor to
the other without a sign change. The identities
$D^{ij}\LL=\Db^{ij}\LL=0$ ensure that $\LL B$ is an improvement
for any real local $B$. To verify them, first note that
$D^{ij}\Sc_{\alpha\beta}=0$ by antisymmetry of the four undotted
derivatives. Commuting $\Db^{ij}$ through $\Sc$ to $\prB$ leaves
only the double anticommutator, whose symmetric spinor part
vanishes. Complex conjugation gives the remaining identities.
We fix the normalization using
$\Sc^{\alpha\beta}\Sc_{\alpha\beta}\Theta=-3$. Thus
$\LL(\Omega b_0)|=b_0$ for an ordinary function $b_0(x)$.

We need three local expressions built entirely from derivatives
of $J$. Denote them by $\pr[J]$, $H_{\rm rec}[J]$ and
$K_{\rm rec}[J]$, and put $Q_{\rm rec}^2=H_{\rm rec}\cdot H_{\rm rec}$.
For a current of the form $X\bar X$ we require
\begin{equation}
 \pr[X\bar X]=X\bar X,\qquad
 H_{\rm rec}[X\bar X]=H[X],\qquad K_{\rm rec}[X\bar X]=K[X]
 \label{eq:rec}
\end{equation}
for independent chiral and antichiral superfields $X,\bar X$
near the chosen electromagnetic background. All three expressions must be
insensitive to a constant
shift of $J|$. This excludes the choice $\pr[J]=J$.

Define the real tensor $T[J]$ and the scalar $\normQ$ by
\begin{equation}
 T_{\alpha\beta\dot\alpha\dot\beta}[J]
   =-8\Ree(\Sc_{\alpha\beta}\bar{\Sc}_{\dot\alpha\dot\beta}J),
 \qquad \normQ^2=T[J]\cdot T[J].
 \label{eq:T}
\end{equation}
We order the dotted derivatives as the conjugates of the undotted
ones so that $T$ agrees with $H$ on a purely electromagnetic
background. In particular $\normQ|=16ab$ on the configurations of
Sec.~\ref{sec:obstruction}. For general fields $T[J]$ denotes a superspace
descendant.
We make no assumption that its lowest component equals the
Hilbert stress tensor.

Appendix~\ref{app:rec} derives \eqref{eq:rec}. Two unbarred and
two barred spinor derivatives of $J$ determine the electromagnetic
spinors up to their relative normalization. Two derivatives of
either chirality then determine the scalar factors. Three of each
chirality determine the spacetime derivative of the relative
normalization. Repeating these steps gives the higher orders in
the fluctuations without dividing by the scalar expectation value.

First define the part of $\RR$ that reproduces $f$ for $J=W\Wb$,
\[
 \BB[J]=\IF\!\left[\frac{2J^2}{Q_{\rm rec}}+
        \alpha\,\frac{H_{\rm rec}\cdot K_{\rm rec}}{Q_{\rm rec}^3}\right].
\]
We choose the coupling-independent functional
\begin{equation}
 \boxed{\displaystyle
 \RR[J]=\BB[J]+\IF\!\left[\frac{16J^2}{\normQ^{3/2}}
                                   (J-\pr[J])\right].}
 \label{eq:R}
\end{equation}
Appendix~\ref{app:rec} defines $\pr,H_{\rm rec},K_{\rm rec}$
by taking real parts before we vary the chiral and antichiral
fields independently. We choose the branches of $Q_{\rm rec}$
and $\normQ$ with positive lowest components on the reference
background. Both integrands are then real for real $J$.
Equation~\eqref{eq:rec} gives
$\RR[W\Wb]=f$. Under $J\mapsto cJ$, the first term in $\RR$ scales
as $c$ and the second as $c^{3/2}$. Both integrands have dimension
zero.

A constant shift of $J|$ must affect the flow already at first
order. The difference $J-\pr[J]$ detects this shift and vanishes
on every chiral product. Keeping the factor $J^2$ and using
$\normQ$ as the only scale in the correction is a choice. Within
this class we may take
\[
 \frac{J^2}{\normQ}\,
 F\!\left(\frac{J-\pr[J]}{\sqrt{\normQ}}\right),
 \qquad F(0)=0,\qquad F'(0)=16\kappa\ne0 .
\]
Only $F'(0)$ enters the first variation at $W\Wb$. We use the
linear function with $\kappa=1$ in \eqref{eq:R}. A nonzero
$F''(0)$ can change the second variation in \eqref{eq:secondstep}
and hence $B_2$. Higher powers can likewise change later
improvements. At fixed \eqref{eq:currentcondition} the action
is unchanged provided the modification is local, regular near the
background, preserves $\RR[W\Wb]=f$ and has $\AAc[j]|\ne0$ as
defined below (Sec.~\ref{sec:unique}).

\subsection{Variation of the deformation under an improvement}
Define the functional derivative $\KK[J]$ and the superfield $\AAc[J]$ by
\begin{equation}
 \delta\RR[J]=\IF[\KK[J]\,\delta J],\qquad
 \AAc[J]=\LL\KK[J].
 \label{eq:A}
\end{equation}
In particular $\RR'[J](\LL B)=\IF[\AAc[J]B]$ by integration
by parts. Thus $\AAc$ measures the change of the flow under an
improvement. The variation includes the dependence of both electromagnetic spinors
on $J$. On the background $j_F=ab\,\Ff\Fb$ we find
\begin{equation}
                     \AAc[j_F]|=\sqrt{ab}\ne0 .
 \label{eq:response}
\end{equation}
Vary $J$ by $\LL(\Omega b_0)$. Integration by parts gives
$\int\dd^4x\, b_0\AAc[j_F]|$. Since the background is constant,
all terms containing derivatives of $b_0$ integrate to zero.
We may therefore take $b_0$ constant. Only $J|$ changes. In
$\BB$ the variation of $J^2$ contains just two unbarred and two
barred coordinates, so its full superspace integral vanishes. In the second
term of \eqref{eq:R}, $J-\pr[J]$ vanishes before variation.
Its variation is $b_0$, multiplied by
\[
             \frac{16 j_F^2}{(16ab)^{3/2}}
             =\sqrt{ab}\,\Omega,
\]
which proves \eqref{eq:response}. The reciprocal of $\AAc[j]$
therefore has a local expansion in the fluctuations. No inverse
differential operator is needed.

\subsection{The flow at first order for the full multiplet}
Let $Y_f=\YY[f]$ be the real solution of \eqref{eq:Yward} obtained by the
Noether procedure in Appendix~\ref{app:noether}. Define
\begin{equation}
 B_1=-\frac{\KK[j]Y_f}{\AAc[j]},\qquad
 J_1=2(\Wb s+W\bar s)+Y_f+\LL B_1 .
 \label{eq:impr1}
\end{equation}
The last term preserves \eqref{eq:ward}. Integrating by parts gives
\begin{equation}
 \RR'[j](Y_f+\LL B_1)
       =\IF[\KK[j]Y_f+\AAc[j]B_1]=0 .
 \label{eq:shape}
\end{equation}
For the remaining terms, substitute $X=W+2\epsilon s$ and its
conjugate in \eqref{eq:rec} and \eqref{eq:R}. Differentiating
at $\epsilon=0$ with $s$ fixed gives
\begin{equation}
 \RR'[j]\big(2\Wb s+2W\bar s\big)
        =2\IC[s^2]+2\IA[\bar s^2]=2F_2 .
 \label{eq:first}
\end{equation}
The shifted chiral field need not satisfy the reduced Bianchi
identity. This is why we required \eqref{eq:rec} for independent
chiral and antichiral fields. Together, \eqref{eq:shape} and
\eqref{eq:first} establish \eqref{eq:flow} through order $t$
for the full multiplet, to all orders in the fluctuations and
without using field equations.

For the constant fields of Sec.~\ref{sec:obstruction}
we can evaluate the improvement explicitly. For a current with only $(2,2)$
terms,
the construction uses $j_0$ and the two mixed coefficients $j_1,j_2$.
The component $j_3\Tt\Tb$ drops out of both
electromagnetic projections. Thus $Q_{\rm rec}=16j_0$,
$K_{\rm rec}=0$, and $[\Omega]J^2=4(j_0^2-j_1^2-j_2^2+j_3^2)$.
The extra term in \eqref{eq:R} vanishes on these currents because
$\pr[J]|=J|=0$. Consequently $\RR/\Vol=R_b$ in \eqref{eq:rb}.
On the configuration \eqref{eq:D} a constant shift $\delta J|$ changes $\RR/\Vol$ by
$D\,\delta J|$, as in \eqref{eq:response}. On these backgrounds the
Noether current has $y_F=0$ (Appendix~\ref{app:noether}). Before the
improvement the discrepancy is $uD$ by \eqref{eq:magnetic}. Since
$\LL B_1$ changes only the lowest component on constant fields,
\eqref{eq:shape} gives
\begin{equation}
                         (\LL B_1)|=-u=-\xi^2 .
 \label{eq:bottom}
\end{equation}
Restoring the photon amplitude $a_0>0$ and writing $X=a_0\xi$,
the excess in the flow is $a_0^2uD=DX\,\partial_X L_{0,\rm aux}$,
where $L_{0,\rm aux}=X^2/2$. This explains why eliminating the
triplet hides it. The shift $-X^2/a_0$ has dimension two but
scales linearly with the fields. It therefore violates \eqref{eq:Jhom}. The term
proportional to $c^{3/2}$ in $\RR[cJ]$ violates \eqref{eq:Rhom}.

\section{The supercurrent flow at higher orders}
\label{sec:all}

\subsection{The auxiliary chiral superfield and the two phase rotations}
We introduce the auxiliary chiral superfield $U$ of
Refs.~\cite{kuzenko,partI} with the normalization
\begin{align}
 U&=W+2I_W,\qquad
 h[U,\Ub]=I[W,\Wb]+\IC[I_W^2]+\IA[I_{\Wb}^2],\nonumber\\
 p&=h_U=I_W,\qquad W=U-2p .
 \label{eq:station}
\end{align}
The superfield $U$ corresponds to the chiral scalar $\eta$ of
Ref.~\cite[Eqs.~(4.15)--(4.17)]{kuzenko}. We reserve $\eta$
for the second Grassmann coordinate in the $\mathcal N=1$
reduction. The auxiliary triplet is a component of $W$.
The subscript $U$ on $h$ denotes a chiral functional derivative.
There is a conjugate equation for $\Wb$. Varying the last two terms
in $h$ gives $\IC[I_W\delta(U-W)]$ and its conjugate. For a variation
of the interaction this implies
\begin{equation}
                    \delta h\big|_U=\delta I\big|_W .
 \label{eq:envelope}
\end{equation}
We integrate by parts in all functional derivatives. We solve
\eqref{eq:station} for $U$ order by order in $t$,
starting with $U=W$.
This change of variables introduces no new physical field or constraint.

Substituting $W=U-2p$, $iM=U+2p$ into the self-duality equation gives
$\ImPart\IC[Up]=0$. This is precisely invariance of $h$ under
$U\mapsto e^{i\omega}U$. Under this rotation $p$ has charge $-1$.
We denote by $\Jb$ the Noether current before improvement.
We choose it invariant under the same rotation,
\begin{equation}
 \Jb=U\Ub-4p\bar p+\YY[h],\qquad
 \Db^{ij}\YY[h]=2(UD^{ij}p-pD^{ij}U).
 \label{eq:Jb}
\end{equation}
Appendix~\ref{app:noether} constructs $\YY[h]$ and derives the
conjugate equation. The first two terms of $\Jb$ sum to
$W\Wb+2(\Wb I_W+WI_{\Wb})$. Moreover,
$UD^{ij}p-pD^{ij}U=WD^{ij}I_W-I_WD^{ij}W$.
Thus \eqref{eq:Jb} satisfies \eqref{eq:ward} for a reduced
chiral field strength.
We will add $\LL B$, where $B$ is invariant under the phase rotation
of $U$.

To compare the two rotations, take any $X[U,\Ub]$ invariant under
the rotation of $U$. At fixed $h$ define
\begin{equation}
 \TT_h X=\Pi_0^W X[U(W,\Wb),\Ub(W,\Wb)] .
 \label{eq:transfer}
\end{equation}
In \eqref{eq:transfer} we first express $U,\Ub$ in terms of
$W,\Wb$, average over the phase of $W$, and relabel the result
as a functional of $U,\Ub$. To see why the two rotations differ,
consider $U=W+2t f_W+O(t^2)$. Replacing one $W$ by $f_W$
changes the charge by $-2$, and the conjugate replacement
changes it by $+2$. Both first-order terms vanish on averaging.
Thus $\TT_h X=X+O(t^2)$. At each order we can recover $X$ by
subtracting the known contributions from lower orders.

We differentiate with respect to the coupling $\gamma$.
The fields held fixed depend on the functional,
\[
 \dot h|_U=\left.\frac{\partial h[U,\Ub;\gamma]}{\partial\gamma}
         \right|_{U,\Ub},\qquad
 \dot G=\left.\frac{\partial G[W,\Wb;\gamma]}{\partial\gamma}
         \right|_{W,\Wb}.
\]
Since $t=\sinh\gamma$, we have $\partial_\gamma=\cosh\gamma\,\partial_t$.
Equation~\eqref{eq:envelope} gives
\begin{equation}
          \dot G=\TT_h(\dot h|_U),\qquad
          \dot h|_U=\TT_h^{-1}\dot G,\qquad G=\Pi_0^W I .
 \label{eq:invert}
\end{equation}
For a given $h$ the average determines $\dot h|_U$ uniquely.
If two expressions first differ at order $t^n$, we may put
$U=W$ in the coefficient of their difference at that order.
This coefficient is invariant under the phase rotation of $U$.
The average over the phase of $W$ therefore leaves it unchanged,
so it must vanish if the two averages agree.

\subsection{The second-order correction to the phase average}
To count the chiral and antichiral substitutions separately, introduce
two independent parameters $\lambda,\bar\lambda$ in $W=U-2\lambda p$, $\Wb=\Ub-2\bar\lambda\bar p$ and eliminate
$U,\Ub$ from
\begin{equation}
 I_{\lambda,\bar\lambda}=h-\lambda\IC[p^2]-\bar\lambda\IA[\bar p^2]
        =\sum_{i,j\ge0} \lambda^i\bar\lambda^j\,\mathcal C_{ij}(h).
 \label{eq:lm}
\end{equation}
As in \eqref{eq:envelope}, at fixed $W,\Wb$,
$\partial_\lambda I_{\lambda,\bar\lambda}=\PP(I_{\lambda,\bar\lambda},I_{\lambda,\bar\lambda})$ and
$\partial_{\bar\lambda} I_{\lambda,\bar\lambda}=\bp(I_{\lambda,\bar\lambda},I_{\lambda,\bar\lambda})$.
Thus $\mathcal C_{00}=h$, and for $i>0$
\begin{equation}
 i\,\mathcal C_{ij}
 =\sum_{\substack{a+c=i-1\\ b+d=j}}
           \PP(\mathcal C_{ab},\mathcal C_{cd}) .
 \label{eq:pairseries}
\end{equation}
Use the barred equation for $i=0,j>0$. The coefficient of $\lambda^i\bar\lambda^j$
has charge $q=2(j-i)$ and contains $i+j+1$ factors of $h$. Thus
\begin{equation}
 G=h+\mathcal C_{11}(h)+\cdots,\qquad
 \mathcal C_{11}(h)=2\PP(h,\bp(h,h)),\qquad
 \TT_h X=X+\sum_{i\ge1}\mathcal C_{ii}'(h)X .
 \label{eq:paired}
\end{equation}
Here $\mathcal C_{ii}'(h)X$ is the term linear in $\epsilon$
in $\mathcal C_{ii}(h+\epsilon X)$, with the factor $\epsilon$
removed. For the last equality vary $h$ by $X$ in \eqref{eq:lm}. The terms
proportional to $\delta U$ and $\delta\Ub$ cancel as in
\eqref{eq:envelope}. Only terms with equal numbers of chiral and antichiral
substitutions ($i=j$) survive the average.

For example, if $F_1=f$ and $\Pi_0^W F_2=0$, then
$h=tf+O(t^3)$. Since $\mathcal C_{11}(f)$ is cubic in $f$,
$\mathcal C_{11}'(f)f=3\mathcal C_{11}(f)$. Hence
\begin{equation}
 \TT_h f=f+3t^2\mathcal C_{11}(f)+O(t^4),\qquad
 \mathcal C_{11}(f)=2\PP(f,\bp(f,f)).
 \label{eq:V2}
\end{equation}
This change of variables contributes to the second
improvement even before $F_3$ is known.

\paragraph{The terms with $q=\pm 2(n-1)$ at order $t^n$.}
The pairing $\PP$ lowers the sum of the two charges by two,
while $\bp$ raises it by two. Starting from $q=0$ for $f$,
\eqref{eq:charged} gives $|q|\le 2(n-1)$. Only $\PP$ acting on
the terms with the most negative charges can give $q=-2(n-1)$.
Thus $G_n^-=\Pi_{-2(n-1)}F_n$ satisfies
\begin{equation}
 (n-1)G_n^-=\sum_{k=1}^{n-1}\PP(G_k^-,G_{n-k}^-),\qquad G_1^-=f .
 \label{eq:largest}
\end{equation}
Equivalently, $G_n^-=\mathcal C_{n-1,0}(f)$ by \eqref{eq:pairseries}.
Complex conjugation gives the terms with $q=+2(n-1)$.

\subsection{Determining the next interaction from the current}
\label{sec:iteration}

We write $[t^n]$ for the coefficient of $t^n$ in a series.
Using $[t^n](\dot h|_U)$ to construct the current would require
the next coefficient of $h$. We fix $\RR$ by \eqref{eq:R} and impose
\begin{equation}
              \Pi_0^W\RR[J]=\mathcal V[S] .
 \label{eq:condition}
\end{equation}
Here $\mathcal V[S_0]=f$. Section~\ref{sec:prescription}
specifies this average from two variations of the current,
using only $F_1,\ldots,F_n$ at order $t^n$.

Given a self-dual action through $t^n$, $n\ge1$, compute
$U,p,h,\Jb$ to that order by \eqref{eq:station} and
\eqref{eq:Jb}. Put $j_U=U\Ub$ and include only the improvements of orders $1$ through $n-1$.
This is the meaning of the subscript $<n$ in
\begin{align}
 J_{<n}&=\Jb+\LL\sum_{k=1}^{n-1}t^k B_k[U,\Ub],\nonumber\\
 E_n&=[t^n]\left\{\mathcal V[S]-\Pi_0^W\RR[J_{<n}]\right\}.
 \label{eq:Xn}
\end{align}
Substitute $U(W,\Wb)$ before averaging. Subtract the two full
superspace densities and average to obtain a real invariant
$\ell_n$ with $\IF[\ell_n]=E_n$. For $n=1$, $[t]\mathcal V=0$
and integration by parts gives $\ell_1=-\KK[j]Y_f$ as in
\eqref{eq:impr1}. Replace $W,\Wb$ by $U,\Ub$ in $\ell_n$ and set
\begin{equation}
 \boxed{\quad B_n[U,\Ub]=\frac{\ell_n[U,\Ub]}{\AAc[j_U]},
 \qquad J_{\le n}=J_{<n}+t^n\LL B_n[U,\Ub] .\quad}
 \label{eq:Bn}
\end{equation}
The new improvement is invariant under the phase rotation of $U$.
Since it already carries a factor $t^n$, we may set $U=W$ in
this term when calculating the coefficient of $t^n$. Thus
\begin{equation}
 [t^n]\big(\RR[J_{\le n}]-\RR[J_{<n}]\big)
 =\IF[\KK[j]\LL B_n]=\IF[\AAc[j]B_n]=E_n .
 \label{eq:responseorder}
\end{equation}
This fixes \eqref{eq:condition} through $t^n$ without affecting
\eqref{eq:ward} or any lower order. The division is local by
\eqref{eq:response}. The mass dimensions of $\KK,\AAc,\ell_n$
are $-2,2,0$, respectively, so $\LL B_n$ has dimension two. The powers of $t$ label the orders of
the improvement. Neither $\RR$ nor the normalization
\eqref{eq:currentcondition} contains an explicit coupling.
Using $\partial_\gamma=\sqrt{1+t^2}\,\partial_t$ gives
\begin{equation}
 \boxed{\displaystyle (n+1)F_{n+1}
          =[t^n]\left(\frac{\RR[J_{\le n}]}{\sqrt{1+t^2}}\right).}
 \label{eq:next}
\end{equation}
At $n=0$, $J_{\le0}=j$ gives $F_1=f$. Throughout we average
on independent chiral arguments before imposing the Bianchi identity.

\subsection{Preservation of duality and the Ward identity}
\label{sec:preserve}

To check self-duality at order $t^{n+1}$, write
\eqref{eq:charged} as
\[
 \mathcal D(I)=\delta_0 I+2i\{\PP(I,I)-\bp(I,I)\}=0 .
\]
Set $X=\RR[J_{\le n}]$. By \eqref{eq:next}, $\dot I=X$ through
order $n$. Differentiating to this order gives
\begin{equation}
 \dot{\mathcal D}=\delta_0 X+
                4i\{\PP(I,X)-\bp(I,X)\}.
 \label{eq:propagate}
\end{equation}
This is the variation of $X$ under $\delta W=i(W+4I_W)$
and its conjugate. Through $t^n$, self-duality makes $h$
invariant under $\delta U=iU$. Then $\delta p=-ip$ and
$W=U-2p$ give precisely this $\delta W$. Since $\Jb$ and
$\LL B_k$ are invariant, \eqref{eq:propagate} implies
$(n+1)[t^{n+1}]\mathcal D=0$, including the terms with $q=0$.

In Sec.~\ref{sec:prescription} the average is a sum of $T_1$
and $\Delta$ with field-independent coefficients. Its terms
are superconformal. The products $\PP,\bp$ generating the
$q\ne0$ terms preserve this property, since differentiating
a superconformal invariant with respect to a weight-one chiral
field gives a weight-one derivative in the chiral measure.
Solving \eqref{eq:paired} for $h$ uses the same products.
We can therefore use the Noether variations in
\eqref{eq:Ypair} to obtain $\YY[h]$ at the next order.

Conversely, for any self-dual series with $\dot G=\mathcal V[S]$,
\eqref{eq:invert} and \eqref{eq:condition} give
$\TT_h(\dot h|_U-\RR[J])=0$. Both terms are invariant under
the phase rotation of $U$. By the argument following \eqref{eq:invert}, the
equality of their averages implies $\dot h|_U=\RR[J]$.
Equation~\eqref{eq:envelope} gives the integrated off-shell
identity \eqref{eq:flow}.

\subsection{Different currents for the same action}\label{sec:freedom}
Two densities with the same integral in \eqref{eq:Bn} can give
different local currents. Choose a real phase-invariant local superfield
$C$ of dimension $-2$ and let $\Box=\partial^\mu\partial_\mu$.
For a real parameter $\sigma$ define $J_\sigma$ by
\begin{equation}
 \frac{\dd J_\sigma}{\dd\sigma}
       =t^2\LL\!\left[\frac{\Box C}{\AAc[J_\sigma]}\right],
       \qquad J_{\sigma=0}=J .
 \label{eq:family}
\end{equation}
Solve this equation order by order in $t$, keeping the action fixed.
The two Ward identities are unchanged and
$\dd\RR[J_\sigma]/\dd\sigma=t^2\IF[\Box C]=0$. As an example take
\begin{equation}
 C=\frac{U^2\Ub^2}{\prD(U^2)\prB(\Ub^2)}
         \frac{\partial_\mu U\,\partial^\mu\Ub}{\sqrt{Q_H[U]}} .
 \label{eq:exampleC}
\end{equation}
On a constant electromagnetic background the first factor is $\Omega$
and the second starts at quadratic order in fluctuations. For a unit
magnetic field and the scalar wave
$\ph=\eps(e^{i(x^0-x^3)}+e^{i(x^0+x^3)})$ one has
$\partial_\mu\ph\,\partial^\mu\bph=-4\eps^2\cos(2x^3)$.
Equations~\eqref{eq:response} and \eqref{eq:family} give
$[t^2\eps^2](\dd J_\sigma/\dd\sigma)|=4\cos(2x^3)$.
Thus the local current can change even on free solutions while the
integrated deformation stays fixed.

\subsection{Effect of the improvement on the current variations}
\label{sec:flatvariation}

The improvement changes the deformation by $E_n$ in
\eqref{eq:responseorder}. We now show that the two coefficients
used to calculate $E_n$ are independent of this improvement.

Take a variation $\delta_w$ of the matter fields, and hold the
superfield $L_{ij}$ fixed. The variations of the current that
determine these coefficients in Sec.~\ref{sec:probes} are
integrated against
\[
 b_L=i(\Db^{ij}L_{ij}-D^{ij}\bar L_{ij}).
\]
For every $B_n$ in \eqref{eq:Bn}, integration by parts gives
\begin{equation}
 \IF[b_L\,\delta_w(\LL B_n)]
   =i\IF[L_{ij}\Db^{ij}\LL\,\delta_w B_n
            -\bar L_{ij}D^{ij}\LL\,\delta_w B_n]=0 .
 \label{eq:blind}
\end{equation}
Both terms vanish separately by \eqref{eq:L}. This holds for
arbitrary variations, including spacetime-dependent ones.
We may therefore determine both coefficients from the
unimproved current.

In the variation of $\RR$, integrating $\LL$ by parts gives
$\AAc[j]$, whose lowest component is nonzero by \eqref{eq:response}.
Appendix~\ref{app:flatimp} constructs a density for \eqref{eq:Bn}
such that, with fermions set to zero,
\begin{equation}
 B_n|_{\rm bos}=\Omega\,b_n(x),\qquad
 (\LL B_n)|_{\rm bos,\,\theta=0}=b_n(x).
 \label{eq:topform}
\end{equation}
Here $\mathrm{bos}$ retains the superspace coordinates. No
explicit coordinates enter the definition of $B_n$. At order
$t^n$ we may set $U=W$ in this improvement, giving
\begin{equation}
 \left.\RR'[j](\LL B_n)\right|_{\rm bos}
   =\left.\IF[\AAc[j]B_n]\right|_{\rm bos}
   =\int\dd^4x\,b_n(x)\,\AAc[j]|_{\rm bos,\,\theta=0}.
 \label{eq:flatresponse}
\end{equation}
For the constant auxiliary triplet of \eqref{eq:D} the coefficient
of $b_1$ is $D$. Thus $b_1=-u$ cancels the discrepancy $uD$
as in \eqref{eq:bottom}. When $b_n$ varies, $T[\LL B_n]|$
can change as well. The operator $\LL$ in \eqref{eq:L} contains
eight spinor derivatives and $T$ in \eqref{eq:T} adds four.
To take $\Omega b_n$ from Grassmann degree eight to zero, ten
derivatives must lower the degree and two must raise it. Each
of the latter supplies a spacetime derivative. The resulting
second derivative of $b_n$ integrates to zero against a constant tensor.

Equation~\eqref{eq:blind}
holds for any density. With \eqref{eq:topform}, setting the vector
superfield to zero leaves the conformal supercurrent unchanged.
Only the phase current of the chiral multiplet can change
(Appendix~\ref{app:flatimp}).

\section{A supersymmetric definition of the composite operator}
\label{sec:prescription}

Duality already fixes the terms with $q\ne0$ in
\eqref{eq:charged}. We therefore impose the following conditions
only on the phase average $\mathcal V[S]$ in \eqref{eq:condition},
taken with $W$ and $\Wb$ independent.

\subsection{Variation of the inverse electromagnetic invariant}

For a traceless stress tensor, varying the square root in
\eqref{eq:ordinary} gives a term proportional to
$T^{\mu\nu}\delta T_{\mu\nu}/\sqrt{T^{\rho\sigma}T_{\rho\sigma}}$.
In superspace we use the corresponding relations
\[
 Q(H)=\sqrt{H\cdot H},\qquad N(H)=\frac{H}{Q(H)},\qquad
 \delta Q=N\cdot\delta H .
\]
A full $\Ntwo$ superspace integral requires an integrand of
dimension zero. We vary the factor $1/Q(H)$ that occurs in
$T_1$. For a tensor $X$ with the indices of $H$, define
\begin{equation}
 \mathcal O_X[j]=
  -\IF\!\left[\left.\frac{\partial}{\partial \sigma}
                  \frac{1}{Q(H+\sigma X)}\right|_{\sigma=0}\right]
  =\IF\!\left[\frac{H\cdot X}{Q_H^3}\right].
 \label{eq:onevar}
\end{equation}
We hold $X$ fixed in taking this derivative. The parameter
$\sigma$ has mass dimension $-4$ and drops out after differentiation.
The construction requires no additional background superfield.

We take $X$ to be a real, parity-even superconformal primary
invariant under the free phase rotation. We require $X$ to be
polynomial in $W,\Wb$ and their flat superspace derivatives.
Thus all inverse powers in \eqref{eq:onevar} come from varying
$1/Q$. The tensor $X$ is regular at zero field, although we use
the full operator only for $Q_H|\ne0$. This is an assumption
about the composite operator that the Ward identity leaves open.

To vary the two factors separately, introduce two copies
$j_A=W_A\Wb_A$ and $j_B=W_B\Wb_B$ at the same superspace point.
We define
\begin{equation}
 \mathcal O_X[j_A,j_B]=\frac12\IF\!\left[
 N_A\cdot\frac{X_B}{Q_B^2}+N_B\cdot\frac{X_A}{Q_A^2}\right],
 \qquad Q_A=Q(H_A),\quad N_A=H_A/Q_A ,
 \label{eq:twocopy}
\end{equation}
and similarly for $B$. Each factor has dimension zero and is
separately phase invariant. The identity
$\delta(1/Q)=-Q^{-2}N\cdot\delta H$ motivates our choice of
$N$ and $X/Q^2$ as the two factors. We keep this choice fixed.
The labels $A$ and $B$ let us vary the same vector multiplet
independently in the two copies. Setting $W_A=W_B=W$ and
$\Wb_A=\Wb_B=\Wb$ gives \eqref{eq:onevar} without an additional term.

\subsection{Polynomial tensors in the composite operator}

Since $H$ has dimension four and scales as $\lambda^2$ under
$(W,\Wb)\mapsto\lambda(W,\Wb)$, $N$ is unchanged. We require
$X/Q_H^2$ to scale as $\lambda^2$ before integration and before
identifying the two copies. A term that integrates to zero at equal arguments
could still contribute to the separate variations.

More generally, a dimensionless tensor $Y/Q_H^p$ with this
scaling and polynomial $Y$ needs $2p+2$ field strengths.
Derivatives must supply dimension $4p-(2p+2)=2p-2$. Two
symmetric undotted and two symmetric dotted indices require at
least dimension two, hence $p\ge2$. We choose $p=2$.
Higher powers need not be suppressed at low momentum.

Thus $X$ has dimension eight and scales as $\lambda^6$.
Equivalently, we could require a Taylor expansion of $X$ through
sixth order in the fields and their derivatives at zero. The
scaling law then leaves only the sixth-order term. We impose
this regularity on $X$ alone.

Zero charge requires three $W$'s and three $\Wb$'s. The
derivatives must supply mass dimension two. Every allowed $X$
is a sum of the following three tensors with constant coefficients,
\begin{equation}
 X_1=2j^2 H,\qquad X_2=jK_{22}[W^2,\Wb^2],\qquad
 X_3=K_{33}[W^3,\Wb^3].
 \label{eq:threeX}
\end{equation}
In particular $\mathcal O_{X_1}[j]=T_1$ and
$\mathcal O_{X_3}[j]=D_{33}$. Each factor in
\eqref{eq:twocopy} can be written in terms of the Maxwell
supercurrent and its derivatives. For $K_{22}$ we take $m=2$ in
Appendix~\ref{app:rec}.
Polynomial dependence on $W,\Wb$ and their derivatives still
allows inverse powers of electromagnetic invariants when we
express $X$ in terms of $j$.

To verify that \eqref{eq:threeX} exhausts the possibilities,
first take $W|$ and $\Wb|$ nonzero at a point. Special
supersymmetry shifts the first spinor derivatives by the
corresponding lowest components times the transformation
parameters. We can therefore set
$D^i_\alpha W=\Db_{\dot\alpha i}\Wb=0$ at the point.
A special conformal transformation shifts the two logarithmic
spacetime derivatives equally, since $W$ and $\Wb$ have the same
dimension. We use this freedom to set their sum to zero.

To keep the four spinor indices visible, contract them as in
\eqref{eq:tensor}. Put $n_y^\mu=y^\alpha\sigma^\mu_{\alpha\dot\alpha}
\bar y^{\dot\alpha}$ and $p_y=n_y^\mu\partial_\mu$. Then
\[
 v_y=\frac{p_y W}{W}=-\frac{p_y\Wb}{\Wb},\qquad
 p_y^2W=n_y^\mu n_y^\nu
       \frac{\partial^2 W}{\partial x^\mu\partial x^\nu}.
\]
Both spacetime derivatives act at fixed $\theta,\bar\theta,y,\bar y$.
In particular $p_y^2$ gives $-(n_y\cdot k)^2$ on a plane wave,
which need not vanish even if $k^2=0$.

The four free indices account for the full mass dimension of the
derivatives. Chirality reduces mixed spinor derivatives on a single
field to spacetime derivatives. First spinor derivatives vanish at
the chosen point. The two spacetime structures are $v_y^2$ and
the parity-even sum $A_y$. Two spinor derivatives on each field
give a third structure $C_y$,
\begin{align*}
 A_y&=\frac{p_y^2 W}{W}+\frac{p_y^2\Wb}{\Wb},\\
 C_y&=\frac{2}{j}\,(\Sc(y)W)(\bar{\Sc}(\bar y)\Wb)\\
    &=\frac{2}{j}\,y^\alpha y^\beta\bar y^{\dot\alpha}\bar y^{\dot\beta}
       (D^1_\alpha D^2_\beta W)
       (\Db_{\dot\alpha 1}\Db_{\dot\beta 2}\Wb).
\end{align*}
Here $1$ and $2$ label the two supersymmetries. To apply
\eqref{eq:tensor} use
\[
 \frac{p_y^2(W^m)}{W^m}
 =m\,\frac{p_y^2 W}{W}+m(m-1)v_y^2,\qquad
 \Sc(y)W^m=mW^{m-1}\Sc(y)W
\]
at the chosen point, and similarly for $\Wb$. For $m=1,2,3$ this gives
\begin{equation}
 \frac{j^{3-m}K_{mm}(y,\bar y)}{m^2 j^3}
 =4(m+1)A_y+16m(m+1)v_y^2+C_y .
 \label{eq:threeframe}
\end{equation}
Subtracting the $m=1$ equation from the $m=2$ equation gives
$4A_y+64v_y^2$. The next difference gives $4A_y+96v_y^2$.
These fix $A_y$ and $v_y^2$ separately, and substitution then
fixes $C_y$. All three tensors in \eqref{eq:threeX} are
primary by Part~I, Eqs.~(44)--(46), so we can undo the
transformations. Multiplication by $j^3$ gives a polynomial
identity that holds also at zero scalar expectation value.
We have used no integration by parts in listing the numerators.

\subsection{Independent variations of the two factors}

A purely electromagnetic background is bosonic, has zero $R$
charge and is an $SU(2)_R$ singlet. The ordinary stress tensor
therefore has no term linear in a scalar, gaugino or auxiliary
fluctuation. In a product of two stress tensors, quadratic matter
terms come from varying one factor twice.

We impose an analogous condition on \eqref{eq:twocopy}.
We use the subscript $\mathrm{bg}$ for the common background,
\begin{equation}
 W_{\rm bg}^3=\Wb_{\rm bg}^3=0,\qquad
 Q_{\rm bg}(x,0,0)\ne0,\qquad j_{\rm bg}=W_{\rm bg}\Wb_{\rm bg} .
 \label{eq:cubicback}
\end{equation}
For $r=A,B$ introduce independent fluctuations,
\[
 W_r=W_{\rm bg}+\eps_r w_r,\qquad
 \Wb_r=\Wb_{\rm bg}+\eps_r\bar w_r,\qquad
 j_r(\eps_r)=W_r\Wb_r .
\]
Write $\delta_r=\partial/\partial\eps_r$ and set $\eps_A=\eps_B=0$
after differentiation. For all fluctuations with
$j_{\rm bg}^2\,\delta_r H_r=0$ in each copy we require the
coefficient of $\eps_A\eps_B$ to vanish,
\begin{equation}
 \boxed{\left.\frac{\partial^2}{\partial\eps_A\,\partial\eps_B}
 \mathcal O_X\big[j_A(\eps_A),j_B(\eps_B)\big]
            \right|_{\eps_A=\eps_B=0}=0 .}
 \label{eq:mixedop}
\end{equation}
The terms of order $\eps_A^2$ and $\eps_B^2$ remain unrestricted.
For the factors in \eqref{eq:twocopy}, requiring the coefficient of
$\eps_A\eps_B^3$ to vanish as well would exclude both $X_1$ and
$X_3$ (Appendix~\ref{app:opposite}).

The cubic conditions in \eqref{eq:cubicback} apply only to the
background. On the purely electromagnetic field of \eqref{eq:forms},
$j_{\rm bg}^2=4a^2b^2\Omega$. Multiplication by $\Omega$ retains
only the lowest component, so $j_{\rm bg}^2\delta_r H_r=0$
selects fluctuations that leave the electromagnetic tensor $H|$
unchanged to first order. In
\eqref{eq:tensor} the symmetric spinor derivatives remove the triplet,
and terms linear in the scalar or gauginos vanish at
$\theta=\bar\theta=0$. All these fluctuations are allowed off shell.

Equation~\eqref{eq:mixedop} is an additional assumption.
Superfield components can be linear in matter fluctuations
and their products can contribute to the superspace integral.
The condition is invariant under simultaneous rigid supersymmetry
transformations of the background and fluctuations, and under
integration by parts before identifying the copies.

For $X_1$ the second factor is $2(j^2/Q_H)N$. Varying it and
contracting with $\delta_A N_A$ gives two terms. The first vanishes
by $N\cdot\delta N=0$, the second by $j_{\rm bg}^2\delta N=0$, which
follows from $j_{\rm bg}^2\delta H=0$. For $X_3$ each term contains
both $W^3$ and $\Wb^3$ or derivatives of them. Varying once leaves
one of the two vanishing factors. Thus
\begin{equation}
 \delta_A\delta_B\mathcal O_{X_1}
 =\delta_A\delta_B\mathcal O_{X_3}=0
 \label{eq:mixed13}
\end{equation}
on every background and variation just specified.

For $X_2$ a scalar variation in each factor gives a nonzero
result. On the unit magnetic background of \eqref{eq:forms},
choose $\delta_A\ph_A=e^{i(x^0-x^3)}$ and
$\delta_B\bph_B=e^{-i(x^0-x^3)}$. The conjugate variations
give the same coefficient. The superspace calculation in
Appendix~\ref{app:mix} gives
\begin{equation}
 \frac1{\Vol}\,\delta_A\delta_B\mathcal O_{X_2}=1 .
 \label{eq:mixed2}
\end{equation}
By linearity, for $X=c_1X_1+c_2X_2+c_3X_3$ the same mixed
variation per unit volume is $c_2$. Thus \eqref{eq:mixedop}
requires $c_2=0$. Conversely, \eqref{eq:mixed13} shows that
$c_2=0$ suffices within \eqref{eq:threeX}. The quadratic action
alone leaves $c_2$ undetermined (Sec.~\ref{sec:extra}).

Equations~\eqref{eq:twocopy} and \eqref{eq:mixedop}
therefore allow only $T_1$ and $D_{33}$ in the phase average
within the polynomial class specified above. In the normalization
\eqref{eq:responses}, write
\begin{equation}
 \mathcal V[S]=a_{\rm p}\Fp+a_{\rm s}\Fs,\qquad
 G=g\Fp+2\beta\Fs,\qquad g(0)=\beta(0)=0 .
 \label{eq:twoterms}
\end{equation}
Averaging \eqref{eq:next} order by order with $G(0)=0$ gives
the second equality. For a given action $a_{\rm p}$ and
$a_{\rm s}$ are independent of the fields.

\subsection{The photon Lagrangian and the scalar kinetic term}
\label{sec:normalization}

First take a constant electromagnetic field with the other
components set to zero. Denote the two electromagnetic
amplitudes by $A,B$, so $U=A\Ff$ and $\Ub=B\Fb$ in the basis
of \eqref{eq:forms}. Phase invariance
and the scaling of the fields give $h/\Vol=\rho AB$ for some
coefficient $\rho$. The scaling of $T_1,\Delta$ is preserved
because $\PP$ and $\bp$ differentiate each factor once. By
\eqref{eq:station} and $\Ff^2=-2\Theta$, the amplitudes in
$W,\Wb$ are $a=A+\rho B$, $b=B+\rho A$. Thus
\[
 I/\Vol=\rho AB+\tfrac12\rho^2(A^2+B^2).
\]
Solve for $A,B$ and add the Maxwell term. With $x=-(a^2+b^2)/4$
and $r=ab/2$ one finds
\begin{equation}
 L_{\rm em}=C x+g r,\qquad C=\frac{1+\rho^2}{1-\rho^2},
 \qquad g=\frac{2\rho}{1-\rho^2},\qquad C=\sqrt{1+g^2}.
 \label{eq:photonlaw}
\end{equation}
The free phase average removes $x$. Since $T_1/\Vol=r$ and
$D_{33}=0$ on this field, $g$ is precisely the coefficient in
\eqref{eq:twoterms}. We choose the branch continuous from $C=1$.

Next take a scalar mode of arbitrary momentum $k_\mu$ on the same
field. Write $\ph=W|$ and suppress the common factor $\bph\ph$.
In the units of Part~I, Eq.~(122), with $C_C=1$, the ordinary
kinetic term is $2P$, where
\begin{equation}
 M^{\mu\nu}=\frac{T_F^{\mu\nu}}r,\qquad
 P=-\eta^{\mu\nu}k_\mu k_\nu,\qquad
 \Sigma=M^{\mu\nu}k_\mu k_\nu .
 \label{eq:formsPS}
\end{equation}
Here $T_F$ is the Maxwell stress tensor. The quadratic action contains the ordinary
kinetic term $P$ and a direction-dependent term proportional to
$\Sigma$. When $W$ and $\Wb$
are varied independently, only the variation of the lowest
scalar and its conjugate contributes to the quadratic scalar
terms in $T_1$ and $D_{33}$. Their coefficients are
$-18\Sigma$ and $-(405/8)\Sigma$, respectively
\cite[Eq.~(138)]{partI}. Thus $\Fp$ contributes zero and
$\Fs$ contributes $\Sigma$.

The products in \eqref{eq:charged} leave these coefficients
unchanged. Consider the second scalar variation of $\IC[A_W B_W]$.
The product of the two first variations vanishes because each
has only a highest chiral component. In the remaining terms one
factor supplies a constant electromagnetic variation of the
other factor's quadratic scalar coefficient. At fixed polarization
these coefficients are independent of each electromagnetic
amplitude separately, so both terms vanish. The barred product
gives zero for the same reason \cite[Eqs.~(140)--(143)]{partI}.
Repeating the argument at each order gives the full quadratic
scalar term
\begin{equation}
                  L_2=2(P+\beta\Sigma).
 \label{eq:quadratic}
\end{equation}
For arbitrary momentum, $P$ and $\Sigma$ are independent.
We can therefore extract $g$ and $\beta$ at each order
from \eqref{eq:photonlaw} and \eqref{eq:quadratic}.

\subsection{Fixing the coefficients by a constant metric variation}
\label{sec:metric}

We assume that the same constant metric variation determines
the photon Lagrangian and the ratio of the two scalar kinetic
coefficients. The photon variation follows from
\eqref{eq:ordinary}. The motivation for extending it to the
scalar is the field-dependent metric of Ferko and Martin
\cite{FM}, in which the Maxwell Lagrangian takes the ModMax form.

The photon stress tensor is $(C+gx/r)T_F$ with $C+gx/r>0$.
For a quadratic scalar contribution
$T^{(2)}_{\mu\nu}$, the corresponding change of the root is
\[
             R_2=\tfrac14 M^{\mu\nu}T^{(2)}_{\mu\nu}.
\]
There is no term linear in the matter fields, and the background
stress tensor is traceless. By the Hilbert definition of the
stress tensor, we obtain the contraction above by varying the
inverse metric by $-M^{\mu\nu}/2$ at fixed $F_{\mu\nu}$ and
$k_\mu$. Since this variation is constant, total derivatives
in the stress tensor integrate to zero.

In the notation of \eqref{eq:formsPS} set $c_v=\cosh v$ and
$s_v=\sinh v$. The metric of Ref.~\cite[Eqs.~(19)--(25)]{FM},
with their metric parameter equal to $\eps/2$, has inverse
\begin{equation}
 (\widehat g^{-1})^{\mu\nu}
   =c_{\eps/2}\eta^{\mu\nu}-s_{\eps/2}M^{\mu\nu},\qquad
 |\det\widehat g|=1 .
 \label{eq:metric}
\end{equation}
We evaluate $M$ in the original flat metric. For a fixed
constant electromagnetic field each metric is flat, and
$\partial_\eps(\widehat g^{-1})^{\mu\nu}|_{\eps=0}=-M^{\mu\nu}/2$.
We vary $\eps$ at fixed $C,g,\beta$.

Choose a frame with the electric and magnetic fields parallel to
direction 2. Then $M^{\mu\nu}=\diag(1,1,-1,1)$, and
\[
 (\widehat g^{-1})^{\mu\nu}=
   \diag(-e^{\eps/2},e^{-\eps/2},e^{\eps/2},e^{-\eps/2}) .
\]
In the corresponding orthonormal frame $E^2$ and $B^2$ acquire
factors $e^\eps$ and $e^{-\eps}$. The normalized Maxwell tensor
has the same entries in this frame, so $P+\Sigma=2(k_0^2-k_2^2)$
and $P-\Sigma=-2(k_1^2+k_3^2)$ acquire factors $e^{\eps/2}$
and $e^{-\eps/2}$, respectively. Evaluating $\Sigma_\eps$ in this frame
accounts
for the metric dependence of $M$. We find
\begin{align}
 x_\eps&=c_\eps x+s_\eps r,&
 r_\eps&=c_\eps r+s_\eps x, \nonumber\\
 P_\eps&=c_{\eps/2}P+s_{\eps/2}\Sigma,&
 \Sigma_\eps&=c_{\eps/2}\Sigma+s_{\eps/2}P .
 \label{eq:boost}
\end{align}
The factor of two in the arguments of the hyperbolic functions
arises because the Maxwell term contains two inverse metrics
and the scalar kinetic term contains one. For example,
\[
 -\tfrac14(\widehat g^{-1})^{\mu\rho}(\widehat g^{-1})^{\nu\sigma}
       F_{\mu\nu}F_{\rho\sigma}
   =\tfrac12\big(e^\eps E^2-e^{-\eps}B^2\big)
   =c_\eps x+s_\eps r .
\]
This reproduces the photon Lagrangian of Ref.~\cite{FM}. The same
relative scale occurs in the vierbein description of
Ref.~\cite[Secs.~6 and 7]{BHCH}. On the branch aligned with the two
Maxwell eigenplanes, $\sigma=(\alpha_t/\alpha_s)^2$ there
equals $e^\gamma$ for ModMax.

For the interacting photon Lagrangian the variation gives
\begin{equation}
 \left.\partial_\eps(Cx_\eps+g r_\eps)\right|_0
                       =Cr+gx=R[T_{\rm em}].
 \label{eq:metricphoton}
\end{equation}
Averaging over the free duality rotation gives $Cr$, hence
$a_{\rm p}=C$. Varying $L_{2,\eps}=2(P_\eps+\beta\Sigma_\eps)$
gives $\Sigma+\beta P=R_2$. The term $\beta P$ changes the
coefficient of $P$, which is fixed at two in \eqref{eq:quadratic}.
To keep this normalization we divide $L_{2,\eps}$ by
$Z_\eps=c_{\eps/2}+\beta s_{\eps/2}$, the ratio of the new
coefficient of $P$ to its original value. Then
\begin{equation}
 \left.\partial_\eps\frac{L_{2,\eps}}{Z_\eps}\right|_0
       =R_2-\frac{\beta}{2}L_2=(1-\beta^2)\Sigma .
 \label{eq:normalized}
\end{equation}
The subtraction $-\beta L_2/2$ is fixed by the coefficient of $P$.
It accounts off shell for the term dropped on the scalar equation
of motion in Part~I, Eq.~(106). Equivalently, rescale the constant
metric to $\widetilde g_{\mu\nu}=\widehat g_{\mu\nu}/Z_\eps$.
The volume element then scales as $Z_\eps^{-2}$ and each inverse
metric as $Z_\eps$. The photon density is unchanged, whereas the
scalar density acquires the required factor $1/Z_\eps$.

The physical meaning of the common variation follows directly
from \eqref{eq:boost}. At $\eps=\gamma$ the free scalar in the
fixed metric of \eqref{eq:metric} has kinetic term
\[
 -2(\widehat g^{-1})^{\mu\nu} k_\mu k_\nu
   =2\cosh(\gamma/2)\big[P+\tanh(\gamma/2)\Sigma\big].
\]
Dividing by $\cosh(\gamma/2)$ preserves the propagation cone.
The transverse speed squared is $\sigma^{-1}=e^{-\gamma}$
in the notation of Ref.~\cite[Sec.~7]{BHCH}. The assumption
that the scalar couples to this metric fixes the ratio of its
two kinetic coefficients.

Combining the photon and scalar variations fixes the phase average,
\begin{equation}
 \boxed{\displaystyle
 \mathcal V[S]=\sqrt{1+g^2}\,\Fp+(1-\beta^2)\,\Fs .}
 \label{eq:rates}
\end{equation}
At $S_0$ this gives $\Fp+\Fs=T_1-(152/405)D_{33}$, in agreement
with \eqref{eq:seed}. The scalar
response explains the sign and size of the second term in
\eqref{eq:flow}. Keeping $T_1$ alone would give $2\beta=-18\gamma
+O(\gamma^2)$ and a transverse scalar speed squared
$(1-\beta)/(1+\beta)=1+18\gamma+O(\gamma^2)$ in a magnetic field
(Sec.~\ref{sec:scalar}). The common metric requires unit
coefficient of $\Sigma$, hence $-18-(405/8)\alpha=1$.

\subsection{Photon and scalar variations of the current}
\label{sec:probes}

We now express both coefficients in \eqref{eq:rates} in terms
of variations of the unimproved current.

Take $W_{\rm bg}=a\Ff$ on a constant magnetic field in direction 2.
Let $v_{ij}$ be a real variation of the prepotential and take a
parameter $L_{ij}$ such that, on this background,
\begin{equation}
 v_{ij}=2i(W_{\rm bg} L_{ij}-\Wb_{\rm bg}\bar L_{ij}),\qquad
 b_L=i(\Db^{ij}L_{ij}-D^{ij}\bar L_{ij}).
 \label{eq:testV}
\end{equation}
Hold $L$ fixed when differentiating the Ward identity with respect
to a second prepotential variation $w_{ij}$. Since
$\mathcal E_V^{ij}|_{\rm bg}=0$, one obtains
\begin{equation}
 \boxed{\quad \IF[b_L\,\delta_w J]_{\rm bg}
     =\IF[v_{ij}\,\delta_w\mathcal E_V^{ij}]_{\rm bg}
     =\delta_w\delta_v S\big|_{\rm bg} .\quad}
 \label{eq:currentmeasurement}
\end{equation}
Here we evaluate the full superfields on the background
after varying. Both $W_{\rm bg}$ and $(I_W)_{\rm bg}$
have only a constant electromagnetic component, which $D^{ij}$
annihilates. Hence the term proportional to
$\delta_w W\,\mathcal E_V^{ij}$ vanishes. We impose no field
equation on either variation. In the last expression we hold
$v$ fixed. The first expression is independent of the improvement by
\eqref{eq:blind}.

To construct the variations in \eqref{eq:testV}, we use real
prepotentials of total Grassmann degree six for the scalar
and the vector potential. For the scalar take a term
$\theta_i^\alpha\theta_{\alpha j}\Zb\,\ph(x)$ and its conjugate.
Applying $\prB D^{ij}$ gives the lowest scalar and the highest
component required by reduced chirality. For the vector let
$\partial_\alpha^i$ and $\bar\partial_{\dot\alpha j}$ denote left
Grassmann derivatives with respect to $\theta_i^\alpha$ and
$\bar\theta^{\dot\alpha j}$. A vector variation is given by
\begin{equation}
 v_{ij}^{A}\ \propto\
  \epsilon_{k(i}(\partial_\alpha^k\Theta)
              (\bar\partial_{\dot\alpha j)}\Zb)\,
                 A^{\alpha\dot\alpha}(x).
 \label{eq:vA}
\end{equation}
The overall phase is chosen for reality. In chiral coordinates
$D_\alpha^i=\partial_\alpha^i+
2i\bar\theta^{\dot\alpha i}\partial_{\alpha\dot\alpha}$.
Only one spacetime derivative in $D^{ij}$ can contribute to
$\prB D^{ij}v_{ij}^A$. The translation of $A$ to chiral
coordinates gives a term proportional to $\epsilon_{(ij)}=0$.
Using $\bar\theta^{\dot\beta i}\bar\partial_{\dot\alpha j}\Zb
=\delta^i_j\delta^{\dot\beta}_{\dot\alpha}\Zb$ leaves a nonzero
multiple of
\[
  \epsilon_{ki}(\partial_\beta^i\partial_\alpha^k\Theta)
               \partial^{(\beta}{}_{\dot\alpha}A^{\alpha)\dot\alpha}.
\]
This is the electromagnetic component. The overall constants
cancel in the ratios below.

Each of the three degrees $(4,2),(3,3),(2,4)$ has at least three
coordinates of one chirality. Multiplication by $\Ff$ takes the
four linear polynomials in the unbarred coordinates to four
independent cubics, and $\Ff^2=-2\Theta$. The barred statement is
identical. Thus the $(4,2)$ term and half of the real $(3,3)$ term
can be written as $2iW_{\rm bg} L_{ij}$, and their conjugates give
the rest. This uses no inverse scalar or inverse spacetime derivative.

Set $w=v$ and take modes with frequency $\omega$ and zero
spatial momentum. Opposite frequencies pair under the integral.
For the photon use a transverse potential $A_1(x^0)$ and for
the scalar use $\ph(x^0)$. We normalize each variation to its
Maxwell value,
\begin{equation}
 Z_v[J]=
 \frac{[\omega^2]\IF[b_L\,\delta_v J]_{\rm bg}}
      {[\omega^2]\IF[b_L\,\delta_v j]_{\rm bg}},
 \qquad v=A,\ph .
 \label{eq:ratioJ}
\end{equation}
Here $[\omega^2]$ extracts the coefficient of $\omega^2$.
We suppress the same volume and mode amplitudes in both integrals.
For the photon, $p_F=0$ and $x<0$ throughout a small transverse
electric variation. Thus $r=-x$ and the coefficient relative to
Maxwell is $C-g$. Terms containing derivatives of the electromagnetic
field have additional powers of $\omega$. For the scalar,
$P=\Sigma=\omega^2$. Equation~\eqref{eq:currentmeasurement} gives
\begin{equation}
 Z_A=C-g,\qquad Z_\ph=1+\beta,\qquad
 g=\tfrac12(Z_A^{-1}-Z_A),\quad C=\tfrac12(Z_A^{-1}+Z_A).
 \label{eq:extract}
\end{equation}
Both denominators in \eqref{eq:ratioJ} are nonzero. The modes with $\omega\ne0$ are off shell.

In terms of the ratios $Z_A,Z_\ph$ and the Maxwell expressions
$\Fp,\Fs$, the normalization condition becomes
\begin{equation}
 \boxed{\displaystyle
 \Pi_0^W\RR[J]=\tfrac12(Z_A+Z_A^{-1})\,\Fp
                    +Z_\ph(2-Z_\ph)\,\Fs .}
 \label{eq:currentcondition}
\end{equation}
By \eqref{eq:blind} we can evaluate \eqref{eq:ratioJ} on
$\Jb$ and hold both ratios fixed in the average. Writing
$\delta Z_A=Z_A-1$ and $\delta Z_\ph=Z_\ph-1$ gives
\begin{equation}
 \Pi_0^W\RR[J]=f+\frac{(\delta Z_A)^2}{2(1+\delta Z_A)}\Fp-(\delta Z_\ph)^2\Fs .
 \label{eq:delay}
\end{equation}
Since $\delta Z_A$ and $\delta Z_\ph$ are both of order $t$, the
coefficient of $t^n$ in the phase average depends on the ratios
only through order $t^{n-1}$. Computing the improvement in
\eqref{eq:Xn} still requires $\Jb$ through order $t^n$.

\subsection{The action determined by the flow}
\label{sec:unique}

The freedom in the improvement is large enough to realize
different phase averages with the same functional $\RR$.
Indeed, wherever $\AAc[j]|\ne0$, Eq.~\eqref{eq:responseorder}
gives $\RR'[j](\LL[\ell/\AAc[j]])=\IF[\ell]$ for any regular
real density $\ell$ of dimension zero and charge zero. The
condition \eqref{eq:currentcondition} fixes this freedom.

Sections~\ref{sec:iteration} and \ref{sec:preserve} give a local
current at each order in fluctuations about a constant non-null
electromagnetic field at zero scalar expectation value. We require
the denominators in \eqref{eq:rec}--\eqref{eq:response} to have
nonzero lowest components. Averaging \eqref{eq:next} on independent
chiral arguments gives
\[
  (n+1)\Pi_0^W F_{n+1}
  =[t^n]\,\frac{\tfrac12(Z_A+Z_A^{-1})\,\Fp
                    +Z_\ph(2-Z_\ph)\,\Fs}{\sqrt{1+t^2}} .
\]
If two actions agree through $t^n$, their ratios
\eqref{eq:ratioJ} agree to the same order, independently of
the improvement. The equation above then fixes the same
$\Pi_0^W F_{n+1}$ for both actions, and \eqref{eq:charged}
fixes all terms with $q\ne0$. Starting from Maxwell theory,
we thus obtain a unique formal series for the action up to
total derivatives. Equation~\eqref{eq:Bn} constructs a current
that gives this flow. Different choices of $\ell_k$ or of
conserved terms in $\YY$ can still change the local current.

Comparing the coefficients of $\Fp$ and $\Fs$ in
\eqref{eq:rates} with the derivative of \eqref{eq:twoterms} gives
\begin{equation}
 \dot g=\sqrt{1+g^2},\qquad 2\dot\beta=1-\beta^2,\qquad
 g(0)=\beta(0)=0 .
 \label{eq:scalarfix}
\end{equation}
Equivalently, the ratios satisfy $\dot Z_A=-Z_A$ and
$2\dot Z_\ph=Z_\ph(2-Z_\ph)$ with initial values one.
Integration gives $g=\sinh\gamma=t$ and
$\beta=\tau=\tanh(\gamma/2)=t/(\sqrt{1+t^2}+1)$. Therefore
\begin{align}
 G&=t\Fp+2\tau\Fs
   =tT_1-\frac8{405}(18t+2\tau)D_{33}\nonumber\\
  &=t f+\frac{2\tau-t}{19}\Delta .
 \label{eq:rule}
\end{align}
With the common metric variation of Part~I, Eqs.~(105)--(107),
we thus recover its phase average, Eqs.~(49)--(51). The terms
with $q\ne0$ then agree by \eqref{eq:charged}.

\paragraph{The common metric in the variables $U,\Ub$.}
For parallel fields, $a=B_\parallel+iE_\parallel$, $b=\bar a$.
The photon fixes $\rho=g/(1+C)$ and its amplitude in $U$ is
\[
 A=\frac{a-\rho b}{1-\rho^2}
   =\cosh(\gamma/2)
     \big(e^{-\gamma/2}B_\parallel+i e^{\gamma/2}E_\parallel\big).
\]
Thus $A/\cosh(\gamma/2)$ combines the fields in the orthonormal
frame of \eqref{eq:metric} at $\eps=\gamma$.

On the photon background the phase rotation of $W$ sends
$(a,\bar a)$ to $(e^{i\omega}a,e^{-i\omega}\bar a)$. Hence
\[
 \Pi_0^W(\rho A\bar A)
     =\frac{\rho(1+\rho^2)}{(1-\rho^2)^2}\,a\bar a,\qquad
 \Pi_0^W\!\left(\frac I\Vol\right)
     =\frac{\rho}{1-\rho^2}\,a\bar a=\frac t2\,a\bar a .
\]
The average in \eqref{eq:rule} acts on $I$. By \eqref{eq:photonlaw},
$I/\Vol=(C-1)x+gr$ and $\Pi_0^W x=0$. The two averages differ
by the contributions of the chiral and antichiral integrals
in \eqref{eq:station}.

For a scalar mode, $\delta p$ has only a highest chiral component
(Sec.~\ref{sec:normalization}). Hence $\delta U|=\delta W|$ and
$\IC[\delta p\,\delta U]=\IC[\delta p\,\delta W]$ by
\eqref{eq:station}. The scalar term $2\beta\Sigma\bph\ph$ is
therefore the same in $h/\Vol$ and $G/\Vol$.
With Maxwell initial data the common metric gives $\beta=\rho$.
The free photon and scalar stress tensor in these variables has
$R[T_{\rm free}]=A\bar A/2+\Sigma\bph\ph$ to quadratic order
(Sec.~\ref{sec:metric}), so
\[
 \boxed{\displaystyle
 \frac h\Vol=2\tanh\frac{\gamma}{2}
   \left(\frac{A\bar A}{2}+\Sigma\bph\ph\right)+O(|\ph|^4).}
\]
Extending this relation to $h=2\rho f[U,\Ub]$
would already give an incorrect quadratic auxiliary term at
order $t^3$ (Appendix~\ref{app:auxall}).

\paragraph{Normalization of the improvement.}
Replacing $16$ in \eqref{eq:R} by $16\kappa$ with real
$\kappa\ne0$ preserves $f$. In \eqref{eq:response} and
\eqref{eq:bottom} the factors $\AAc_\kappa[j_F]|=\kappa\sqrt{ab}$
and $(\LL B_{1,\kappa})|=-\xi^2/\kappa$ compensate one another.
Uniqueness requires the same initial interaction, Ward identity,
duality and normalization \eqref{eq:currentcondition}.
We require $X$ to be a superconformal primary at $\gamma=0$
and impose no such condition on the improved current.

\subsection{The interaction at third order and the second improvement}
\label{sec:second}

We can calculate $F_3$ without solving \eqref{eq:scalarfix}.
From $F_1=f$ alone we have $g=t+O(t^2)$ and
$\beta=t/2+O(t^2)$. In \eqref{eq:delay} this gives
$\delta Z_A=-t+O(t^2)$ and $\delta Z_\ph=t/2+O(t^2)$. Thus
\begin{equation}
 \mathcal V[S]=f+t^2\left(\tfrac12\Fp-\tfrac14\Fs\right)+O(t^3).
 \label{eq:rates2}
\end{equation}
There is no term linear in $t$. This proves $\Pi_0^W F_2=0$
and justifies the first-order test in \eqref{eq:velocity}.

At fixed $U$, the coefficient of $t$ in $J$ is
$J_1^{(U)}=Y_f+\LL B_1$. Put $s_U=f_U$.
Since $h=tf+O(t^3)$, the uncorrected second-order term of $\Jb$
is $-4s_U\bar s_U$. Although $\RR'[j_U](J_1^{(U)})=0$ by \eqref{eq:shape}, the phase
average of $\RR[j_U]=f[U]$ contains the term $3t^2\mathcal C_{11}(f)$ by
\eqref{eq:V2}. Consequently \eqref{eq:Xn}, with $W,\Wb$ replaced by $U,\Ub$,
reads
\begin{align}
 E_2={}&\tfrac12\Fp-\tfrac14\Fs-3\mathcal C_{11}(f)
        +4\RR'[j_U](s_U\bar s_U)
        -\tfrac12\RR''[j_U](J_1^{(U)},J_1^{(U)}) .
 \label{eq:secondstep}
\end{align}
All terms on the right are fixed by the lower orders. In
differentiating $\RR$ we must vary its denominators and both
electromagnetic spinors. For $\mathcal C_{11}(f)$ we can use the local
density
\begin{equation}
 \ell[A]=\tfrac12\left\{
       \frac{\Ub^2}{\prB(\Ub^2)}\,U A_U+\mathrm{c.c.}\right\},
       \qquad A=\mathcal C_{11}(f).
 \label{eq:localdensity}
\end{equation}
The denominator is nonzero near the reference field. Applying
$\prB$ to the fraction gives one. Since
$A[\lambda U,\lambda\Ub]=\lambda^2 A[U,\Ub]$, it follows that
$\IF[\ell[A]]=A$. For the last two terms of
\eqref{eq:secondstep} we use
$4\KK[j_U]s_U\bar s_U-\tfrac12 J_1^{(U)}\KK'[j_U](J_1^{(U)})$.
Together with the densities of $\Fp,\Fs$, this determines $B_2$
by \eqref{eq:Bn}. At fixed $W$ the first improvement also
contributes $2\dd_W B_1[s]+2\dd_{\Wb}B_1[\bar s]$ to
$[t^2]B[U(W)]$. Even for a constant triplet, the $t^2$ term
in \eqref{eq:auxm} gives a nonzero $\LL B_2$ for generic
electromagnetic phase.

Finally \eqref{eq:next} and \eqref{eq:rates2} give
\begin{equation}
 3\Pi_0^W F_3=\tfrac12\Fp-\tfrac14\Fs-\tfrac12 f
             =-\tfrac34\Fs,\qquad
 \boxed{\displaystyle \Pi_0^W F_3=-\frac{\Delta}{76}.}
 \label{eq:third}
\end{equation}
Adding the terms with $q=\pm4$ fixed by duality gives
\begin{equation}
 F_3=\PP(f,\PP(f,f))+\bp(f,\bp(f,f))-\frac{\Delta}{76}.
 \label{eq:fullthird}
\end{equation}
This reproduces Part~I, Eq.~(51), with only $F_1,F_2$ entering
$J_2$. At fifth order \eqref{eq:rule} gives
$\Pi_0^W F_5=\Delta/152$.

\subsection{The off-shell \texorpdfstring{$\Ntwo$}{N=2} supercurrent flow}
\label{sec:fullflow}

We expand about a constant non-null electromagnetic field at zero
scalar expectation value. The action of the full vector multiplet
satisfies
\begin{equation}
 \boxed{\begin{gathered}
   \ModMaxFlow ,\\[3pt]
   \Pi_0^W\RR[J]=\tfrac12(Z_A+Z_A^{-1})\,\Fp+Z_\ph(2-Z_\ph)\,\Fs ,\\[3pt]
   S(0)=\tfrac18\big(\IC[W^2]+\IA[\Wb^2]\big),\qquad J(0)=W\Wb .
 \end{gathered}}
 \label{eq:fullflow}
\end{equation}
We vary $\gamma$ at fixed $W$ without imposing any field equation,
including that of the auxiliary triplet. With $t=\sinh\gamma$ and
$U,p,h$ given by \eqref{eq:station}, the improved supercurrent is
\[
 J=U\Ub-4p\bar p+\YY[h]+\LL\sum_{n\ge1}t^n B_n[U,\Ub],
 \qquad B_n=\frac{\ell_n[U,\Ub]}{\AAc[U\Ub]} .
\]
The first three terms give the Noether current \eqref{eq:Jb},
which is conserved on shell. The improvement is identically
conserved since $D^{ij}\LL=\Db^{ij}\LL=0$. It leaves the photon
and scalar variations $Z_A,Z_\ph$ in \eqref{eq:ratioJ} unchanged.
For the polynomial tensors of Sec.~6.2, the mixed variation
\eqref{eq:mixedop} of the factors in \eqref{eq:twocopy} and the
common metric of Sec.~\ref{sec:metric} give the second line.
Without this normalization the first line admits different
actions with the same Maxwell initial data.
At order $t^n$ we choose $\ell_n$ to satisfy this condition using
only $F_1,\ldots,F_n$, as in \eqref{eq:Xn}--\eqref{eq:responseorder}.
The resulting current fixes $F_{n+1}$ by \eqref{eq:next}.

The phase average \eqref{eq:rule} and self-duality \eqref{eq:charged}
then determine the action of Part~I uniquely as a formal series
up to total derivatives.

\section{The vector and scalar sectors}\label{sec:physics}

\subsection{Restriction to the \texorpdfstring{$\mathcal N=1$}{N=1} vector multiplet}
Split the odd coordinates as $\theta=\theta_1$ and
$\eta=\theta_2$. On the $\mathcal N=1$ superspace we use
$D_\alpha=D_\alpha^1$ and
$\dd^8z=\dd^4x\,\dd^2\theta\,\dd^2\bar\theta$. To retain
only the vector multiplet we put $W=2i\eta^\alpha w_\alpha$
in chiral coordinates, where $w_\alpha$ is the $\mathcal N=1$
chiral field strength. We denote this restriction by
$\mathrm{Res}_1$. Then $W^3=\Wb^3=0$ and $\Delta=0$. The local
prepotential redefinition of Part~I, Eqs.~(64), (74) and (75),
gives the action of Bandos, Lechner, Sorokin and Townsend
(BLST) \cite{BLST},
\begin{equation}
 S_{\rm BLST}=\cosh\gamma\, S_{\rm M}+\sinh\gamma\,R_{\rm B},\qquad
 R_{\rm B}=\int\dd^8z\,\frac{N}{\sqrt{A_{\rm v}\bar A_{\rm v}}},
 \quad N=w^2\bar w^2,\quad A_{\rm v}=D^2w^2 .
 \label{eq:BLST}
\end{equation}
Here $D^2=\tfrac12D^\alpha D_\alpha$ and
$S_{\rm M}=\tfrac14\int\dd^4x\,\dd^2\theta\,w^2+\mathrm{c.c.}$
Since $V_{\rm old}=V_{\rm old}(V_{\rm v},\gamma)$ depends on
the new prepotential and the coupling, the chain rule gives
\begin{equation}
 \partial_\gamma S_{\rm BLST}\big|_{V_{\rm v}}
  =\left.\mathrm{Res}_1\RR[J]\right|_{V_{\rm old}}
  +\int\dd^8z\,
    \frac{\delta\,\mathrm{Res}_1 S}{\delta V_{\rm old}}\,
                  \partial_\gamma V_{\rm old}\big|_{V_{\rm v}} .
 \label{eq:chain}
\end{equation}
The shift of the prepotential contains the factor $NE$ with
$E=D^\alpha w_\alpha$. Its coefficient is regular, so the last
term vanishes for $NE=0$.

Ferko, Smith and Tartaglino-Mazzucchelli
\cite[Eq.~(5.2) and footnote~13]{ferko} use $D^\alpha D_\alpha$
for the square of the spinor derivative. With our normalization
their variable $u$, denoted here by $u_1$, is
$u_1=\tfrac18 D^\alpha D_\alpha w^2=A_{\rm v}/4$.
In the pure ModMax limit their function is
$K=\tanh\gamma/\sqrt{u_1\bar u_1}$, so
$\Gamma=\partial_{u_1}(u_1K)=K/2=\bar\Gamma$.
Substitution in their root operator gives
\begin{equation}
 \tfrac12\int\dd^8z\,\mathcal R_{\rm FST}
 \ \doteq\ \int\dd^8z\,N\left[
 \frac{\cosh\gamma}{\sqrt{A_{\rm v}\bar A_{\rm v}}}-
 \frac{\sinh\gamma}{2}\left(\frac{1}{A_{\rm v}}+\frac1{\bar A_{\rm v}}\right)\right]
 =\partial_\gamma S_{\rm BLST}.
 \label{eq:FST}
\end{equation}
Here $\doteq$ denotes equality after integration by parts and
use of the vector auxiliary equation $NE=0$. The last equality
uses the chiral projection of the Maxwell term. The factor
$1/2$ converts the normalization of Ref.~\cite{ferko} to ours
in this integrated equation.
The off-shell relation between the individual $\Ntwo$
descendants and the Ferrara--Zumino multiplet remains open.

This redefinition changes the powers of the auxiliary field.
With $y_{\rm aux}=E^2/(8r)$ and $c_F=x/r$, the first interaction is
proportional to $1+2c_F y_{\rm aux}+y_{\rm aux}^2$ in the original variables and
to its square root in the BLST variables (Part~I,
Eqs.~(80)--(83)). The term $-c_F(1-c_F^2)y_{\rm aux}^3/2$ in the square
root is of sixth order in the auxiliary field. A bound on
such powers would depend on the choice of variables.

\subsection{Finite metric variations and the scalar kinetic term}
\label{sec:scalar}

As in Part~I, we study propagation about a constant non-null
electromagnetic field with vanishing scalar expectation value.
At nonzero scalar expectation value, scalar and electromagnetic
fluctuations can mix, and higher-derivative terms can contribute
to the quadratic action. The causal properties of the coupled
system require a separate analysis.

Let $C',g',\beta'$ denote the coefficients after a finite
metric variation of parameter $\eps$. With the normalization
\eqref{eq:normalized}, Eq.~\eqref{eq:boost} gives
\begin{align}
 C'&=C\cosh\eps+g\sinh\eps,\qquad
 g'=g\cosh\eps+C\sinh\eps,\nonumber\\
 \beta'&=\frac{\beta+\tanh(\eps/2)}
                  {1+\beta\tanh(\eps/2)} .
 \label{eq:finite}
\end{align}
Thus $C'^2-g'^2=1$ and
\begin{equation}
 C'-g'=e^{-\eps}(C-g),\qquad
 \frac{1-\beta'}{1+\beta'}=
      e^{-\eps}\frac{1-\beta}{1+\beta}.
 \label{eq:finitecheck}
\end{equation}
The parameters of successive variations add. Starting from
Maxwell theory we obtain
\begin{equation}
              Z_A=\frac{2-Z_\ph}{Z_\ph}=e^{-\gamma}.
 \label{eq:dcheck}
\end{equation}
Hence the coefficient of $\Fs$ in \eqref{eq:currentcondition}
is $4Z_A/(1+Z_A)^2$.
For a magnetic field along direction 2 the scalar operator is
\[
 L_2=2\big[(1+\beta)(k_0^2-k_2^2)
             -(1-\beta)(k_1^2+k_3^2)\big].
\]
Put $k_\perp^2=k_1^2+k_3^2$. The two photon polarizations obey
$k_0^2=k_2^2+k_\perp^2$ and $k_0^2=k_2^2+e^{-2\gamma}k_\perp^2$
\cite[\mbox{Eqs.~(45)--(48)}]{BLST0}. The two dispersion relations describe
the birefringence of ModMax electrodynamics. For the scalar we find
\[
 v_\perp^2=\frac{1-\beta}{1+\beta}=e^{-\gamma}.
\]
Thus, for $\gamma>0$, the scalar cone lies strictly between the two
photon cones away from the magnetic field direction. All three cones
coincide along the magnetic field. In particular, the transverse
scalar speed is the geometric mean of the two photon speeds. Positivity
and subluminal or luminal propagation on these backgrounds give $0\le\beta<1$.

Before fixing $\beta$, the ordinary stress-tensor root gives
\begin{equation}
 R_2-\dot L_2=\tfrac{\beta}{2}L_2+
                       (1-\beta^2-2\dot\beta)\Sigma .
 \label{eq:cone}
\end{equation}
At nonzero transverse momentum, equality on the scalar cone
$L_2=0$ gives the equation for $\beta$ in \eqref{eq:scalarfix}, as in Part~I,
Eqs.~(105)--(107). Off shell the subtraction in
\eqref{eq:normalized} removes $\beta L_2/2$.

\paragraph{Changing the scalar normalization.}
Keep the polynomial tensor, mixed variation and photon normalization.
With $\beta=Z_\ph-1$, replacing $2\dot\beta=1-\beta^2$ by
$2\dot\beta=a_{\rm s}=1-\lambda_{\rm s}\beta^2+O(\beta^4)$ gives
$2\beta=t-(2+\lambda_{\rm s})t^3/12+O(t^5)$.
For the exact choice $a_{\rm s}=1-\lambda_{\rm s}\beta^2$,
$\beta=\tanh(\sqrt{\lambda_{\rm s}}\,\gamma/2)/\sqrt{\lambda_{\rm s}}$.
Every $\lambda_{\rm s}\ge1$ therefore gives $0\le\beta<1$
at finite $\gamma\ge0$. Causality on this background alone
cannot select $\lambda_{\rm s}=1$.

\subsection{The root deformation on a scalar wave}
\label{sec:wave}
At $\gamma=0$, take a unit magnetic field, set the fermions and
auxiliary triplet to zero, and consider the scalar wave
\begin{equation}
 \ph=\eps e^{i\zeta},\qquad \bph=\eps e^{-i\zeta},\qquad
 \zeta=x^0-x^3,\quad k_\mu=\partial_\mu\zeta .
 \label{eq:wave}
\end{equation}
The scalar has zero average. The free vector multiplet equations
hold, $k^2=0$, $\Sigma=2$, and the highest chiral component vanishes.
Averaging over one period, we find the Hilbert stress tensor
$T=T_F+4\eps^2 k_\mu k_\nu$. Its scalar part is traceless and has
vanishing square. Since $r=1/2$ and $T_F^{\mu\nu}k_\mu k_\nu=1$,
\begin{equation}
                       R[T]=\tfrac12\sqrt{1+8\eps^2}.
 \label{eq:waveR}
\end{equation}
The conformal improvement vanishes because $|\ph|^2$
is constant.
More generally, all scalar phases cancel in a regular
gauge-invariant, $U(1)_R$-neutral local improvement with no
explicit coordinate dependence, so its outer derivatives give zero.

The two flows agree through order $\eps^2$. The difference at
the next order can be seen directly in the superspace integrals.
In the frame of \eqref{eq:forms}, $k_{\alpha\dot\alpha}=\diag(0,2)$
and $k_y=y^\alpha k_{\alpha\dot\alpha}\bar y^{\dot\alpha}=2y_1\bar y_1$. Equation~\eqref{eq:tensor} gives
\begin{equation}
 H|=8(y_0^2+y_1^2)(\bar y_0^2+\bar y_1^2)
       +192\eps^2 k_y^2,\qquad Q_H^2|=256(1+48\eps^2).
 \label{eq:waveQ}
\end{equation}
The scalar term in $K_{11}|$ is $(-16-32)\eps^2 k_y^2$. Its square
vanishes, leaving only the cross term with the photon in $Q_H^2|$.
Expanding the full denominators, including the terms of positive
Grassmann degree, gives
\[
 \frac{T_1}{\Vol}=\tfrac12-36\eps^2+2968\eps^4+O(\eps^6),\qquad
 \frac{D_{33}}{\Vol}=-\tfrac{405}4\eps^2+18144\eps^4+O(\eps^6).
\]
Appendix~\ref{app:wavecoeff} gives the individual contributions.
With $\alpha=-152/405$ the result is
\begin{equation}
 \frac{f}{\Vol}=\tfrac12+2\eps^2-\frac{19208}{5}\eps^4+O(\eps^6),
 \qquad
 R[T]=\tfrac12+2\eps^2-4\eps^4+O(\eps^6).
 \label{eq:roots}
\end{equation}
These coefficients refer to the same scalar normalization and
the same magnetic field. The average of a total derivative or of
a term proportional to the free equations would vanish. The two
operators therefore differ even on this free solution. This
comparison leaves the pure photon flow unchanged.

\subsection{A four-scalar interaction that preserves the quadratic action}
\label{sec:counter}
Consider an interaction that first contributes at fourth order
in the fluctuations. In $H$ use the symmetric undotted pair as
the row index and the dotted pair as the column index. Write
$H^{\rm t}$ for the transpose, using the spinor metrics to raise
and lower indices. Define
\begin{equation}
 \mathcal I(H)=1-\frac{(HH^{\rm t}H)\cdot H}{(H\cdot H)^2},\qquad
 \Zs=\IF\!\left[\frac{H\cdot K_{33}}{Q_H^3}\,\mathcal I(H)\right].
 \label{eq:newZ}
\end{equation}
The factor $\mathcal I(H)$ is a dimensionless superconformal primary.
It is unchanged by both the phase rotation and a common rescaling of
the fields. On the vector restriction, $W^3=\Wb^3=0$, so $\Zs$ and
its first variation vanish. On constant electromagnetic and triplet
backgrounds $H_0$ is the product of the two electromagnetic spinors,
with $Q_0^2=H_0\cdot H_0\ne0$. Let $P$ and $\bar P$ remove the parts
parallel to these two spinors. Both $\mathcal I(H_0)$ and its first
variation vanish, and the expansion begins with
\begin{equation}
 \mathcal I(H_0+\delta H)
   =\frac{2}{Q_0^2}\,(P\delta H\bar P)\cdot(P\delta H\bar P)
      +O(\delta H^3).
 \label{eq:transverse}
\end{equation}
To check this, choose normalized spinor bases in which the only
nonzero component of $H_0$ is $(H_0)_{11}=Q_0$, allowing complex
basis vectors. Expanding the contractions gives
\[
 (H\cdot H)^2-\tr[(HH^{\rm t})^2]
 =2\sum_{i<j,\ k<l}(H_{ik}H_{jl}-H_{il}H_{jk})^2 .
\]
At second order the only surviving squares are
$(Q_0\,\delta H_{jl})^2$ with $j,l\ne1$, which gives
\eqref{eq:transverse}.

Both $W^3$ and $\Wb^3$ vanish on the background, so $K_{33}$
starts at second order. The new density therefore starts at
fourth order in fluctuations of the full multiplet, even for
a nonzero constant triplet. At that order all denominators
can be evaluated on the background. For the scalar wave
\eqref{eq:wave}, Appendix~\ref{app:quartic} gives
\begin{equation}
                 [\eps^4]\,\Zs/\Vol=-324 .
 \label{eq:Zvalue}
\end{equation}
A total derivative or a term proportional to the free equations
would give zero here. Let $\mathfrak z$ be the density of $\Zs$.
Replace the right-hand side of \eqref{eq:currentcondition} by
\begin{equation}
 \mathcal V_\nu=\mathcal V+3\nu\,g^2\sqrt{1+g^2}\,\Zs ,
 \qquad g=\tfrac12(Z_A^{-1}-Z_A)
 \label{eq:alternative}
\end{equation}
with real $\nu$. Since $g=t+O(t^2)$, $F_1,F_2$ are unchanged.
Keeping the first-order current, \eqref{eq:Bn},
\eqref{eq:responseorder} and \eqref{eq:next} give
\begin{equation}
 \delta J_2=3\nu\,\LL\!\left[\frac{\mathfrak z}{\AAc[j]}\right],
 \qquad \delta F_3=\nu\Zs .
 \label{eq:delta3}
\end{equation}
This preserves the Ward identity. The added density is primary
of weight zero and has the derivative order covered by
Appendix~\ref{app:noether}. Reflection symmetry and the vanishing
of its value and first variation on the vector restriction
preserve the vector action at all orders by Part~I, Eq.~(74).

The quadratic action also stays fixed. In $\PP$ or $\bp$,
differentiating a fourth-order term leaves at least three
fluctuations. The fluctuating part of the second factor restores
at least fourth order. Its constant part differentiates with
respect to the background, preserving the order in fluctuations.
Induction in \eqref{eq:charged} therefore leaves both ratios
\eqref{eq:ratioJ} unchanged. With $g=t$, the additional term
in $\dot G$ integrates to $\nu t^3\Zs$. In the original fields
this changes the coefficient of $t^3\eps^4$ by $-324\nu$,
whereas \eqref{eq:family} leaves the entire action unchanged.

\paragraph{The polynomial restriction matters.}
The interaction \eqref{eq:newZ} obeys the mixed condition
\eqref{eq:mixedop} with the factors of \eqref{eq:twocopy}. Indeed
its numerator is
\begin{equation}
 X_{\rm extra}=\mathcal I(H)\,K_{33} .
 \label{eq:Xextra}
\end{equation}
Both $K_{33}$ and its first variation vanish on \eqref{eq:cubicback}.
To see why $X_{\rm extra}$ is excluded by polynomiality, set
$v_y=C_y=0$ for every $y,\bar y$ at fixed $j\ne0$ in \eqref{eq:threeframe}. The independent
second derivatives give $K_{33}=-(9/2)j^2H$ with arbitrary $H$.
In normalized complex spinor bases take $H=\diag(u,v',0)$. Then
\[
  \mathcal I(H)=\frac{2u^2(v')^2}{(u^2+(v')^2)^2}.
\]
A polynomial $\mathcal I(H)H$ would be linear in $H$ by scaling.
It vanishes on both axes but is nonzero at $u=v'\ne0$.

\subsection{The polynomial interaction excluded by the mixed variation}
\label{sec:extra}

Let $X=c_1X_1+c_2X_2+c_3X_3$ be an addition to the tensor
in \eqref{eq:onevar} that preserves both kinetic terms. On the vector restriction, $W^3=0$
implies $W^2D^i(y)W=W^2p_y W=0$ and
$W\Sc(y)(W^2)=W^2\Sc(y)W$. Using also their conjugates in
\eqref{eq:tensor} gives $X_2=j^2K_{11}=-X_1/8$ and $X_3=0$.
The photon term thus requires $c_1=c_2/8$, which already
preserves the full vector restriction.

On the electromagnetic background the coefficients of
$\bph\Sigma\ph$ in $\mathcal O_{X_2+X_1/8}$ and $\mathcal O_{X_3}$
are $-81/8$ and $-405/8$, respectively
(Appendix~\ref{app:polcheck}). Keeping this term fixed requires
$81c_2+405c_3=0$. Hence the only remaining change in the
polynomial class \eqref{eq:threeX} is a multiple of
\begin{equation}
 X_{\rm pol}=X_2+\tfrac18X_1-\tfrac15 X_3,\qquad
 \Zs_{\rm pol}=\mathcal O_{X_{\rm pol}} .
 \label{eq:pol}
\end{equation}
In fact the full quadratic variation of $\Zs_{\rm pol}$ vanishes
even in the presence of a constant auxiliary triplet.
Yet the mixed variation of $c_2\mathcal O_{X_{\rm pol}}$ in
\eqref{eq:mixed2} is $c_2$ per unit volume. Thus \eqref{eq:mixedop}
fixes exactly the coefficient left undetermined by both kinetic
terms.

This conclusion depends on the factors in \eqref{eq:twocopy}.
Replacing $X/Q_H^2$ by $N(N\cdot X)/Q_H^2$ leaves the product at
equal fields unchanged but introduces extra inverse powers of
$Q_H$. Since $X_{\rm pol}$ vanishes on \eqref{eq:cubicback},
the variation of the replacement is then parallel to $N$ and
its contraction with $\delta N$ vanishes.

\paragraph{Scalar propagation and self-interactions at third order.}
Allow $a_{\rm s}=1-\lambda_{\rm s}\beta^2+O(\beta^4)$ as in
Sec.~\ref{sec:scalar} and replace $\nu\Zs$ in
\eqref{eq:alternative} by $\nu\Zs+\nu_{\rm pol}\Zs_{\rm pol}$.
These changes leave $F_1,F_2$ fixed. Since $g=t$ and
$\beta=t/2+O(t^3)$, \eqref{eq:next} gives
\[
  \Pi_0^W F_3=-\frac{2+\lambda_{\rm s}}{12}\Fs
                        +\nu\Zs+\nu_{\rm pol}\Zs_{\rm pol}.
\]
Only the first term affects the cone. Inserting $2\beta$ from
Sec.~\ref{sec:scalar} into $v_\perp^2=(1-\beta)/(1+\beta)$ gives
\[
 v_\perp^2=e^{-\gamma}+\frac{\lambda_{\rm s}-1}{12}t^3+O(t^4).
\]
Equation~\eqref{eq:currentcondition} corresponds to
$\lambda_{\rm s}=1$ and
$\nu=\nu_{\rm pol}=0$, giving $\Pi_0^W F_3=-\Delta/76$.

At fixed $\lambda_{\rm s}$, Eq.~\eqref{eq:charged} gives
$\delta F_3=\nu\Zs+\nu_{\rm pol}\Zs_{\rm pol}$.
For the wave \eqref{eq:wave} and for two waves of opposite momenta,
Eq.~\eqref{eq:Zvalue} and Appendices~\ref{app:wavecoeff}
and \ref{app:opposite} give
\[
 [\eps^4]\,\frac{\delta F_3}{\Vol}
    =-324\nu-\frac{999}{5}\nu_{\rm pol},\qquad
 [p_+p_-\mu^2]\,\frac{\delta F_3}{\Vol}
    =\frac{99}{5}\nu_{\rm pol}.
\]
Here $p_\pm$ are the chiral wave amplitudes and $\mu$ is a
constant antichiral scalar. Both configurations solve the free
equations. The second isolates $\nu_{\rm pol}$, so the two
interactions cannot be related by integration by parts or the
free equations.

Reflection symmetry ensures that the first variation of
$\Zs_{\rm pol}$ in the omitted multiplet vanishes on the vector
restriction. The argument of Sec.~\ref{sec:counter} extends to cubic
terms. A functional derivative removes one fluctuation from a
cubic term. In \eqref{eq:charged} the other factor either supplies
at least one fluctuation or, if constant, varies the background
while preserving the order in fluctuations. Both interactions
therefore preserve the vector restriction and the quadratic
action at every order.

\subsection{The scalar interaction to all orders at zero photon field}
\label{sec:scalarflow}

Self-duality, the phase symmetry of the chiral multiplet and
\eqref{eq:rule} suffice to sum the interaction on free scalar
solutions, independently of Appendices~\ref{app:joining} and \ref{app:chiralflow}.

We take the positive real branch of $Q_H$, requiring $(H\cdot H)|>0$.
A constant scalar gives $H|=0$. For a single free plane wave,
$H|\propto k_\mu k_\nu$ with $k^2=0$ by \eqref{eq:waveQ}, so its
square also vanishes. A regular example is
$\ph=\ph_0+\tfrac12 h_{\rm s}P_{\mu\nu}x^\mu x^\nu$, where
$P_{\mu\nu}=n_\mu n_\nu+\eta_{\mu\nu}/4$, $n=\dd x^0$,
$\ph_0>0$ and $h_{\rm s}<0$. At the origin $H|=-64\ph_0 h_{\rm s}P$ and
$Q_H|=64\sqrt3\,|\ph_0 h_{\rm s}|$. We use this solution of $\Box\ph=0$
only near the origin. For this profile, \eqref{eq:scalarclosed} and
\eqref{eq:scalarcurrents} hold up to total derivatives and require
no integration over all spacetime.

We now retain the $\mathcal N=1$ chiral multiplet and set
the vector superfield $w_\alpha$ to zero. Write $\Phi$ for the
chiral superfield $W|_{\eta=\bar\eta=0}$, keeping $\theta,\bar\theta$
arbitrary. Thus $\Phi$ here equals $\sqrt{2}$ times the scalar
superfield denoted by $\Phi$ in Ref.~\cite[Eq.~(4.29)]{KR}.
Denote the coefficient of the quadratic term in $\eta$ by
$\Psi$. The reduced chiral constraint gives
\begin{equation}
 W=\Phi+e \Psi,\qquad
 \Psi=P_{\rm c}\bar\Phi,\qquad
 P_{\rm c}=-\tfrac12\Db^2,\quad \bar P_{\rm c}=-\tfrac12D^2 .
 \label{eq:evenW}
\end{equation}
The subscript $\chi$ will denote the $\mathcal N=1$ chiral
multiplet obtained by imposing \eqref{eq:evenW} and its conjugate.
The scalar is $\Phi|=\ph$. We normalize the quadratic
monomial $e=e(\eta)$ so that its coefficient is
$-\tfrac12\Db^2\bar\Phi$ on the reduced multiplet.
We use $\bar P_{\rm c}P_{\rm c}\bar\Phi=\Box\bar\Phi$. The
reflection of Ref.~\cite[Sec.~6.4]{partI} combined with
$W\mapsto-W$ makes the action even in the omitted vector.
With fermions zero, opposite rotations of $\theta_1,\theta_2$
forbid a term linear in the remaining complex auxiliary field.
Thus we may set both the vector and this auxiliary field to
zero on the branch connected to Maxwell theory, keeping $\ph$
off shell. Write $F^{\rm sc}=\mathrm{Res}_{\rm sc}F$ for
this restriction after all superspace operations.

Keep $\Phi,\Psi$ independent when taking the duality average.
Consider the rotations
\begin{align}
 (\Phi,\Psi)&\longmapsto(e^{i\omega} \Phi,e^{i\omega} \Psi),
       &&\text{free duality rotation},\nonumber\\
 (\Phi,\Psi)&\longmapsto(e^{i\alpha} \Phi,e^{-i\alpha} \Psi),
       &&\text{phase symmetry of the chiral multiplet}.
 \label{eq:twochi}
\end{align}
The second follows from
$W(\eta)\mapsto e^{i\alpha}W(e^{-i\alpha}\eta)$ and preserves
$\Psi=P_{\rm c}\bar\Phi$. It leaves $T_1$ and $\Delta$ invariant. In a product of
two chiral derivatives in \eqref{eq:charged}, the $\eta$ integral
pairs the constant term of one derivative with the quadratic
term of the other. Thus each pairing differentiates once with
respect to $\Phi$ and once with respect to $\Psi$, or their conjugates.
The second symmetry persists at every order.

Combining the two rotations with $\omega=-\alpha=\zeta/2$
gives a relation for each term $I_q=\Pi_q I$,
\begin{equation}
 I_q[\Phi,e^{i\zeta}\Psi]=e^{iq\zeta/2}I_q[\Phi,\Psi],
 \label{eq:scalarphase}
\end{equation}
where the conjugate fields transform with opposite phases.
With only the scalar present, the sole surviving component of
$P_{\rm c}\bar\Phi$ is its highest component, proportional to
$\Box\bph$. Hence $\Psi=0$ on a solution of $\Box\ph=0$.
Equation~\eqref{eq:scalarphase} then sets $I_q[\Phi,0]=0$ for every
$q\ne0$. The entire interaction on this configuration is its
phase average. Inserting \eqref{eq:rule} and differentiating
at fixed scalar gives
\begin{equation}
 \boxed{\begin{aligned}
 S_{\rm sc}-S_{0,\rm sc}
   &=\sinh\gamma\,\Fp^{\rm sc}
        +2\tanh(\gamma/2)\,\Fs^{\rm sc},\\
 \partial_\gamma S_{\rm sc}
   &=\cosh\gamma\,\Fp^{\rm sc}
        +\frac{\Fs^{\rm sc}}{\cosh^2(\gamma/2)}
 \end{aligned}}\qquad(\Box\ph=0).
 \label{eq:scalarclosed}
\end{equation}
The scalar need only solve the free equation. Expanding in $t$
gives
\begin{equation}
 S_{\rm sc}-S_{0,\rm sc}
  =t f^{\rm sc}-\frac{t^3}{76}\Delta^{\rm sc}
               +\frac{t^5}{152}\Delta^{\rm sc}+O(t^7),
 \qquad t=\sinh\gamma .
 \label{eq:scalarodd}
\end{equation}

\subsection{The off-shell scalar flow}
\label{sec:scalaroff}

Near $\Psi=0$ a term of $I_q$ with $k$ factors of $\Psi$ and
$\ell$ of $\bar\Psi$, including derivatives, has $k-\ell=q/2$ by
\eqref{eq:scalarphase}. This expansion is regular because
$Q_H|$ is independent of $\Psi$ for the superfields in
\eqref{eq:evenW}. Each chiral factor in \eqref{eq:tensor}
contains at most one spinor derivative with $i=2$. Hence the terms with $q\ne0$
contain at least $|q|/2$ factors of $\Box\ph$, $\Box\bph$ or
their derivatives. At third order the $q=\pm4$ terms in
\eqref{eq:fullthird} contain at least two such factors.
Off shell we must retain the full series
\begin{equation}
 \partial_\gamma S_{\rm sc}
 =\cosh\gamma\,\Fp^{\rm sc}
   +\frac{\Fs^{\rm sc}}{\cosh^2(\gamma/2)}
   +\cosh\gamma\sum_{n\ge2}n t^{n-1}
         \sum_{q\ne0}\mathrm{Res}_{\rm sc}\Pi_q F_n .
 \label{eq:scalarseries}
\end{equation}
The first correction from the sum is
$(2t/c)\,\mathrm{Res}_{\rm sc}(\int\!\dd^4x\,\dd^2\theta\,f_\Phi f_\Psi+\mathrm{c.c.})$
by \eqref{eq:chipair}, with $S_{0,\chi}=c\int\dd^8z\,\Phi\bar\Phi$.
Here $f_\Phi,f_\Psi$ are chiral functional derivatives taken
with $\Phi,\Psi$ independent, before imposing
$\Psi=P_{\rm c}\bar\Phi$ and its conjugate.
A term linear in $\Box\ph$ can vanish on a free solution
and still contribute to the first variation.

The operator $\RR$ in \eqref{eq:R} is singular at zero
electromagnetic field. Its extension $\RR_{\rm ext}$ in
\eqref{eq:joined} is regular near the quadratic scalar profile
of Sec.~\ref{sec:scalarflow}. There we can also use $\RR_\chi$
of Appendix~\ref{app:chiralflow}, which depends only on the
conformal supercurrent and the improved phase current of the
chiral multiplet. Both descriptions require $\Phi|\ne0$.
With the normalization \eqref{eq:currentcondition}, the two
integrated flows at fixed scalar agree up to boundary terms
wherever both are regular,
\begin{equation}
 \boxed{\displaystyle
 \partial_\gamma S_{\rm sc}
   =\mathrm{Res}_{\rm sc}\,\RR_{\rm ext}[J_{\rm ext}]
   =\mathrm{Res}_{\rm sc}\,\RR_\chi[
           \mathcal J_{{\rm N}\,\alpha\dot\alpha},L_\chi^{\rm imp}] .}
 \label{eq:scalarcurrents}
\end{equation}
The local phase currents may differ. In the dual sigma models
of Kuzenko and McArthur \cite{KMdual,KMmod}, including the
ModMax analogue, a phase symmetry acts on two chiral multiplets.
Here the Bianchi identity relates $\Psi$ to $\bar\Phi$.

\section{Conclusions and outlook}

An identically conserved improvement of the supercurrent
can change the flow even though it preserves the Ward identity.
For a constant auxiliary triplet, the shift \eqref{eq:bottom} of
the lowest component of $J$ cancels the discrepancy
\eqref{eq:obstruction}. It leaves the two variations used to normalize
the flow unchanged. At quadratic order in the triplet,
\eqref{eq:auxlocal} gives the improvement to all orders in
$\gamma$. The coefficient $Z_X$ in \eqref{eq:auxZ} agrees with
Part~I, Eq.~(102). Equation~\eqref{eq:family} gives a family of
currents that differ even on free solutions but generate the
same integrated deformation.

For the composite operator of Sec.~\ref{sec:prescription},
the flow from Maxwell theory determines the action of Part~I
order by order. The proof concerns a formal expansion about
a constant non-null electromagnetic field at zero scalar
expectation value. It leaves open the convergence of the series
and the possibility of an expansion about a nonzero null field.

A common metric variation for the photon and scalar kinetic
terms reproduces the scalar propagation cone of Part~I. The
ordinary stress-tensor root gives the same cone but misses
scalar self-interactions in a magnetic field. At first order in
the coupling, the two flows differ at fourth order in the scalar
wave amplitude, as shown in \eqref{eq:roots}. At zero photon
field the phase symmetry yields the closed expression
\eqref{eq:scalarclosed} on regular free scalar solutions.
Off shell, the two expressions in \eqref{eq:scalarcurrents}
agree after integration near the quadratic scalar profile of
Sec.~\ref{sec:scalarflow}. It remains to determine whether their local phase
currents can be chosen to coincide.

The nonzero coefficient $\kappa$ of Sec.~\ref{sec:unique} drops out
of the action, whereas the scalar propagation cone depends on
$\lambda_{\rm s}$. The $\mathcal N=1$ ModMax root flow of
Ref.~\cite{ferko} admits inequivalent $\Ntwo$ extensions even
when their photon and scalar speeds agree. By changing the phase average
in \eqref{eq:flow} we can add $\nu\Zs+\nu_{\rm pol}\Zs_{\rm pol}$
to $F_3$ while preserving self-duality, superconformal symmetry,
the quadratic action and the full $\mathcal N=1$ vector restriction.
The two free solutions in Sec.~\ref{sec:extra} show that $\nu$
and $\nu_{\rm pol}$ change the four-scalar interaction independently
at order $t^3$. Two further conditions select the action of Part~I
within this family. Requiring $X$ in \eqref{eq:twocopy} to be
polynomial excludes $\Zs$, and the mixed variation
\eqref{eq:mixedop} excludes $\Zs_{\rm pol}$.

Can one fix $\nu$ without assuming that $X$ is polynomial?
Following the two-dimensional definition of $T\bar T$ \cite{Zam},
one could study two insertions at separated superspace points
and ask whether the Ward identities fix the local terms in the
coincidence limit.

The ModMax and Born--Infeld flows commute in the photon
sector \cite{root,ferko}. A first test of whether
they commute off shell in $\Ntwo$ superspace is to apply
the two deformations to Maxwell theory in opposite orders and
compare the scalar and auxiliary terms at order $\lambda\gamma$,
where $\lambda$ is the Born--Infeld coupling \cite{BIflow}.

\section*{Acknowledgments}

\noindent\textit{Use of AI tools.} The author used OpenAI's
GPT-6.3 Astra and Anthropic's Claude Opus 5.5 to assist with
superspace calculations and the literature review. GPT-6.3
Astra also assisted in drafting. The author takes full responsibility
for the content of this paper.

\appendix
\section{Noether construction of the supercurrent}\label{app:noether}

To derive the current in \eqref{eq:impr1} and \eqref{eq:Jb},
we first vary the chiral and antichiral superfields independently.
In the conventions of Sec.~\ref{sec:ward}, the transformation
of Ref.~\cite[Sec.~4, Eqs.~(4.3)--(4.8)]{MSW} reads
\begin{align}
 \delta_L W&=\Lambda_L W+2\prB(\Wb b_L),\qquad
 b_L=i(\Db^{ij}L_{ij}-D^{ij}\bar L_{ij}),\nonumber\\
 \Lambda_L X&=2i\prB\big[D^{ij}(XL_{ij})-L_{ij}D^{ij}X\big]
 \label{eq:Lambda}
\end{align}
with the conjugate transformation for the antichiral field.
For a reduced field strength the first line equals
$\prB D^{ij}\delta V_{ij}$. To check this, set $X=W$ in
the last term of the second line, use $D^{ij}W=\Db^{ij}\Wb$
and move both barred derivatives through the projector.
For arbitrary chiral scalars $X,Z$, integration by parts gives
\begin{equation}
 \IC[Z\Lambda_L X]
  =2i\IF[L_{ij}(XD^{ij}Z-ZD^{ij}X)]
  =-\IC[X\Lambda_L Z].
 \label{eq:skew}
\end{equation}
Only the term $2\prB(\Wb b_L)$ in $\delta_L W$ and its
conjugate contribute to $\delta S_0=\IF[b_L j]$.

\subsection{Dependence on the local parameters}
Take $A=T_1$ or $\Delta$ in \eqref{eq:seed}. Let $\delta_\Lambda$
act on the independent chiral and antichiral superfields by
$\Lambda_L$ and its conjugate alone. We seek a local scalar $\YY[A]$
such that
\begin{equation}
             \delta_\Lambda A=\IF[b_L\,\YY[A]] .
 \label{eq:factor}
\end{equation}
Let $z=(x,\theta,\bar\theta)$ and
$x_\pm^\mu=x^\mu\pm i\theta_i\sigma^\mu\bar\theta^i$.
In \eqref{eq:Lambda} the terms with $D^{ij}X$ cancel.
By chirality, $\Db_{\dot\alpha j}D_\alpha^i X
=-2i\delta^i_j\partial_{\alpha\dot\alpha}X$, and a second
barred derivative annihilates this expression. Thus
$c_+X=\Lambda_L X-X\Lambda_L1$ differentiates only once
in $(x_+,\theta)$. Define $c_-$ by conjugation.
Equation~\eqref{eq:skew} gives
$\IC[c_+(XZ)+2XZ\Lambda_L1]=0$ for arbitrary chiral $X,Z$.
Integrating by parts yields $2\Lambda_L1=\operatorname{Div}_+ c_+$,
where $\operatorname{Div}_+$ is the divergence in the chiral
measure. Under a dilatation this measure has weight $4-4/2=2$,
so $X$ transforms with weight one.

For $b_L=0$ we have $\Db^{ij}L_{ij}=D^{ij}\bar L_{ij}$.
Applying $[D_\alpha^k,\Db_{\dot\alpha k}]$ to the two sides
gives equal vector parameters \cite[Eqs.~(4.3)--(4.4)]{MSW}.
The common parameter obeys both chirality constraints.
In particular, $c_+(x_+^\mu)-c_-(x_-^\mu)=
2i\big[c_+(\theta_i)\sigma^\mu\bar\theta^i+
\theta_i\sigma^\mu c_-(\bar\theta^i)\big]$
\cite[Eqs.~(2.1)--(2.3)]{MSW}. Thus $c_+$ and $c_-$ describe
one real superconformal transformation. For any $L$ define $v_L$ by
$v_L\theta=c_+(\theta)$, $v_L\bar\theta=c_-(\bar\theta)$ and
$v_L x=\tfrac12(c_+(x_+)+c_-(x_-))$.

The integrands $\ell$ of $T_1$ and $\Delta$ are superconformal
primaries of weight zero on independent chiral arguments
\cite[Secs.~3 and 5]{partI}. Since the full $\Ntwo$ measure
also has weight zero, $\delta_\Lambda\ell=\operatorname{Div}(\ell v_L)$
when $b_L=0$. For general $L$ the difference
\begin{equation}
 \mathcal F_z(L)=
       \big[\delta_\Lambda\ell-\operatorname{Div}(\ell v_L)\big](z)
 \label{eq:Fz}
\end{equation}
is linear in finitely many derivatives of the parameters.
It vanishes pointwise for $b_L=0$.

Translate $z$ to the origin in superspace and Taylor expand
the parameters. Count each $x$ as two powers and each $\theta$
or $\bar\theta$ as one. Let $(b_L)_n$ be the part of $b_L$ of order $n$. A spinor
derivative lowers the order by
one. Since $b_L$ contains two such derivatives, only terms
of order $n+2$ in $L,\bar L$ can contribute to $(b_L)_n$.

If two sets of terms of order $n+2$ give the same $(b_L)_n$,
their difference gives $b_L=0$ everywhere, since it contributes
only at order $n$. They therefore contribute equally to
\eqref{eq:Fz}. The constant and linear terms in the parameters
give zero by the same argument.

Only certain combinations of Taylor coefficients can occur in
$(b_L)_n$. For example, \eqref{eq:L} and integration by parts give
\[
  \LL D^{ij}=\LL\Db^{ij}=0,\qquad
  \LL b_L=0,\qquad \left.\LL\Omega\right|=1 ,
  \qquad \Omega=\Theta\Zb .
\]
Thus $(b_L)_8$ cannot consist of $\Omega$ alone. Other terms of
the same order must cancel its contribution to $\LL b_L$ at
the origin.

To find the allowed combinations, substitute the terms of order $n+2$ in
$L,\bar L$ into $i(\Db^{ij}L_{ij}-D^{ij}\bar L_{ij})$. Denote the independent
polynomials of order $n$ obtained in this way by $p_{na}$.
For each one choose a pair $L^{(na)},\bar L^{(na)}$ that gives
$p_{na}$. The index $a$ distinguishes independent polynomials
of the same order $n$. We can do this separately for each Lorentz and
$SU(2)_R$ tensor and each $U(1)_R$ charge, keeping conjugate
terms together to preserve reality.

Denote the corresponding Taylor coefficients at $z$ by $T_{na}b_L$,
with Grassmann coefficients written on the left. Then
\[
 (b_L)_n=\sum_a (T_{na}b_L)\,p_{na},\qquad
 C_{na}(z)=\mathcal F_z(L^{(na)}),\qquad
 \mathcal F_z(L)=\sum_{n,a}(T_{na}b_L)\,C_{na}(z).
\]
These parameters reproduce every $(b_L)_n$. Comparing Taylor
coefficients expresses $T_{na}b_L$ in derivatives of $b_L$ at $z$
without inverting any spacetime differential operator. Integrating by
parts in \eqref{eq:Fz} now gives
\begin{equation}
 \YY[A]=\Ree\sum_{n=0}^{8}\ \sum_a T_{na}^{\rm t}C_{na}(z) .
 \label{eq:lift}
\end{equation}
Here $T_{na}^{\rm t}$ moves the derivatives in $T_{na}$ onto
$C_{na}$ with the Grassmann signs. Counting each spacetime
derivative twice, at most ten spinor derivatives can act on
a parameter in \eqref{eq:Fz}. Equation~\eqref{eq:Lambda}
supplies six and \eqref{eq:tensor} supplies four. Two already
occur in $b_L$, so the sum in \eqref{eq:lift} ends at $n=8$.
Any two choices that agree for all allowed $(b_L)_n$ give the
same integrated variation. Since the original $L_{ij}$ and
its conjugate are arbitrary, both $D^{ij}$ and $\Db^{ij}$
annihilate the difference of the two currents.

Comparing coefficients of $L_{ij}$ in \eqref{eq:factor} by
\eqref{eq:skew} gives
$\Db^{ij}\YY[A]=2(WD^{ij}A_W-A_WD^{ij}W)$ and its conjugate
equation. The Maxwell bilinear and the term $2\prB(\Wb b_L)$ in
\eqref{eq:Lambda} restore the full variation on reduced fields.
For $A=T_1$ or $\Delta$, the resulting $\YY[A]$ is real, has $q=0$
and scales as $\lambda^2$ under a common rescaling of the fields.
On a purely electromagnetic background the only possible
term in $\YY[f]$ is proportional to $\Ff\Fb$. Its coefficient
vanishes by spin symmetry. The denominators after differentiation are odd
powers
$Q_H^{2k+1}$. The numerator of the corresponding coefficient must
therefore contain $2k+2$ identical electromagnetic spinors of each
chirality. A symmetric product of an even number of identical
spin-one fields contains only even spins. It cannot give the spin
one required for either pair of indices. This proves $y_F(0)=0$ in
\eqref{eq:hzero} for this choice of current without using the flow
equation.

\subsection{Higher orders}
Take two interactions $A,B$ satisfying \eqref{eq:factor}. Using the
product rule and \eqref{eq:skew}, the terms in which $\Lambda_L$
acts on $A_W$ and $B_W$ cancel, leaving
\begin{equation}
 \YY[\PP(A,B)]=\dd_W\YY[A][B_W]+\dd_W\YY[B][A_W].
 \label{eq:Ypair}
\end{equation}
The conjugate formula holds for $\bp$. In varying $A_W$ and
$B_W$ we keep $b_L$ fixed and include all terms in the functional
derivatives. Since $\Lambda_L$ preserves the charge, we can
collect the terms of charge $q$ before or after variation.
Equations~\eqref{eq:condition} and \eqref{eq:next} give the
terms with $q=0$, and \eqref{eq:charged} gives the remaining
terms as products of chiral or antichiral derivatives. We
apply \eqref{eq:Ypair} to each complex term before adding its
conjugate. To obtain $\YY[h]$ we solve \eqref{eq:paired} for
$h$ to the same order and then use \eqref{eq:Ypair} with $U$
in place of $W$. No higher coefficient of the action enters.

\section{Reconstructing the interaction tensors from the supercurrent}\label{app:rec}

To derive \eqref{eq:rec}, first take $F,\bar F$ to be fixed
quadratic polynomials in the Grassmann parameters introduced
below, with $F^2,\bar F^2\ne0$. We subsequently determine their coefficients
from the
electromagnetic components of $J$ itself.

\subsection{Ordering the spinor derivatives}
Introduce independent Grassmann parameters $\zeta_i^\alpha$ and
$\bar\zeta^{\dot\alpha i}$ and define
\[
 X=\zeta_i^\alpha D_\alpha^i,\quad
 Y=\bar\zeta^{\dot\alpha i}\Db_{\dot\alpha i},\quad
 \ell^{\alpha\dot\alpha}=-2i\zeta_i^\alpha\bar\zeta^{\dot\alpha i},
 \qquad \mathcal M[J]=e^Ye^XJ .
\]
The coefficients of $\mathcal M[J]$ list the ordered spinor derivatives
of $J$. The translation parameter $\ell^{\alpha\dot\alpha}$ enters
through $\ell\cdot\partial=\ell^{\alpha\dot\alpha}
\partial_{\alpha\dot\alpha}$. Since
$[Y,X]=\ell\cdot\partial$ commutes with both operators, chirality gives
\begin{equation}
 \mathcal M[W\Wb]=(e^{\ell\cdot\partial}w)\bar w
       =\big(e^{\ell\cdot(\partial+\lambda)}a\big)b,\qquad
 w=e^XW,\quad\bar w=e^Y\Wb .
 \label{eq:ordered}
\end{equation}
For a polynomial $v$ quadratic in $\zeta$ define
\[
 \ell_F(v)=\frac{[\zeta^4](vF)}{[\zeta^4]F^2},\qquad
 \ell_{\bar F}(\bar v)
 =\frac{[\bar\zeta^4](\bar v\bar F)}{[\bar\zeta^4]\bar F^2}.
\]
Here $\zeta^4$ denotes the ordered product of all four parameters.
The ratios extract the components along the background polynomials
$F,\bar F$. Using subscripts to count powers
of $\zeta$ or $\bar\zeta$, set
\[
 s_F=\ell_F(w_2),\qquad a=w/s_F,\qquad b=s_F\bar w,\qquad
 \lambda_\mu=s_F^{-1}\partial_\mu s_F .
\]
This choice gives $\ell_F(a_2)=1$. The relative normalization $s_F$ cancels
in products with
equal powers of $a$ and $b$. Its spacetime dependence enters
through $\lambda_\mu$. We determine $a,b,\lambda$ from $\mathcal M[J]$.

\subsection{Solving for the fields order by order}
Expand about $(a,b,\lambda)=(F,\bar F,0)$. At each order subtract
the terms already determined from $\mathcal M[J]$ and denote the remainder
at that order by $N$. Denote the corresponding changes of $a,b,\lambda$ by $A,B,k$.
In this appendix $B_s$ labels a term of degree $s$ in $\bar\zeta$,
independent of the improvements in the flow. The changes enter as
\begin{equation}
 N=FB+(e^{\ell\cdot\partial}A)\bar F+
  F\bar F\sum_{m=1}^4\frac{(\ell\cdot\partial)^{m-1}(\ell\cdot k)}{m!}.
 \label{eq:linear}
\end{equation}
Write $N_{(r,s)}$ for the terms with $r$ factors of $\zeta$ and $s$
of $\bar\zeta$. Comparing coefficients gives, in order,
\begin{align}
 B_2&=\ell_F(N_{(2,2)}),&
 A_r&=\ell_{\bar F}(N_{(r,2)}-\delta_{r2}FB_2),\nonumber\\
 F\bar F\,\ell\cdot k&=N_{(3,3)}-(\ell\cdot\partial A_2)\bar F,&
 B_s&=\ell_F\big([N-(e^{\ell\cdot\partial}A)\bar F]_{(2,s)}\big).
 \label{eq:recursion}
\end{align}
In the third equation the coefficients of the terms cubic in
$\zeta$ determine the linear factor multiplying $F$. For
example, since $F^2\ne0$ we can choose coordinates in which
$F=\zeta_0\zeta_1+\zeta_2\zeta_3$. Each of the four products
$F\zeta_r$ ($r=0,\ldots,3$) then contains a different set of three coordinates.
We can extract the factor multiplying $\bar F$ in the same way.
For general $J$ the remaining bilinear need not be proportional
to $\zeta_i^\alpha\bar\zeta^{\dot\alpha i}$. We define $k$ by
taking half the trace over the internal indices and dividing
by $-2i$, as in the definition of $\ell^{\alpha\dot\alpha}$.
This fixes $k$ even for currents that cannot be written
as $W\Wb$.

For example, multiply the constant polynomials $F,\bar F$ in the
independent chiral and antichiral fields by
$e^{i\omega(x_+)}$ and $e^{-i\omega(x_-)}$, respectively. By \eqref{eq:ordered}
the phase cancels
in $\mathcal M_{(2,2)}=F\bar F$, while
$\mathcal M_{(3,3)}=iF\bar F\,\ell\cdot\partial\omega$ gives
$k_\mu=i\partial_\mu\omega$ at first order by \eqref{eq:recursion}.
This calculation assumes no local duality symmetry of the vector multiplet.
\paragraph{Locality of the expansion.}
A supertranslation takes the calculation at the origin to any
superspace point. We count each fluctuation and each of the
eight original Grassmann coordinates once. The parameters $\zeta,\bar\zeta$
merely
label the coefficients of $\mathcal M[J]$. At order zero
$(a,b,\lambda)=(F,\bar F,0)$. At order $d>0$, every product
of two or more corrections in \eqref{eq:ordered} involves only
lower orders. Spacetime derivatives preserve this counting.
The translation contains at most four powers of $\ell$, so each
step of \eqref{eq:linear}--\eqref{eq:recursion} adds only
finitely many derivatives. A term with $r$ fluctuations can
contain at most eight Grassmann coordinates, so the calculation
ends by order $r+8$.

Each variation removes at most one fluctuation. To compute
the $s$th variation of $\RR$ through order $r$ in fluctuations
it therefore suffices to expand the integrand through order
$r+s$. Integration by parts redistributes only finitely many
derivatives. The same counting applies after expressing
$F,\bar F$ in terms of $J$ below.

Take $\pr[J]=\Ree(a_0b_0)$. To reconstruct \eqref{eq:tensor}, read
the first three coefficients of $a^m,b^m$ as the scaled value,
first and second spinor derivatives of $W^m,\Wb^m$, with the
exponential ordering of \eqref{eq:ordered}. Replace the spacetime
derivatives on the two sides by $\partial_\mu+m\lambda_\mu$ and
$\partial_\mu-m\lambda_\mu$, respectively. For instance
$(\partial_\mu+m\lambda_\mu)(s_F^{-m}W^m)=s_F^{-m}\partial_\mu W^m$.
Use the real part of the resulting tensor. This gives
$H_{\rm rec}=-4K_{11,\rm rec}$ and $K_{\rm rec}=K_{33,\rm rec}$.
Equation~\eqref{eq:ordered} proves all three identities
\eqref{eq:rec} by substitution. Equation~\eqref{eq:recursion} never
uses $\mathcal M_{(0,0)}=J$ without derivatives. Thus a constant shift of $J|$
leaves all three expressions unchanged.

\subsection{Determining the electromagnetic spinors}
In \eqref{eq:T} write $A=(\alpha\beta)$ and
$\dot A=(\dot\alpha\dot\beta)$ for symmetric spinor pairs. Let
$G^{AB}$ and $\bar G^{\dot A\dot B}$ denote the contraction
matrices of Sec.~\ref{sec:setup}, with antidiagonal $(1,-2,1)$
in the $(00,01,11)$ basis. The transpose in this appendix and in
Sec.~\ref{sec:counter} uses these contractions. In particular
\[
 (TT^{\rm t})_A{}^B
 =T_{A\dot A}\,\bar G^{\dot A\dot B}\,
                 T_{C\dot B}\,G^{CB},\qquad
 \tr(TT^{\rm t})=T\cdot T .
\]
For $T_{A\dot A}=v_A\bar v_{\dot A}$ the only nonzero eigenvalue
on a non-null background is $(v\cdot v)(\bar v\cdot\bar v)$.
For example, $v=(1,0,i)$ has $v\cdot v=2i$ even though the sum
of its three component squares is zero. Let $\lambda_\parallel$ be the
eigenvalue that remains nonzero when fluctuations are turned off,
and set
\begin{equation}
 p_T(x)=\det(x{\bf1}-TT^{\rm t}),\qquad
 P_\parallel=\frac{\operatorname{adj}(\lambda_\parallel{\bf1}-TT^{\rm t})}
                         {p_T'(\lambda_\parallel)}.
 \label{eq:projector}
\end{equation}
Here $\operatorname{adj}$ denotes the transpose of the cofactor
matrix and the prime denotes differentiation with respect to the
argument of $p_T$. Since $p_T'(\lambda_\parallel)|$ is nonzero, we can solve
$p_T(\lambda_\parallel)=0$ one order at a time about this root.
$P_\parallel$ selects the corresponding electromagnetic spinor.
Factor $P_\parallel T$ into two spinors with the normalization of
\eqref{eq:T} on a purely electromagnetic field. The identity
$(TT^{\rm t})T=T(T^{\rm t}T)$ gives the same choice on the dotted
side. These spinors determine $F,\bar F$. Under
$F\to cF,\bar F\to c^{-1}\bar F$ the two factors $a,b$ rescale
oppositely, leaving the final expressions unchanged. Under
$J\to cJ$ for real $c>0$ we can multiply $F,\bar F$ and both
reconstructed factors by $\sqrt c$. Hence $\BB[cJ]=c\BB[J]$.

We hold $F,\bar F$ fixed when taking derivatives in
\eqref{eq:recursion}. Only afterwards do we substitute their
expressions in terms of $J$. Equation~\eqref{eq:rec} holds
for every nearby constant choice of $F,\bar F$, so it also
holds after this substitution. A subsequent variation of
$\RR[J]$ must include the variation of $F,\bar F$.

\section{Dependence on the auxiliary triplet}\label{app:triplet}

We check \eqref{eq:rule} for a nonzero auxiliary triplet.
Keep $z,w$ independent until we impose the Bianchi identity.
Write $D=(1-z^2)(1-w^2)$ as in \eqref{eq:D}. For
an interaction $X$, let $X_0$ be its density on constant fields
divided by $ab$. Let $X_\Sigma$ denote the coefficient of
$\bph\Sigma\ph$. At fixed electromagnetic polarization we obtain
\begin{equation}
 \begin{array}{c|cc}
     &X_0&X_\Sigma\\ \hline
 f   &D/2&(1+z^2)(1+w^2)\\
 \Fs &0&D\\
 \Fp &D/2&2(z^2+w^2)
 \end{array}
 \label{eq:table}
\end{equation}
Consequently, for the terms with $q=0$ in the coupling derivative,
\begin{equation}
 (\dot G)_0=\tfrac12\cosh\gamma\,D,\qquad
 (\dot G)_\Sigma=2\cosh\gamma\,(z^2+w^2)+(1-\tau^2)D .
 \label{eq:auxprediction}
\end{equation}
Both expressions contain at most four powers of the auxiliary
field. Terms with $q\ne0$ need not obey this bound.

\subsection{The scalar kinetic term for a nonzero auxiliary triplet}
The first scalar variation of $W^3$ is $-6a^2(1-z^2)\Theta\ph$.
The chiral and antichiral factors in $K_{33}$ therefore
supply $1-z^2$ and $1-w^2$, respectively. Since the background value of $Q_H$
is independent of the
triplet, the result at zero triplet (Part~I, Eq.~(138)) gives
$(\Fs)_\Sigma=D$.

To compute the contribution of $T_1$, take a null momentum transverse
to the magnetic field. Then $P=0$ and the ordinary kinetic term
drops out. The only symmetric tensors available for the two momentum
indices are the metric and $T_F/r$. Normalize the two electromagnetic
amplitudes separately so that $a=b=1$ and write
$C_\theta=\vartheta_0\vartheta_2+\vartheta_1\vartheta_3$, $C_{\bar\theta}=\bar\vartheta_0\bar\vartheta_2+\bar\vartheta_1\bar\vartheta_3$.
For the wave \eqref{eq:wave} put $v_+=\eps e^{i\zeta}$,
$v_-=\eps e^{-i\zeta}$, $L=2(\vartheta_1\bar\vartheta_1+\vartheta_3\bar\vartheta_3)$, $E=e^{-L}$.
Then $W=-C_\theta+z\Tt+v_+E$ and
$\Wb=C_{\bar\theta}+w\Tb+v_-E$. Opposite momenta and opposite chiral
translations give the same exponential. In the following calculation
$z,w$ are the triplet ratios and $\bar\vartheta_r$ the barred Grassmann coordinates.

Write $\delta_Q=Q_H^2/256-1$ and $\mathcal U=W^2\Wb^2/8$.
Subscripts $0,1,2$ on $\mathcal U,\delta_Q$ count scalar variations.
Expanding the denominator and extracting the coefficient of
$\Omega v_+v_-$ gives
\begin{equation}
 [\Omega v_+v_-]\frac{\mathcal U}{\sqrt{1+\delta_Q}}
 =[\Omega v_+v_-]\left(\mathcal U_2-\tfrac12\mathcal U_0(\delta_Q)_2
                        -\tfrac12\mathcal U_1(\delta_Q)_1\right).
 \label{eq:Ttable}
\end{equation}
There is no contribution from $\mathcal U_0(\delta_Q)_1^2$ because $\mathcal U_0$ already
contains all eight Grassmann coordinates and $(\delta_Q)_1|=0$. In the
product $\mathcal U_1(\delta_Q)_1$ we need only the terms with two $\vartheta_r$ and no
$\bar\vartheta_r$ in $[v_-](\delta_Q)_1$, and the terms with two $\bar\vartheta_r$ and no $\vartheta_r$
in $[v_+](\delta_Q)_1$. We denote the coefficients of $v_\pm$ by $(\delta_Q)^\pm$.
The ordered pair in the subscript counts unbarred and barred
coordinates. Contracting the linear variation of $H$ with
$H_0/128$ gives
\begin{align}
 (\delta_Q)^-_{(2,0)}&=-8(\vartheta_0\vartheta_2+7\vartheta_1\vartheta_3)+24z\,\Tt,\nonumber\\
 (\delta_Q)^+_{(0,2)}&=8(\bar\vartheta_0\bar\vartheta_2+7\bar\vartheta_1\bar\vartheta_3)+24w\,\Tb .
 \label{eq:linearq}
\end{align}
For example, set all $\bar\vartheta_r=0$ in the first projection. Acting on
the negative-frequency scalar, the barred derivative in the mixed
term gives $-4\bar y_1\vartheta_{2i-1}v_-$ for $i=1,2$. The terms in
\eqref{eq:tensor} with spacetime derivatives, mixed derivatives
and spinor derivatives alone contribute, respectively,
\[
  8(-C_\theta+z\Tt),\qquad -32\vartheta_1\vartheta_3+16z\Tt,\qquad -16\vartheta_1\vartheta_3 .
\]
Complex conjugation gives the barred projection. Collecting
the three contributions to \eqref{eq:Ttable}, we obtain
\begin{align}
 [\Omega v_+v_-]\mathcal U_2&=8,\qquad
 [\Omega v_+v_-]\big(\mathcal U_0(\delta_Q)_2\big)=24D,\nonumber\\
 [\Omega v_+v_-]\big(\mathcal U_1(\delta_Q)_1\big)
 &=(1-w^2)(32-24z^2)+(1-z^2)(32-24w^2).
 \label{eq:Tentries}
\end{align}
Here $E^2$ gives the first entry and $(\delta_Q)_2|=48v_+v_-$
the second. Dividing \eqref{eq:Ttable} by $\Sigma=2$ and adding
$19D$ gives the first row of \eqref{eq:table}.

Before imposing the Bianchi identity, the highest chiral component
is independent. To check whether it contributes at quadratic order
in $\PP$ or $\bp$, add $c\Theta$ and a lowest component $\ph$ to
the chiral field. By dimensional analysis the term proportional
to $\ph c$ has no spacetime derivatives. At zero momentum the
chiral factor in $Q_H$ is proportional to
$(\Sc W\cdot\Sc W)^{1/2}$. Its inverse, normalized to unity at
$c=0$, is $1+c\Ff/2+O(c^2)$ since
$\Sc\Ff\cdot\Sc\Theta=-\Ff$ and $\Sc\Tt=0$. Multiplying $W^2$ by
this inverse, the terms proportional to $\ph c$ with four chiral
coordinates cancel,
\[
 2\ph c\Theta+\ph c(\Ff+z\Tt)\Ff=0.
\]
The barred calculation is identical. The mass dimension and the
scaling in the fields exclude terms with two highest components.
$R$ charge excludes a highest component multiplying the lowest
component of the opposite chirality. For $\Fs$ the first variations of $W^3$
and $\Wb^3$
already exclude these terms.

\subsection{The quadratic auxiliary term to all orders in the coupling}
\label{app:auxall}

Part~I, Eqs.~(99)--(102), obtained the quadratic auxiliary term
from the $\mathcal N=1$ restriction. We derive it directly from
\eqref{eq:rule} to determine the corresponding improvement of
the $\Ntwo$ current. We keep the electromagnetic field and the
triplet constant. The expansion below is in the triplet amplitude.

Write $U=A\Ff+X_U\Tt$, $\Ub=B\Fb+Y_U\Tb$ and keep the two
amplitudes $X_U,Y_U$ independent. With $\rho=t/(C+1)$, phase
invariance, scaling and parity give
\begin{equation}
 \frac h\Vol=\rho AB-\frac{\lambda_X}{2}
       \left(\frac BA X_U^2+\frac AB Y_U^2\right)+O(X_U^4).
 \label{eq:auxh}
\end{equation}
The remainder counts total triplet degree. To exclude $X_UY_U$,
note that \eqref{eq:constant} is even in each triplet variable.
For constant fields the density of the chiral product in
\eqref{eq:pairing} is
$\tfrac12[-(\partial_a L_1)(\partial_a L_2)+(\partial_X L_1)(\partial_X L_2)]$
for two interaction densities $L_1,L_2$.
This product, its conjugate, the phase average and the change
of variables \eqref{eq:station} preserve the separate evenness
at each order.

Set $\zeta=b/a$, $w_0=(\zeta-\rho)/(1-\rho\zeta)$ and
\[
 K_\rho=1-\rho^2,\qquad L=1-\rho\lambda_X,\qquad R=\rho-\lambda_X .
\]
At zero triplet $B/A=w_0$ by Sec.~\ref{sec:normalization}.
Using $W=U-2p$ and $I_W=p$ gives
\[
 X=(1+\lambda_X w_0)X_U+O(X_U^3),\qquad
 \partial_X(I/\Vol)=-\frac{\lambda_X(\zeta-\rho)}{L-R\zeta}\,X+O(X^3).
\]
Since $X^2$ has charge two, the phase average retains just the
term linear in $\zeta$ in its coefficient. The coefficient of
$\zeta$ in $(\zeta-\rho)/(L-R\zeta)$ is
$(L-\rho R)/L^2=K_\rho/L^2$. On these fields $D_{33}=0$, so
\eqref{eq:rule} gives $-t/2$ for the coefficient of $\zeta X^2$.
Thus, with $s_\gamma=\sqrt{1+2t^2}$,
\begin{equation}
 \frac{\lambda_X K_\rho}{L^2}=t,\qquad
 \lambda_X=\frac{2t(C+1)}{(1+s_\gamma)^2}
        =t-\tfrac34t^3+O(t^5).
 \label{eq:auxlambda}
\end{equation}
Indeed $u_X=\rho\lambda_X$ satisfies $u_X/(1-u_X)^2=t^2/2$ with $u_X(0)=0$.
The parameters $(\tau,\rho)$ of Part~I, Eq.~(101), are
$(\rho,\lambda_X)$ here. Taking $h=2\rho f$ would give
$\lambda_X=2\rho=t-t^3/4+O(t^5)$, in conflict with
\eqref{eq:auxlambda}.

Now set $b=\bar a$, $Y_{\rm a}=X$ real and $\xi_F=x/r=-\Ree\zeta$.
Adding the Maxwell term $X^2/2$ gives $L_{\rm aux}^{(2)}=Z_X X^2/2$.
Since $|w_0|=1$, we obtain
\begin{equation}
 \boxed{\displaystyle
 Z_X=\frac{1-\lambda_X^2}{|1+\lambda_X w_0|^2}
     =\frac{C(C+t\xi_F)}{s_\gamma-t\xi_F}.}
 \label{eq:auxZ}
\end{equation}
For the second equality put $\omega_X=R/L=-t/(C+s_\gamma)$ and use
$L^2-R^2=K_\rho(1-\lambda_X^2)$. Then
$Z_X=(1-\omega_X^2)|1-\rho\zeta|^2/(K_\rho|1-\omega_X\zeta|^2)$.
Taking $\upsilon=-1/\zeta$ in Part~I, Eq.~(101), gives
$w=-\lambda_X w_0$, so \eqref{eq:auxZ} agrees with Eq.~(102)
there for each triplet direction.
The coefficient is positive for $|\xi_F|\le1$ at every finite
real $\gamma$, and its purely electric and magnetic values
satisfy $Z_X(1)Z_X(-1)=1$.

\subsection{The lowest component of the improved current}
\label{app:auxcurrent}

We work at fixed $U$ on the constant fields of \eqref{eq:auxh}.
Take $B=\bar A$, $Y_U=\bar X_U$ and write $a_0=|A|$,
$z=X_U/A$, $\xi=|z|$. A phase rotation of $U$ makes $X_U$
real without changing $z$ or $J$. From \eqref{eq:auxh} the
coefficients of $p=p_{\Ff}\Ff+p_{\Tt}\Tt$ are
\[
 p_{\Ff}=-\frac B2\left[\rho+\frac{\lambda_X}{2}(z^2-\bar z^2)\right]
       +O(a_0\xi^4),\qquad
 p_{\Tt}=-\frac{\lambda_X B}{2}z+O(a_0\xi^3).
\]
For real $X_U$, \eqref{eq:YY} gives
$2(B\bar p_{\Tt}-X_U\bar p_{\Ff})/a_0^2=R\bar z+O(\xi^3)$
for the $\Tt\Fb$ coefficient of $\YY[h]/a_0^2$.
Its $\Ff\Fb$ coefficient vanishes at $\xi=0$ by the spin argument
of Appendix~\ref{app:noether}, preserved by \eqref{eq:Ypair}
since the variations there only change the photon amplitudes.
It also vanishes at order $\xi^2$. In \eqref{eq:hzero},
with primes along the real triplet, $-A p_{\Ff}'$ is imaginary
at linear order and $X_U p_{\Tt}'-p_{\Tt}$ vanishes at that order.
The coefficients of $\Ff\Fb,\Tt\Fb,\Ff\Tb,\Tt\Tb$ in
$\Jb/a_0^2$ are therefore
\[
 k_0=K_\rho+O(\xi^4),\quad k_1=Lz+R\bar z+O(\xi^3),\quad
 k_2=\bar k_1,\quad k_3=(1-\lambda_X^2)\xi^2+O(\xi^4).
\]

The scaling of $\Jb$ implies $\Jb|=0$ as in Sec.~3.2.
Only $m=J|$ changes under the improvement. The reconstruction
discards $m$ and replaces $k_3$ by $k_1k_2/k_0$. Write
$\psi=k_3-k_1k_2/k_0$. In the highest component of
$J^2(J-\pr[J])$ we need $m$ times the square of the $(2,2)$
part of $J$ and twice $m$ times its product with $a_0^2\psi\Tt\Tb$.
Allowing the coefficient $16\kappa$ of Sec.~\ref{sec:unique},
we obtain from \eqref{eq:R}
\begin{equation}
 \frac{\RR[J]}{a_0^2\Vol}=R_b+\frac{\kappa m}{a_0}
 \frac{2k_0R_b+2k_3\psi}{k_0^{3/2}},\qquad
 R_b=\frac{k_0^2-k_1^2-k_2^2+k_3^2}{2k_0}.
 \label{eq:Rtrip}
\end{equation}
At $\xi=0$, $R_b=K_\rho/2=\dot\rho$, so $m=0$ there
by \eqref{eq:envelope}. Since $SU(2)_R$ excludes a linear
term, both $m$ and $\psi$ start at order $\xi^2$.
To quadratic order \eqref{eq:envelope} and \eqref{eq:Rtrip} give
\begin{align*}
 \frac{\dot h|_U}{a_0^2\Vol}
    &=\frac{K_\rho}2-\dot\lambda_X\,\Ree z^2+O(\xi^4),\\
 \frac{\RR[J]}{a_0^2\Vol}
    &=\frac{K_\rho}2-\frac{(L^2+R^2)\Ree z^2+2LR|z|^2}{K_\rho}
       +\kappa\sqrt{K_\rho}\,\frac m{a_0}+O(\xi^4).
\end{align*}
For the chosen Noether representative and the linear correction
in \eqref{eq:R}, the coefficient of $m$ is nonzero and
\eqref{eq:family} vanishes on constant fields. Thus the shift
is unique at this order in the triplet, to all orders in $\gamma$,
\begin{equation}
 \boxed{\displaystyle
 \frac{\kappa m}{a_0}=
 \frac{2LR|z|^2+(L^2+R^2-K_\rho\dot\lambda_X)\Ree z^2}{K_\rho^{3/2}}
 +O(\xi^4).}
 \label{eq:auxm}
\end{equation}
For $z=\xi e^{-i\phi_F}$ the quadratic term is
$\xi^2[-t+\tfrac54t^2\cos(2\phi_F)+O(t^3)]$. The first term
reproduces \eqref{eq:bottom} for $\kappa=1$. The second
requires an improvement at order $t^2$ for generic $\phi_F$.
Higher powers of $J-\pr[J]=m+a_0^2\psi\Tt\Tb$ in Sec.~4.1
contribute only at order $\xi^4$ or higher.

For $\gamma>0$ the quadratic part of $\kappa m$ is strictly
negative for every phase. Hence $m$ itself has this sign for
$\kappa>0$ and the opposite sign for $\kappa<0$. Indeed $R/L=\omega_X<0$ and differentiating
$\omega_X=-t/(C+s_\gamma)$ gives $\dot \omega_X=-(1-\omega_X^2)/(2Cs_\gamma)$.
Using $K_\rho\dot\lambda_X/L^2=(1-\omega_X^2)/2-\dot \omega_X$ gives
\[
 \frac{L^2+R^2-K_\rho\dot\lambda_X}{-2LR}
 =\frac{t}{s_\gamma}+\frac{t}{2(s_\gamma+C)}
 <\sqrt{2}-\tfrac12<1 .
\]
Since $|\Ree z^2|\le |z|^2$, the phase-dependent term cannot
cancel the first term in \eqref{eq:auxm}. This holds also for a
real triplet in $W$. In that case use $A=(a-\rho b)/K_\rho$ and
$z=K_\rho X/(La-Rb)$ to the required accuracy. This continuation of a single coefficient
does not establish convergence of the full action.

\paragraph{A local expression for the shift.}
The two combinations in \eqref{eq:auxm} can be read off from
$j_U=U\Ub$. Here hats denote superfields built from $j_U$. Put
\[
 \widehat a=\tfrac14\sqrt{Q_{j_U}},\qquad
 \widehat P=\Ree(\prD\prB j_U^2),\qquad
 c_{\Tt}=\Ree\big[(D^{ij}\Tt)(\Db_{ij}\Tb)\big],
\]
where $c_{\Tt}$ is a nonzero constant fixed by \eqref{eq:forms}.
Define
\[
 \widehat u=\frac{\Ree(D^{ij}\Db_{ij}j_U)}{c_{\Tt}\widehat a^2},\qquad
 \widehat v=\frac12\left(1+\widehat u^2-\frac{\widehat P}{4\widehat a^4}\right).
\]
On the constant fields $\widehat a=a_0$. Since $D^{ij}\Ff=0$ and
$j_U^2=4a_0^4|1-z^2|^2\Omega$, we have $\widehat u=|z|^2$,
$\widehat v=\Ree z^2$ and $j_U^2/\widehat P=\Omega$. Hence
\begin{equation}
 B_{\rm aux}=\frac{j_U^2}{\widehat P}
 \frac{\widehat a}{\kappa K_\rho^{3/2}}
 \left[2LR\,\widehat u+(L^2+R^2-K_\rho\dot\lambda_X)\widehat v\right]
 \label{eq:auxlocal}
\end{equation}
gives $(\LL B_{\rm aux})|=m+O(a_0\xi^4)$ by \eqref{eq:L}.
The denominators are regular near the reference field. At
first order in $t$ this gives \eqref{eq:bottom} for $\kappa=1$
without expanding in $\xi$. Although $\LL B_{\rm aux}$ is identically
conserved for general superfields, the matching above applies
to constant fields. For spacetime-dependent fields we use
\eqref{eq:Bn}.

\section{The mixed scalar variation of \texorpdfstring{$jK_{22}$}{j K22}}
\label{app:mix}

We verify \eqref{eq:mixed2} using the conventions of
\eqref{eq:forms}. Let $F=\Ff=-C_\theta$, $G_0=\Fb=C_{\bar\theta}$ and use the same
background in both copies. We list a symmetric spinor as
$(v_{00},v_{01},v_{11})$ and write
$(v\otimes w)_{\alpha\beta\dot\alpha\dot\beta}
=v_{\alpha\beta}w_{\dot\alpha\dot\beta}$. Thus $\Sc F$ lists the components of
$\Sc_{\alpha\beta}F$, while $\Sc(y)F$ is their contraction
with $y^\alpha y^\beta$. With $n=(1,0,1)$, the background satisfies
\[
 \Sc F=n,\qquad \bar{\Sc}G_0=-n,\qquad
 H_0=8n\otimes n,\qquad Q_0=16,\qquad n\cdot n=2 .
\]
We need the coefficient of $\delta_A\ph_A\,\delta_B\bph_B$
in \eqref{eq:mixedop}. The chiral and antichiral variations
are $e^{i\zeta}E$ and $e^{-i\zeta}E$ with $\zeta=x^0-x^3$
and $E=\exp[-2(\vartheta_1\bar\vartheta_1+\vartheta_3\bar\vartheta_3)]$. The highest scalar components
required by the Bianchi identity vanish at this momentum.
We suppress the two spacetime phases, which cancel in the product.

Consider first the ordered term $N_A\cdot X_{2B}/Q_B^2$.
The unvaried $jK_{22}$ is proportional to $\Omega$, so the variation
of its denominator gives zero. The first variation of $H_A$ contains
at least two Grassmann coordinates. From the second factor we
therefore need just the terms with four $\vartheta_r$ and two $\bar\vartheta_r$.
Only the last term of \eqref{eq:tensor} can supply them. Using
$F\Sc(F^2)=F^2\Sc F$ and $G_0^2=-2\Zb$, one finds
\begin{align}
 [\delta_B(jK_{22})]_{(4,2)}
 &=2F^2 n\otimes\left(\bar{\Sc} G_0^2+2G_0\bar{\Sc}G_0\right)
   \nonumber\\
 &=8\Theta\, n\otimes
              \left(\bar{\Sc}\Zb+G_0 n\right).
 \label{eq:mixedB}
\end{align}
The subscript $(4,2)$ denotes four $\vartheta_r$ and two $\bar\vartheta_r$.
The term along $n\otimes n$ drops out because $N_0\cdot\delta N_A=0$.

For the other factor put $\vartheta_r=0$ after taking the derivatives and
write $H_+=\delta_A H_A$. Let $\bar P$ remove the part along the
dotted $n$, so $\bar P v=v-n(n\cdot v)/2$. Contracting the undotted
indices with $n$ gives
\[
 n\cdot\delta N_A=\frac1{16}\bar P(n\cdot H_+).
\]
To perform the dotted contraction write
\[
 a_{\bar\theta}=\bar\vartheta_0\bar\vartheta_2,\qquad b_{\bar\theta}=\bar\vartheta_1\bar\vartheta_3,\qquad
 c_{\bar\theta}=\bar\vartheta_1\bar\vartheta_2+\bar\vartheta_0\bar\vartheta_3,\qquad
 e=(0,0,1),\qquad u=(0,1,0).
\]
Then $G_0=a_{\bar\theta}+b_{\bar\theta}$ and
$\bar{\Sc}\Zb=(b_{\bar\theta},-c_{\bar\theta}/2,a_{\bar\theta})$.
In $H_+$ the last term of \eqref{eq:tensor} is proportional to
$n$ on the dotted side. The two remaining terms before contraction are
\[
 32 k_y^2 G_0+
 32 k_y\sum_{i=1}^2(-4y_1 \bar\vartheta_{2i-1})\,\bar D_i(\bar y) G_0 ,
 \qquad k_y=2y_1\bar y_1 .
\]
On the constant field, $\bar D_i(\bar y)=-\bar y_0\partial_{\bar\vartheta_{2i-2}}
-\bar y_1\partial_{\bar\vartheta_{2i-1}}$. The sum equals
$4y_1\bar y_0 c_{\bar\theta}+8y_1\bar y_1 b_{\bar\theta}$. The coefficient of
$\bar y_0\bar y_1$ is twice the $01$ component. Thus
\begin{equation}
 \bar P(n\cdot H_+)=
 128\big[(a_{\bar\theta}+5b_{\bar\theta})(e-n/2)+c_{\bar\theta} u\big].
 \label{eq:mixedA}
\end{equation}
The spinor metric of Sec.~\ref{sec:setup} gives
$(e-n/2)\cdot\bar{\Sc}\Zb=(b_{\bar\theta}-a_{\bar\theta})/2$ and
$u\cdot\bar{\Sc}\Zb=c_{\bar\theta}$. Since $a_{\bar\theta} b_{\bar\theta}=-\Zb$ and
$c_{\bar\theta}^2=2\Zb$, the coefficient of $\Omega$ in the ordered product is
\begin{equation}
 \frac{8\cdot128}{16^3}[\Zb]\!
 \left\{\tfrac12(a_{\bar\theta}+5b_{\bar\theta})(b_{\bar\theta}-a_{\bar\theta})+c_{\bar\theta}^2\right\}
 =\frac{8\cdot128}{16^3}(2+2)=1 .
 \label{eq:mixedone}
\end{equation}
Interchanging the two factors gives the conjugate coefficient,
also one. Including the factor $1/2$ in \eqref{eq:twocopy}
gives \eqref{eq:mixed2}. The corresponding variations of
$\mathcal O_{X_1}$ and $\mathcal O_{X_3}$ vanish by \eqref{eq:mixed13}.

\section{Scalar variations on an electromagnetic background}
\label{app:quartic}
\subsection{The nonpolynomial tensor on a plane wave}
We evaluate \eqref{eq:newZ} on the scalar wave \eqref{eq:wave}.
Use the notation of Appendix~\ref{app:triplet} and set the
triplet to zero. Write $H=H_0+v_+H_++v_-H_-+\cdots$.
Let $n=(1,0,1)$, $e=(0,0,1)$ in the symmetric spinor basis.
Then $H_0=8n\otimes n$, $Q_0=16$, and
$P e=e-n/2=:e_\perp$ with $e_\perp^2=-1/2$. The same
relations hold for the dotted indices.

The first variations of $W^3$ and $\Wb^3$ are $-6v_+\Theta$ and
$-6v_-\Zb$. After differentiating in $K_{33}$ at least two
Grassmann coordinates of each chirality remain. Only the last term
of \eqref{eq:tensor} leaves exactly two of each. Contracting with $n$
gives $C_\theta$ from $\Sc\Theta$ and $C_{\bar\theta}$ from $\bar{\Sc}\Zb$.
Consequently
\begin{equation}
 \left[\frac{H\cdot K_{33}}{Q_H^3}\right]_{v_+v_-,\,(2,2)}
 =\frac{8\cdot2\cdot36}{16^3} C_\theta C_{\bar\theta}
 =\frac9{64}C_\theta C_{\bar\theta} .
 \label{eq:minC}
\end{equation}
The factor $\mathcal I$ begins with two linear variations of
$H$, each containing at least two Grassmann coordinates.
The full superspace integral selects eight Grassmann
coordinates in all. Only \eqref{eq:minC} and the terms of degree
two in each of $H_+$ and $H_-$ contribute, with all denominators
evaluated on the background.

For the two contractions needed in \eqref{eq:transverse} define
\[
 L_+=[\Zb]\,C_{\bar\theta} P H_+\bar P,\qquad
 L_-=[\Theta]\,C_\theta P H_-\bar P .
\]
For $L_+$ we need only the terms independent of $\vartheta_r$, and for
$L_-$ only those independent of $\bar\vartheta_r$. In the last term of $K_{11}$
the unvaried spinor pair is parallel to $n$, so $P$ or $\bar P$
annihilates it. Before applying the projectors, the remaining two
terms for $H_+$ are
\[
 32 k_y^2 C_{\bar\theta}+
 32 k_y\sum_{i=1}^2(-4y_1\bar\vartheta_{2i-1})\,\bar D_i(\bar y) C_{\bar\theta} .
\]
For $i=1,2$ we use the constant-field derivatives of
Appendix~\ref{app:mix}. After multiplication by
$C_{\bar\theta}$ the first term gives $-64k_y^2$. The sum in the second
term gives $-8y_1\bar y_1=-4k_y$, since
$[\,\Zb\,] C_{\bar\theta} \bar\vartheta_1\bar\vartheta_3=-1$. The total is $-192k_y^2$.
Exchanging the two chiralities gives $+192k_y^2$ for the
other contraction, using $\Ff=-C_\theta$ and reversing the
Grassmann factors in the mixed term. Since $k_y^2=4y_1^2\bar y_1^2$,
the projected tensors are
\begin{equation}
 L_+=-768\,e_\perp\otimes e_\perp,\qquad
 L_-=+768\,e_\perp\otimes e_\perp .
\end{equation}
The two cross terms are equal. Combining
\eqref{eq:transverse} and \eqref{eq:minC} gives
\[
 [\eps^4]\,\Zs/\Vol
 =\frac9{64}\frac4{16^2} L_+\cdot L_-
 =-\frac9{64}\frac{4\cdot768^2}{16^2}\left(-\tfrac12\right)^2
 =-324 .
\]

\subsection{Quadratic variation of the polynomial interaction}
\label{app:polcheck}

We derive the relative coefficient in \eqref{eq:pol} before
imposing the reduced Bianchi identity. Write $M_H=H/Q_H^3$, $A=W^3$,
$V=W^2p_y^2 W$ and $B=W^2\Sc(y)W$, with the
polarizations of \eqref{eq:tensor}. Put
$U_m=j^{3-m}K_{mm}[W^m,\Wb^m]$. We compare $U_2-U_1=X_2+X_1/8$
with $U_3=X_3$.

\paragraph{The term with $M_H$ held fixed.}
For a constant tensor multiplying $U_m$ one can integrate all
derivatives by parts. Set
$c_m=m/3$, $a_m=m(3-m)/2$, $b_m=m(m-1)/6$.
The product rule gives $W^{3-m}p_y W^m=c_mp_y A$
and
\[
 V_m=W^{3-m}p_y^2(W^m)=a_m V+b_mp_y^2 A,\qquad
 B_m=W^{3-m}\Sc(y)(W^m)=a_m B+b_m \Sc(y)A .
\]
The same two coefficients apply to $p_y D^i(y)$.
Since $\bar D_i(\bar y) W=0$ and $\{D^i(y),\bar D_j(\bar y)\}=-2i\delta^i_j p_y$,
moving $\bar D_i(\bar y)$ from $\bar A$ in the mixed term gives
\[
 \IF[U_m]=\IF\!\left[
 (4m+16c_m)(m+1)(V_m\bar A+A\bar V_m)
 +8(m+1)^2c_m^2(p_y^2 A)\bar A+2B_m\bar B_m\right].
\]
Here and below the constant tensor contraction is understood.
The same anticommutator gives
$\IF[B\bar{\Sc}(\bar y)\bar A]=4\IF[V\bar A]$ and
$\IF[(\Sc(y)A)(\bar{\Sc}(\bar y)\bar A)]=4\IF[(p_y^2 A)\bar A]$.
In $U_2-U_1$ the $B\bar B$ terms cancel, giving
\[
 \IF[U_2-U_1]=\IF\!\left[
 40(V\bar A+A\bar V)+\tfrac{200}{3}(p_y^2 A)\bar A\right],
 \qquad
 \IF[U_3]=360\IF[(p_y^2 A)\bar A].
\]
On the constant fields of \eqref{eq:constant}, $A=V=0$ and
$\delta V=p_y^2\delta A/3$. With $M_H$ fixed, the quadratic
term from $U_2-U_1$ is therefore $(80+200)/(3\cdot360)=7/27$
times that from $U_3$. The latter gives
$-(405/8)D\Sigma\bph\ph$ by \eqref{eq:table} and
\eqref{eq:responses}, where $D=(1-z^2)(1-w^2)$.

\paragraph{The variation of $M_H$.}
On the constant background, $U_3$ starts at second order in
fluctuations. The combination $U_2-U_1$ vanishes there and
its linear term is
$\tfrac23(B_{\rm bg}\bar S\delta\bar A+S\delta A\,\bar B_{\rm bg})$,
since $A_{\rm bg}=\bar A_{\rm bg}=0$ and all spacetime derivatives
of the background vanish. Only the lowest scalar enters
$\delta A=3W_{\rm bg}^2\delta W$. Set $a=b=1$ as in
Appendix~\ref{app:triplet}. For a unit antichiral scalar variation the
term is $8D\Theta\, n\otimes\bar{\Sc}\Zb$. In the other factor,
\[
 \delta M_H=16^{-3}\big(\delta H-3N_0(N_0\cdot\delta H)\big),
 \qquad N_0=\tfrac12 n\otimes n .
\]
The triplet part of the unvaried field in $\delta H$ drops out
by $SU(2)_R$ invariance. The two momentum indices can only give
$\Sigma$ here. Indeed the contraction contains an odd number
of identical electromagnetic spinors of each chirality, which
cannot produce a Lorentz scalar multiplying $P$ of \eqref{eq:formsPS}.
They leave one symmetric pair of each chirality to contract with
the momenta. It therefore suffices to use \eqref{eq:wave}.

For the chiral variation $H_+$ of Appendix~\ref{app:mix},
the part of $(n\cdot H_+)\cdot\bar{\Sc}\Zb$ perpendicular to
$n$ gives $512\Zb$ by \eqref{eq:mixedone}. The parallel part gives
$64(a_{\bar\theta}+7b_{\bar\theta})(a_{\bar\theta}+b_{\bar\theta})=-512\Zb$. Its weight in $\delta M_H$
is $1-3=-2$. The two conjugate products thus contribute
\[
 2\,\frac{8D}{16^3}\big[512+(-2)(-512)\big]=6D
\]
on the wave, or $3D\Sigma$ at general momentum. Adding the two
contributions gives the coefficient of $\bph\Sigma\ph$,
\[
  \frac7{27}\left(-\frac{405}8D\right)+3D
       =-\frac{81}8D=\frac15\left(-\frac{405}8D\right).
\]
Subtracting $U_3/5$ therefore cancels the scalar kinetic term
for every constant triplet in the expansion.

The only other possible partner of a lowest scalar is the
highest component of the same chirality. Dimensional analysis
allows no spacetime derivatives in that term. For a variation
proportional to $\Theta$, the contraction is proportional to
\[
 \Sc\Theta\cdot\Sc\Theta-\tfrac32(n\cdot\Sc\Theta)^2
   =-3\Theta-\tfrac32(-2\Theta)=0 .
\]
The barred result is identical. All remaining components drop
out of $\delta A$ and $\delta\bar A$. Thus the entire quadratic
variation cancels, including terms with independent highest
components.

\subsection{Quartic coefficients for one scalar wave}
\label{app:wavecoeff}

Here we give the calculation of \eqref{eq:roots} and the result
for \eqref{eq:pol} on the same wave. Write
\[
 a=\vartheta_0\vartheta_2,\quad b=\vartheta_1\vartheta_3,\quad c=\bar\vartheta_0\bar\vartheta_2,\quad d=\bar\vartheta_1\bar\vartheta_3,\quad
 L=2(\vartheta_1\bar\vartheta_1+\vartheta_3\bar\vartheta_3).
\]
Thus $\Omega=abcd$, $L^2=-8bd$, $Lb=Ld=0$ and each of
$a,b,c,d$ squares to zero. Set $F=-a-b$, $G=c+d$,
$u=v_+e^{-L}$, $v=v_-e^{-L}$ as in Appendix~\ref{app:triplet}.
Substitution of $W=F+u$, $\Wb=G+v$ in \eqref{eq:tensor} gives
\begin{align*}
 H&=8n\otimes n+128u\, e\otimes R_{\bar\theta}-128v\,R_\theta\otimes e
                      +uv(768-1024L+256L^2)e\otimes e,\\
 R_{\bar\theta}&=(d,\bar\vartheta_1\bar\vartheta_2+\bar\vartheta_0\bar\vartheta_3,c+6d),\qquad
 R_\theta=(b,\vartheta_1\vartheta_2+\vartheta_0\vartheta_3,a+6b),\\
 \mathcal D&=Q_H^2/256=1+u Z+v X+uv Y,\\
 Z&=8(c+7d),\qquad X=-8(a+7b),\qquad Y=48-64L+32L^2.
\end{align*}
All powers of $u,v$ below include their chiral translations.
After extracting $u^2v^2$, multiply by $e^{-4L}=1-4L+8L^2$
to obtain the coefficient of $\eps^4$.

We denote the coefficient of $u^iv^j$ by $[u^iv^j]$ and use the
following factors $B$ and $M$.
\[
 \begin{array}{c|cc}
     & B & M \\ \hline
 T_1 & W^2\Wb^2 & \mathcal D^{-1/2}/8\\
 \mathcal O_{X_2} & U_2 & H\mathcal D^{-3/2}/16^3\\
 D_{33} & U_3 & H\mathcal D^{-3/2}/16^3
 \end{array}
\]
The entry in column $(i,j)$ is
$[\Omega]\, e^{-4L}([u^iv^j]B)\cdot([u^{2-i}v^{2-j}]M)$.
Scalar factors are multiplied directly. The exchanged columns
have the same values and are counted twice for $i\ne j$.
\[
 \begin{array}{c|rrrrrr|r}
 & (0,0)&(0,1)&(0,2)&(1,1)&(1,2)&(2,2)&\text{sum}\\ \hline
 T_1&432&1152&84&192&-64&0&2968\\
 \mathcal O_{X_2}&-162&-774&-63&358&3078&-1620&3058\\
 D_{33}&0&0&0&702&11961&-6480&18144
 \end{array}
\]
In particular $3058+2968/8-18144/5=-999/5$.

Here are details for obtaining the entries. Expand
$\mathcal D^{-p}$ with the binomial theorem through fourth order
in $\mathcal D-1$. For example, the coefficient of $uv$ is
$p(p+1)ZX-pY$. In the first row the $(1,1)$ entry is therefore
\[
 [\Omega]e^{-4L}\,\tfrac12FG\big(\tfrac34 ZX-\tfrac12Y\big)
 =1536-1344=192 .
\]
For the last two rows expand the chiral input $W^m$ as a sum of
$f_r u^r$ with $f_r=\binom mr F^{m-r}$. Use $g_s v^s$ with
$g_s=\binom ms G^{m-s}$ for the barred input. After removing the
powers $u^r,v^s$, the spacetime derivatives act as $ir k_y$ and
$-is k_y$. The contracted spinor derivatives act on $f_r,g_s$ as
\begin{align*}
 D^i(y)&=y_0\partial_{\vartheta_{2i-2}}
      +y_1(\partial_{\vartheta_{2i-1}}-4r \bar\vartheta_{2i-1}),\\
 \bar D_i(\bar y)&=-\bar y_0\partial_{\bar\vartheta_{2i-2}}
             -\bar y_1(\partial_{\bar\vartheta_{2i-1}}+4s \vartheta_{2i-1}).
\end{align*}
Here $i=1,2$ and $\partial_{\vartheta_r}$ denotes a left derivative.
Multiply the result by $(F+u)^{3-m}(G+v)^{3-m}$ only after
taking the derivatives. For example, with $f=f_r$, $g=g_s$,
the $n\otimes n$ contraction of $K_{mm}$ divided by $u^rv^s$ is
\begin{align*}
 &-\big[16m(m+1)(r^2+s^2)+32(m+1)^2rs\big]fg\\
 &-8(m+1)(r+s)
 \left[-\tfrac L2 f_b g_d+8s b f_b g+8r d f g_d-8rsLfg\right]\\
 &+2\left[-f_a-(1+2rL)f_b+16r^2 d f\right]
    \left[-g_c-(1+2sL)g_d+16s^2 b g\right].
\end{align*}
Here $f_b$ denotes the coefficient of $b$ after reducing $b^2=0$,
and similarly for the other subscripts. For the $(2,2)$ entry of
the last row $r=s=2$, $f=3F$, $g=3G$. The coefficient of $ac$
in this contraction is $9(3584-4096L+1024L^2)$. Multiplying
by $8e^{-4L}/16^3$ and taking the coefficient of $bd$ gives
$-6480$. As a check on the mixed projections, the four terms
of $H$ in the order displayed above contribute
$90+216+216-164=358$ to the $(1,1)$ entry of the second row.

\subsection{Two waves of opposite momenta}
\label{app:opposite}

Take $w_\pm=\exp(\pm i\zeta\mp L)$ in the notation of
Appendix~\ref{app:wavecoeff}, so $w_+w_-=1$. Set
\[
 W=F+\delta W,\qquad \delta W=p_+ w_++p_-w_-,\qquad \Wb=G+\mu ,
\]
with $\mu$ constant. All three modes solve the free equations.
We extract $p_+p_-\mu^2$ before adding the conjugate fields,
whose amplitudes have different phases. This coefficient vanishes
for $\Zs$ since $K_{33}$ needs both chiralities and the remaining
constant variation gives $\delta H=0$ in \eqref{eq:transverse}.

Put $\widehat G=G+\mu$, $s=\widehat G+6d$ and
$M=128 e\otimes(R_{\bar\theta}+\mu e)$. Then
$H=H_0+(\delta W)M$, $N_0\cdot M=64s$, $M^2=0$ and
$Q_H^2/256=1+8s\,\delta W$. The exponentials cancel between
opposite waves. To supply $\Theta$ requires two undifferentiated
powers of $F$, or three powers with two spinor derivatives.
Thus only the constant and linear coefficients of $[\Theta]U_m$
in $\delta W$ contribute. For $m=2,3$ these are
\[
 B_0=\begin{cases}
 -4n\otimes \widehat G\bar{\Sc}(\widehat G^2),&m=2,\\
 0,&m=3,
 \end{cases}
 \qquad
 B_1=-2m \widehat G^{3-m}\,K_{mm}[w_+,\widehat G^m]/w_+ .
\]
In particular $M\cdot B_1=0$. Expanding $H/Q_H^3$ through
$(\delta W)^2$ gives the coefficient per unit volume as
\[
 \frac{2}{16^3}[\mu^2\Zb]\left(
 -192s\,N_0\cdot B_1+1920s^2 N_0\cdot B_0-12s\,M\cdot B_0\right).
\]
For instance, \eqref{eq:tensor} gives
\[
 N_0\cdot B_1=
 \begin{cases}
 192\widehat G^3+768d \widehat G^2+128d \widehat G(G+2\mu), & m=2,\\
 576\widehat G^3+2304d \widehat G^2+576\mu d \widehat G, & m=3 .
 \end{cases}
\]
For $m=2$, $N_0\cdot B_0=8\widehat G(\widehat G+\mu)$ and
$M\cdot B_0=1024\mu \widehat G(s+d)$. With $cd=-\Zb$ the three
contributions are $816-585+192=423$ for $\mathcal O_{X_2}$
and $2376$ for $D_{33}$. Similarly $T_1$ gives
$-12[\mu^2\Zb]\widehat G^2s^2=576$. Thus
\[
 [p_+p_-\mu^2]\,\Zs_{\rm pol}/\Vol=423+576/8-2376/5=99/5 .
\]

\paragraph{One variation in the first copy and three in the second.}
After \eqref{eq:mixedop} only $c_1 X_1+c_3 X_3$ remains.
Use the fields above in copy $B$ of \eqref{eq:twocopy} and set
$s_0=c+7d$. First take $(W_A,\Wb_A)=(F,G+\mu_A)$.
Then $N_A=N_0$ and $X_{3A}=0$, so $\mathcal O_{X_3}$ is independent
of $\mu_A$. Since $N_0\cdot N_B=(1+4s\,\delta W)/\sqrt{1+8s\,\delta W}$,
its $p_+p_-\mu$ coefficient is $32s_0$. Thus
\[
 [\mu_A p_+p_-\mu]\,\mathcal O_{X_1}/\Vol
 =[\Omega]\,\frac{2F^2G}{16}\,32s_0=64 .
\]
The stronger condition would force $c_1=0$.
Next take $(W_A,\Wb_A)=(F+p_A w_+,G)$. Again $X_{3A}=0$, while
$[p_A]N_A=w_+(M|_{\mu=0}-64s_0N_0)/16$.
For $m=3$, $B_0=0$ and $M|_{\mu=0}\cdot B_1=0$ since $e^2=0$.
Using $[\mu^2]N_0\cdot B_1=576(3c+8d)$ above gives
\[
 [p_A p_-\mu^2]\,\mathcal O_{X_3}/\Vol
 =-\frac{64\cdot576}{2\cdot16^3}[\Zb]\,s_0(3c+8d)=\frac{261}{2}.
\]
Both products of amplitudes have order $\eps_A\eps_B^3$, so the stronger condition also forces $c_3=0$.

\section{The improved current on bosonic fields and its chiral projection}
\label{app:flatimp}

\subsection{A superspace density with eight spinor factors}
To obtain \eqref{eq:topform}, order the eight components as in
$\Omega$ and set, for $a,b=1,\ldots,8$,
\begin{equation}
 \Xi=(D^i_\alpha U,\Db_{\dot\alpha i}\Ub),\qquad
 \nabla=(D^i_\alpha,-\Db_{\dot\alpha i}),\qquad
 M_a{}^b=\nabla_a\Xi^b,\qquad
 \Lambda_\Xi=\frac{\Xi^1\cdots\Xi^8}{\det M}.
 \label{eq:odd}
\end{equation}
On bosonic fields the linear terms in the odd coordinates
give $(\det M|)\Omega$ in the numerator, and all higher terms
drop out. Hence $\Lambda_\Xi|_{\rm bos}=\Omega$ wherever
$\det M|\ne0$. At zero coupling this determinant is nonzero
on a non-null electromagnetic field because the two chiral
spinor matrices are invertible. Its inverse is algebraic.

For any full superspace density $\ell$ we may choose another
density $\widehat\ell=\Lambda_\Xi c$ with the same integral.
To see this put $E_b=(M^{-1})_b{}^a\nabla_a$, so
$E_b\Xi^c=\delta_b{}^c$. Insert $1=E_1\Xi^1$ in the
integrand. The first integration by parts gives
\[
 \IF[\ell]=\IF\!\left[\Xi^1\nabla_a
                  \big((M^{-1})_1{}^a\ell\big)\right].
\]
Now insert $1=E_2\Xi^2$. The term in which $E_2$ acts on
$\Xi^1$ vanishes. Repeating the operation extracts all eight
factors. The derivatives of $M^{-1}$ are included at each
step. Average over the orders of extraction and take the real
part for real $\ell$. Reordering the eight odd factors produces
the antisymmetric contraction of the eight inverse matrix
indices. This preserves Lorentz and $SU(2)_R$ invariance and
the phase rotation of $U$. No additional superfield is required.

At each order in \eqref{eq:Xn}--\eqref{eq:Bn}, replace
$\ell_n$ by $\widehat\ell_n$ and use the resulting current to
calculate the densities at higher orders. Then
\begin{equation}
 B_n=\frac{\widehat\ell_n}{\AAc[j_U]},\qquad
 \IF[\AAc[j_U]B_n]=\IF[\ell_n],\qquad
 B_n|_{\rm bos}=\Omega\,\frac{c_n|}{\AAc[j_U]|}.
 \label{eq:choosed}
\end{equation}
For example, replacing $-\KK[j]Y_f$ by $\widehat\ell_1$
preserves \eqref{eq:shape}. Equation~\eqref{eq:responseorder}
holds for any density, while \eqref{eq:topform} uses this choice.

\subsection{Projection when the vector superfield vanishes}

Distinguish the derivatives associated with the two
supersymmetries by writing
\[
 D_\alpha=D_\alpha^1,\quad \widetilde D_\alpha=D_\alpha^2,\qquad
 \Db_{\dot\alpha}=\Db_{\dot\alpha 1},\quad
 \widetilde{\Db}_{\dot\alpha}=\Db_{\dot\alpha 2}.
\]
As in Part~I, the projection $\rho_\eta$ leaves the first
superspace coordinates arbitrary,
\[
 \rho_\eta X = X(x,\theta,\bar\theta,\eta,\bar\eta)
               \big|_{\eta=\bar\eta=0}.
\]
When the vector superfield
vanishes, reflection symmetry
\cite[Sec.~6.4]{partI} and \eqref{eq:station} imply
$U=U_0+\eta^2 U_2$ in chiral coordinates. Each of the four
factors $\widetilde D_\alpha U,\widetilde{\Db}_{\dot\alpha}\Ub$ then contains at least one $\eta$ or
$\bar\eta$. Thus $B_n=\omega_2 B_n^{\rm red}$, where
$B_n^{\rm red}$ depends only on the first superspace coordinates,
$\omega_2$ is the top monomial in $\eta,\bar\eta$ and
$\Omega=\omega_1\omega_2$.
The fermions and the auxiliary field of the chiral multiplet
remain arbitrary.

We normalize the scalar current by $J=W\Wb$ in Maxwell
theory. Our vector projection is $-2$ times the combination
of commutators in Ref.~\cite[Eq.~(1.10)]{KTcurr}, acting on the
same scalar superfield. For $\delta J=\LL B_n$ we obtain
\begin{align}
 \delta L&=\rho_\eta \delta J=\frac{\mathbb T B_n^{\rm red}}{(\mathbb T\omega_1)|},
 &\mathbb T&=\Box-P_{\rm c}\bar P_{\rm c}-\bar P_{\rm c}P_{\rm c},
             \nonumber\\
 \delta\mathcal J_{\alpha\dot\alpha}
 &=\rho_\eta\big(\tfrac13[D_\alpha,\Db_{\dot\alpha}]
            -[\widetilde D_\alpha,\widetilde{\Db}_{\dot\alpha}]\big) \delta J=0 ,
 \label{eq:chproj}
\end{align}
where $L=\rho_\eta J$ is the real phase current, the commutators
are ordinary and $P_{\rm c}=-\tfrac12\Db^2$
in the half-contraction convention. Of these two currents only the phase
current can change.

For a proof, the scalar and vector projections are local
$\mathcal N=1$ operators of dimensions two and three on $B_n^{\rm red}$.
The first is linear, and the second has vanishing spinor
divergences by $D^{ij}\delta J=\Db^{ij}\delta J=0$. At non-null momentum
use $\Box=P_{\rm c}\bar P_{\rm c}+\bar P_{\rm c}P_{\rm c}+
\mathbb T$ to split $B_n^{\rm red}$ into chiral, antichiral and linear
parts. On either of the first two, commuting the spinor
derivatives gives only $\Box B_n^{\rm red}$ and $\Box\partial_{\alpha\dot\alpha}B_n^{\rm red}$,
excluded by linearity and conservation. On the linear part
the scalar is proportional to $\Box B_n^{\rm red}$ and the normalization
follows by setting $B_n^{\rm red}=\omega_1$. For the vector the only
possibilities are $\Box\partial_{\alpha\dot\alpha}B_n^{\rm red}$ and
$\Box[D_\alpha,\Db_{\dot\alpha}]B_n^{\rm red}$. The latter has zero
spacetime divergence by linearity. Ordinary conservation removes
the first term and the spinor divergence removes the second,
since $D^\alpha[D_\alpha,\Db_{\dot\alpha}]B_n^{\rm red}$ is a nonzero
multiple of $\partial_{\alpha\dot\alpha}D^\alpha B_n^{\rm red}$ for general
linear $B_n^{\rm red}$. The identities extend to null momentum by locality.
Appendix~\ref{app:chiralflow} compares the integrated
deformation with the flow obtained from these two currents.

\subsection{Extending the flow to zero electromagnetic field}
\label{app:joining}

The electromagnetic density in \eqref{eq:R} becomes singular
when the photon field vanishes. We construct a second density
regular near the scalar background of Sec.~\ref{sec:scalarflow}
and interpolate between the two where both are defined and agree
at $J=W\Wb$. We keep the normalization \eqref{eq:currentcondition}.
For $J|>0$ put $Y=\log(J/\mu^2)$. The constant mass $\mu$
drops out of derivatives of $Y$. At $j=X\bar X$ with $X$ chiral,
\begin{equation}
 D^i_\alpha\log X=D^i_\alpha Y,\qquad
 \partial_{\alpha\dot\alpha}\log X
    =\tfrac i4\Db_{\dot\alpha i}D^i_\alpha Y .
 \label{eq:logrec}
\end{equation}
The second equation sums over $i$. Factor $X^m$ out of
each differentiated $X^m$ in \eqref{eq:tensor}, apply
\eqref{eq:logrec} and its conjugate in the displayed order and
replace $(X\bar X)^m$ by $J^m$. Take real parts and denote the
resulting tensors and density in \eqref{eq:seed} by $H_Y,Q_Y,r_Y$.
For $J=X\bar X$ this gives the original density before
integration.

To vary $\AAc[j]|$ while preserving the density at $j=X\bar X$,
we use $\LL F(J)$ and require $F(X\bar X)$ to be a sum of chiral
and antichiral terms. Its mixed derivative must vanish, giving
$F'+jF''=0$. Hence $F$ is logarithmic up to a multiplicative
and an additive constant. Since $\LL Y=0$ at $J=j$, we may take
\begin{equation}
 r_{\rm s}=r_Y+\lambda_{\rm ext}\,\Lambda_Y\LL Y .
 \label{eq:logs}
\end{equation}
Construct $\Lambda_Y$ by \eqref{eq:odd} using $D^iY,\Db_iY$
or the differentiated factors below. At $j$ its variation
multiplies $\LL Y=0$. Integration by parts gives
\begin{equation}
 \delta_{\lambda_{\rm ext}}\AAc[j]
 =\lambda_{\rm ext}\LL\big[j^{-1}\LL\Lambda_Y\big],\qquad
 \left.\delta_{\lambda_{\rm ext}}\AAc[j]\right|_{\rm bos,\,\theta=0}
 =\lambda_{\rm ext}\,\LL(1/j)| .
 \label{eq:deltaAlog}
\end{equation}
Here $\Lambda_Y|_{\rm bos}=\Omega$ and $\LL\Omega=1$.

\paragraph{From a magnetic field to a scalar background.}
First raise the constant scalar from zero to $\ph_0>0$ at fixed
magnetic amplitude $a_0>0$ in \eqref{eq:forms}. Then take
\begin{equation}
 W=\ph(x_+)+a\Ff,\quad
 \ph(x)=\ph_0+\frac{h_{\rm s}}{2}P_{\mu\nu}x^\mu x^\nu,\quad
 P_{\mu\nu}=n_\mu n_\nu+\tfrac14\eta_{\mu\nu},\quad n=\dd x^0 ,
 \label{eq:path}
\end{equation}
where $a=a_0(1-u)$, $h_{\rm s}=-h_0u$, $0\le u\le1$ and $h_0>0$.
The highest chiral component vanishes since $\Box\ph=0$.
At the origin $P=\diag(1,1/2,1)$ in the spinor basis and
\begin{equation}
 H|=8a^2 e\otimes e-64\ph_0 h_{\rm s}P,\qquad e=(1,0,1).
\end{equation}
Since $e^2=2$, $(e\otimes e)\cdot P=2$ and $P\cdot P=3$,
$Q_H|$ remains nonzero. The fluctuations need not satisfy
the free field equation.

At $a=0$ the linear term in $D^iU$ vanishes. Use instead
\begin{equation}
 \Xi'{}^i_{\dot\alpha}
 =\frac{H^{\mu\nu}}{Q_H^{5/4}}\,
   (\sigma_\mu)_{\beta\dot\alpha}\partial_\nu D^{\beta i}U
 \label{eq:odd2}
\end{equation}
and their conjugates, replacing $U,H,Q_H$ by $Y,H_Y,Q_Y$ for
$\Lambda_Y$. At the origin the Hessians of $\ph$ and $\log\ph$
are $h_{\rm s}P$ and $h_{\rm s}P/\ph_0$. Their products with $H$ have no antisymmetric
part. Thus the linear spinor matrices are proportional to the
identity with coefficients proportional to $h_{\rm s}H^{\mu\nu}P_{\mu\nu}$
and $h_{\rm s}H^{\mu\nu}P_{\mu\nu}/\ph_0$, nonzero for $h_{\rm s}<0$. The original
matrix is invertible for $a\ne0$. Both sets of spinor factors give the
$\omega_2$ dependence
required in \eqref{eq:chproj}.

Combine the two expressions for $\Lambda_Y$ with weights $w,1-w$,
where $w$ is a smooth function of
$|\det M|^2/(|\det M|^2+|\det M'|^2)$ equal to zero near zero
and one near one. In \eqref{eq:choosed} integrate by parts
on $w\ell_n$ and $(1-w)\ell_n$ separately, differentiating
the weights as well. This preserves the integral and
$\Lambda_Y|_{\rm bos}=\Omega$.

\paragraph{Response of the improvement on the scalar background.}
On \eqref{eq:path} the response in \eqref{eq:deltaAlog} is
\begin{equation}
 \boxed{\displaystyle
 \LL(1/j)|=\frac{4a^4+\tfrac{32}{3}a^2\ph_0 h_{\rm s}+16\ph_0^2h_{\rm s}^2}{\ph_0^6}
 =\frac{4(a^2+\tfrac43 \ph_0 h_{\rm s})^2+\tfrac{80}{9}\ph_0^2h_{\rm s}^2}{\ph_0^6}>0 .}
 \label{eq:reciprocal}
\end{equation}
At $a=0$ this is $16h_{\rm s}^2/\ph_0^4$. To derive it write
$1/W=s+b\Ff+c\Theta$. At the origin $(s,b,c)=(1/\ph_0,-a/\ph_0^2,-2a^2/\ph_0^3)$.
First derivatives vanish and the Hessians of $s,b$ are $s_2P,b_2P$
with $s_2=-h_{\rm s}/\ph_0^2$, $b_2=2ah_{\rm s}/\ph_0^3$. The inner $\Sc$ in
$\Sc^{\alpha\beta}\prB\Sc_{\alpha\beta}(1/j)|$ acts on $1/W$.
The terms with four barred and two unbarred coordinates
before the last two projections give
\[
 -3c\bar c,\qquad
 8(b\bar b_2+b_2\bar b),\qquad -48s_2\bar s_2 .
\]
Spinor symmetrization removes the traces of the Hessians, so
only the time derivatives in $P$ contribute.
In the variables of \eqref{eq:forms} put $Z=\sum_{r=0}^3 \vartheta_r \bar\vartheta_r$.
The antichiral translation to second order gives
$(-2iZ)^2/2=4\sum_{r<s}\vartheta_r\vartheta_s\bar\vartheta_r \bar\vartheta_s$. For the term in
$b\bar b_2$ its product with $\Fb$ has top barred coefficient
$4\Ff$. Contracting with $\Sc\Ff=e$ gives $8$.
For the scalar term the inner derivatives give $-4$ times
$(\bar\vartheta_0\bar\vartheta_2,(\bar\vartheta_0\bar\vartheta_3+\bar\vartheta_1\bar\vartheta_2)/2,\bar\vartheta_1\bar\vartheta_3)s_2$.
The same translation and barred projection give
$(16\vartheta_1\vartheta_3,-8(\vartheta_1\vartheta_2+\vartheta_0\vartheta_3),16\vartheta_0\vartheta_2)s_2\bar s_2$.
The three contracted entries each give $-16$.
Multiplication by $-1/3$ proves \eqref{eq:reciprocal}.

\paragraph{Reconstruction at nonzero scalar and magnetic field.}
In \eqref{eq:ordered} write
$d_\ell=\ell^{\alpha\dot\alpha}\partial_{\alpha\dot\alpha}$
for the translation derivative. The subscripts $(r,s)$ below
count powers of $\zeta,\bar\zeta$ as in Appendix~\ref{app:rec}. Linearizing at
$(a,b,\lambda)=(\ph_0+F,\bph_0+\bar F,0)$ gives
\[
 N=(e^{d_\ell}A)(\bph_0+\bar F)+(\ph_0+F)B+
    (\ph_0+F)(\bph_0+\bar F)
       \sum_{m=1}^4\frac{d_\ell^{m-1}(\ell\cdot k)}{m!}.
\]
In particular $N_{(1,1)}=\bph_0(d_\ell A_0+\ph_0\,\ell\cdot k)$.
Use the following projected equations at each step,
\begin{align*}
 C_{(2,2)}&=N_{(2,2)}-\tfrac12d_\ell N_{(1,1)}=A_2\bar F+F B_2,\\
 B_2&=\ell_F(C_{(2,2)}),&
 A_2&=\ell_{\bar F}(C_{(2,2)}-F B_2),\\
 B_0&=\ell_F(N_{(2,0)}),&
 A_0&=\ell_{\bar F}(N_{(0,2)}-\ph_0 B_2),\\
 A_1&=\ell_{\bar F}(N_{(1,2)}),&
 B_1&=\ell_F(N_{(2,1)}-\bph_0\,d_\ell A_1),\\
 F\bar F\,\ell\cdot k&=N_{(3,3)}-\tfrac16d_\ell^2 N_{(1,1)}-(d_\ell A_2)\bar F .
\end{align*}
The internal trace of the last equation determines $k$.
These projections suffice through degree two of $a,b$, as
required by \eqref{eq:tensor}. For $J=W\Wb$ they recover the required factors
without using
$\mathcal M_{(0,0)}$. They also preserve \eqref{eq:response}. For a general
current the subtractions involving $N_{(1,1)}$ can change the
operator.

\paragraph{The extended current operator.}
Use these projections throughout the electromagnetic density
$r_{\rm em}$ of \eqref{eq:R} and put
\begin{equation}
 z=\frac{J^8}{J^8+(T[J]\cdot T[J])^2},\qquad
 \RR_{\rm ext}[J]=\IF[(1-\omega_{\rm s}(z))r_{\rm em}+\omega_{\rm s}(z)r_{\rm s}] .
 \label{eq:joined}
\end{equation}
Choose a smooth $\omega_{\rm s}$ that vanishes below a small positive
threshold and equals one before $z|$ reaches its minimum
on \eqref{eq:path}. The transition thus occurs while the scalar
is constant. Expand each weight about its lowest component,
omitting a term wherever its weight vanishes identically in a
neighborhood. At $j=W\Wb$ the two densities coincide before
integration, so the term proportional to $\delta\omega_{\rm s}$ vanishes.

By \eqref{eq:response} and continuity we can choose the
threshold close enough to $z|=0$ that $\AAc[j]|$ remains
positive there at $\lambda_{\rm ext}=0$. For a constant scalar $\ph_0'>0$,
the coefficient of $\lambda_{\rm ext}$ in $\AAc[j]|$ is
$\omega_{\rm s}(z)|\,4a_0^4/(\ph_0')^6$. Along \eqref{eq:path} it is given
by \eqref{eq:reciprocal}. Away from the threshold this
coefficient has a positive lower bound, while the other terms
remain bounded. A single sufficiently large positive $\lambda_{\rm ext}$
therefore ensures $\AAc[j]|>0$ up to and including $a=0$
at every order in $t$.

Use the densities of \eqref{eq:Xn} directly, avoiding the
electromagnetic denominator of \eqref{eq:localdensity}.
Equations~\eqref{eq:choosed} and \eqref{eq:responseorder}
now apply to $\RR_{\rm ext}$. With the same phase average,
Sec.~\ref{sec:unique} gives the same integrated action near
these backgrounds. This extension is not unique. At $a=0$ we can set the vector
superfield to zero after the superspace calculation and retain
the fermion and auxiliary field of the chiral multiplet.

\section{The flow from the two currents of the chiral multiplet}
\label{app:chiralflow}

\subsection{Ward identities}
With $S_{0,\chi}=c\int\!\dd^8z\, \Phi\bar\Phi$, \eqref{eq:evenW}
gives $\IC[eZ]=2c\int\!\dd^4x\,\dd^2\theta\, Z$ and
$S_0=\tfrac c2(\int\!\dd^4x\,\dd^2\theta\,\Phi\Psi+\mathrm{c.c.})$. By reflection symmetry the
derivative with respect to the
vector superfield vanishes when that superfield is zero. Comparing the
coefficients of $\delta \Phi,\delta \Psi$
in the two chiral measures gives
\begin{equation}
 F_W=\frac{F_\Psi+eF_\Phi}{2c},\qquad
 \PP(F,G)=\frac{1}{2c}\int\!\dd^4x\,\dd^2\theta\,(F_\Phi G_\Psi+F_\Psi G_\Phi) .
 \label{eq:chipair}
\end{equation}
For the auxiliary field $U=u+e v$, Eq.~\eqref{eq:station} becomes
\begin{align}
 u=\Phi+m,\qquad v=\Psi+n,\qquad
 m&=I_\Psi/c=h_v/c,\qquad n=I_\Phi/c=h_u/c,\nonumber\\
 h[u,v]&=I[\Phi,\Psi]+c\left(\int\!\dd^4x\,\dd^2\theta\, mn+\mathrm{c.c.}\right).
 \label{eq:chiuv}
\end{align}
By self-duality and \eqref{eq:twochi}, $h$ is invariant under
both rotations of $u,v$. The charges of $(m,n)$ are $(-1,-1)$
under the common phase and $(1,-1)$ under opposite phases.
After imposing $\Psi=P_{\rm c}\bar\Phi$ and its conjugate, put $\EE=c^{-1}\delta S_\chi/\delta \Phi$. Including
the variation of $\bar\Psi=\bar P_{\rm c}\Phi$ gives
\begin{equation}
 \EE=\Psi+n+P_{\rm c}\bar m
       =v+P_{\rm c}\bar m=P_{\rm c}\bar u+n .
 \label{eq:chiE}
\end{equation}

Project $\Jb$ as in \eqref{eq:chproj} to obtain $L_{\rm N}$
and $\mathcal J_{{\rm N}\,\alpha\dot\alpha}$. With this constraint they satisfy
\begin{align}
 P_{\rm c}L_{\rm N}&=\Phi\EE,\qquad
 \bar P_{\rm c}L_{\rm N}=\bar\Phi\bar\EE,\nonumber\\
 D^\alpha\mathcal J_{{\rm N}\,\alpha\dot\alpha}
 &=-\tfrac83(\Db_{\dot\alpha}\bar\Phi)\bar\EE
    +\tfrac43\bar\Phi\Db_{\dot\alpha}\bar\EE .
 \label{eq:chiward}
\end{align}
For the scalar projection use $\rho_\eta\EE_V^{11}=-\bar\EE$ in
\eqref{eq:ward}, which follows from \eqref{eq:chiuv} and
\eqref{eq:chiE}. In the vector projection the spacetime
derivatives from commuting the spinor derivatives cancel, giving
\[
 D^\alpha\mathcal J_{{\rm N}\,\alpha\dot\alpha}
   =\rho_\eta\big(\tfrac23\Db_{\dot\alpha}D^\alpha D_\alpha
             -2\widetilde{\Db}_{\dot\alpha}D^\alpha \widetilde D_\alpha\big)\Jb .
\]
The triplet identity
$\widetilde{\Db}_{\dot\alpha}\EE_V^{12}
=\tfrac12\Db_{\dot\alpha}\EE_V^{11}$ and
$\rho_\eta\widetilde{\Db}_{\dot\alpha}\Wb=0$ now give \eqref{eq:chiward}.

\subsection{The current operator and its response}
On the free chiral multiplet the projections read
\begin{equation}
 L_0=\Phi\bar\Phi,\qquad
 \mathcal J_{0\,\alpha\dot\alpha}
 =2(D_\alpha \Phi)(\Db_{\dot\alpha}\bar\Phi)
           -\tfrac23[D_\alpha,\Db_{\dot\alpha}]L_0 .
 \label{eq:chifree}
\end{equation}
To define $\RR_\chi[\mathcal J,L]$, substitute
$\Psi=P_{\rm c}\bar\Phi$ and its conjugate into $f$,
integrate over $\eta,\bar\eta$ and factor out $\Phi$ or $\bar\Phi$
from each differentiated field without reordering derivatives.
For $\Phi|\ne0$, $Q_H|>0$ put $Y_L=\log(L/\mu^2)$ and
$Z=\log(\Phi/\mu)$. From $Y_{L_0}=Z+\bar Z$ we have
\[
 D_\alpha Z=D_\alpha Y_{L_0},\quad
 \partial_{\alpha\dot\alpha} Z
    =\tfrac i2\Db_{\dot\alpha}D_\alpha Y_{L_0},\quad
 \partial_{\alpha\dot\alpha}\bar Z
    =\tfrac i2 D_\alpha\Db_{\dot\alpha}Y_{L_0}.
\]
Replace $L_0$ by $L$ and pair undifferentiated fields into
powers of $L$ by phase invariance. In mixed spinor derivatives
keep the anticommutator and replace the commutator by
\begin{equation}
 [D_\alpha,\Db_{\dot\alpha}]Y_L
 \ \longrightarrow\
 (D_\alpha Y_L)(\Db_{\dot\alpha}Y_L)
            -\frac{3}{2L}\mathcal J_{\alpha\dot\alpha}.
 \label{eq:chisub}
\end{equation}
This is exact at \eqref{eq:chifree}. Take the real part and
add a term with constant real coefficient $\lambda_\chi$,
\begin{equation}
 \lambda_\chi\int\!\dd^8z\, H_L\mathbb T Y_L,\qquad
 H_L=\frac{\partial_\mu Y_L\partial^\mu Y_L}{L},\qquad
 \mathbb T=\Box-P_{\rm c}\bar P_{\rm c}-\bar P_{\rm c}P_{\rm c}.
 \label{eq:chinull}
\end{equation}
The operator $\mathbb T$ is self-adjoint,
$P_{\rm c}\mathbb T=\bar P_{\rm c}\mathbb T=0$ and
$\mathbb T^2=\Box\mathbb T$. Since $\mathbb T Y_{L_0}=0$,
$\RR_\chi[\mathcal J_0,L_0]=f[\Phi,P_{\rm c}\bar\Phi]$. Put
\begin{equation}
 G_\chi[\Phi]=
 \left.\frac{\delta\RR_\chi}{\delta L}\right|_{\mathcal J_0,L_0},
 \qquad \AAc_\chi[\Phi]=\mathbb T G_\chi[\Phi].
 \label{eq:chiresponse}
\end{equation}
The shift $\delta L=\mathbb T b$ preserves \eqref{eq:chiward}
and gives $\delta\RR_\chi=\int\!\dd^8z\,\AAc_\chi b$ at the free currents.

\paragraph{Regularity at zero photon field.}
The term \eqref{eq:chinull} shifts $\AAc_\chi$ by
$\lambda_\chi\mathbb T(L_0^{-1}\mathbb T H_{L_0})$.
On \eqref{eq:path} at $a=0$ put $h_{\mu\nu}=h_{\rm s}P_{\mu\nu}$
and $v_\mu=\partial_\mu\ph$. For chiral $C,E$ with only
scalar components, $\mathbb T(C\bar E)|=
2\partial_\mu(C|)\partial^\mu(\bar E|)$. Here
\[
 H_{L_0}=\frac{\partial_\mu \Phi\,\partial^\mu \Phi}{\Phi^3\bar\Phi}
   +\frac{\partial_\mu\bar\Phi\,\partial^\mu\bar\Phi}{\Phi\bar\Phi^3}
   +\frac{2\partial_\mu \Phi\,\partial^\mu\bar\Phi}{\Phi^2\bar\Phi^2}.
\]
Expanding about the origin gives
\[
 (\mathbb T H_{L_0})|=
 4\ph^{-4}h_{\mu\nu}h^{\mu\nu}
 -24\ph^{-5}v^\mu h_{\mu\nu}v^\nu+O(x^4).
\]
At the origin $v_\mu=0$ and $\Box\ph=0$. Terms in which the outer $\mathbb T$
differentiates
$L_0^{-1}$ therefore vanish in the lowest component.
Using $\mathbb T^2=\Box\mathbb T$ gives
\begin{equation}
 \mathbb T(L_0^{-1}\mathbb T H_{L_0})\big|_{x=\theta=\bar\theta=0}
 =-\frac{48}{\ph_0^7}h_\mu{}^\nu h_\nu{}^\rho h_\rho{}^\mu
 =\frac{18h_{\rm s}^3}{\ph_0^7}.
 \label{eq:commonresponse}
\end{equation}
Here $P_\mu{}^\nu$ has eigenvalues $-3/4,1/4,1/4,1/4$.
Since $\ph_0 h_{\rm s}\ne0$, at most one value of $\lambda_\chi$ gives
$\AAc_\chi|=0$ there. For any other fixed value, both $\AAc_\chi|$ and
\eqref{eq:reciprocal} remain nonzero near this background.

\subsection{Equality of the integrated flows to all orders}
The common phase rotation in \eqref{eq:twochi} does not preserve
$\Psi=P_{\rm c}\bar\Phi$. For independent $\Phi,\Psi$, define
\begin{equation}
 Z_+=v+P_{\rm c}\bar m,\qquad
 Z_-=P_{\rm c}\bar u+n,\qquad
 Z_+-Z_-=\Psi-P_{\rm c}\bar\Phi .
 \label{eq:Zpm}
\end{equation}
Using $f[u,Z]$ for the first interaction on $U=u+eZ$ with its
conjugate, take
\begin{equation}
 \widehat X[u,v]=
 \RR_\chi[\mathcal J_{\rm N},L_\chi^{\rm imp}]
              + f[u,Z_+]-f[u,Z_-],\qquad
 L_\chi^{\rm imp}=L_{\rm N}+\sum_{r\ge1}t^r\mathbb T b_r[u,v].
 \label{eq:chioperator}
\end{equation}
The two $f$ terms cancel when $\Psi=P_{\rm c}\bar\Phi$ and its conjugate hold. At $t=0$, $m=n=0$ and
$\RR_\chi=f[u,P_{\rm c}\bar u]$, so $\widehat X_0=f[u,v]$.
The charges of $(Z_+,Z_-)$ are $(1,-1)$ under the common
phase and $(-1,-1)$ under opposite phases. Both $f$ terms
are invariant and neither changes $Q_H|$ at fixed $u$.
Choose the projections of \eqref{eq:Jb} and $b_r$ invariant
under both rotations.

Given $I$ through $t^N$, $N\ge1$, use \eqref{eq:chiuv} and
\eqref{eq:Jb} to that order with $b_1,\ldots,b_{N-1}$ in
$\widehat X_{<N}$. Substitute $u(\Phi,\Psi),v(\Phi,\Psi)$ before averaging.
Restrict $\mathcal V$ in \eqref{eq:rates} to $W=\Phi+e \Psi$.
As in \eqref{eq:Bn}, choose a local density $\ell^{\chi}_N$
for the difference of the two phase averages and set
\begin{equation}
 \int\!\dd^8z\, \ell^{\chi}_N[\Phi,\Psi]
   =[t^N]\left(\mathcal V-\Pi_0^W\widehat X_{<N}\right),
 \qquad
 b_N[u,v]=\frac{\ell^{\chi}_N[u,v]}{\AAc_\chi[u]} .
 \label{eq:chiiteration}
\end{equation}
The chiral Ward identities leave the normalization of
Sec.~\ref{sec:metric} open. After integrating over $\eta,\bar\eta$,
average $\ell^{\chi}_N$ over both rotations, preserving its integral,
then replace $\Phi,\Psi$ by $u,v$. Only the phase-invariant free
currents enter the variation at this order, giving
\begin{equation}
 [t^N](\widehat X_{\le N}-\widehat X_{<N})
     =\int\!\dd^8z\,G_\chi\,\mathbb T b_N
     =\int\!\dd^8z\,\AAc_\chi b_N=\int\!\dd^8z\, \ell^{\chi}_N .
 \label{eq:chimatch}
\end{equation}
Thus $F_1,\ldots,F_N$ fix the average through $t^N$.
Evaluate $X_{\rm ext}=\RR_{\rm ext}[J_{\rm ext}]$ at $U=u+e v$
with $W=U-2h_U$. Reflection symmetry preserves evenness in $\eta$,
so restriction to $W=\Phi+e \Psi$ commutes with the phase average.
Equations~\eqref{eq:currentcondition}, \eqref{eq:chimatch} and
\eqref{eq:invert} give
\begin{equation}
 \TT_h X_{\rm ext}=\TT_h\widehat X
   =\TT_h(\dot h|_{u,v})=\mathcal V .
 \label{eq:chiaverages}
\end{equation}
Since $\TT_h$ preserves the first nonzero difference between
invariant functionals, $X_{\rm ext}=\widehat X=\dot h|_{u,v}$.
For example, \eqref{eq:V2} and \eqref{eq:rates2} give
$[t^2]\widehat X|_{u,v}=\Fp/2-\Fs/4-3\mathcal C_{11}(f)$.
Returning to $\Phi,\Psi$ cancels the last term in the average, giving
$\Pi_0^W F_3=-\Delta/76$ by \eqref{eq:next}.
Now \eqref{eq:envelope} gives $\dot h|_{u,v}=\dot I|_{\Phi,\Psi}$.
Imposing $\Psi=P_{\rm c}\bar\Phi$ and its conjugate gives
$Z_+=Z_-$ by \eqref{eq:Zpm}. The integrated flow becomes
\begin{equation}
 \boxed{\displaystyle
 \partial_\gamma S_\chi\big|_\Phi
 =\RR_{\rm ext}[J_{\rm ext}]
 =\RR_\chi[\mathcal J_{\rm N},L_\chi^{\rm imp}] .}
 \label{eq:chifinal}
\end{equation}
For $B_N=\omega_2 B_N^{\rm red}$, the two local phase currents
can still differ by $\sum_{N\ge1}t^N\mathbb T(b_N-B_N^{\rm red}/c_\omega)$ with
$c_\omega=(\mathbb T\omega_1)|$ by \eqref{eq:chproj}.
Setting the fermion and auxiliary field to zero gives
\eqref{eq:scalarcurrents}.
\begingroup
\linespread{0.96}\small
\bibliographystyle{modmax}
\bibliography{N2_ModMax_Part_II}
\endgroup
\end{document}